\documentclass[longauth]{aa}
\usepackage[varg]{txfonts}
\usepackage{supertabular}

\usepackage{graphicx} 

\usepackage{enumitem}

\usepackage[colorlinks=true, linkcolor=blue, citecolor=blue, urlcolor=blue]{hyperref}

\makeatletter
\DeclareRobustCommand*{\fieldName}[1]{%
  \begingroup\@fieldName\scantokens{\texttt{\small {#1}}\noexpand}\endgroup}
\begingroup\lccode`\~=`\_\relax
   \lowercase{\endgroup\def\@fieldName{\catcode`\_=\active \let~\_}}
\makeatother

\newcommand\gaia{\textit{Gaia}\xspace}

\newcommand{\orcit}[1]{\protect\href{https://orcid.org/#1}{\protect\includegraphics[width=8pt]{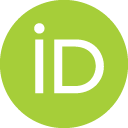}}}

\newcommand\TBOTable{\fieldName{nss_two_body_orbit}\xspace}
\newcommand\TBOSuppTable{\fieldName{nss_two_body_orbit_supp}\xspace}

\def\comments{true}

\ifx\comments\undefined
\def\PP#1{}
\def\AJ#1{}
\def\EC#1{}
\def\CB#1{}
\def\TM#1{}
\def\JS#1{}
\def\FA#1{}
\def\LE#1{}
\def\AB#1{}
\def\LE#1{}
\def\UB#1{}
\def\LW#1{}
\def\GS#1{}
\def\KE#1{}
\else
\def\PP#1{{\color{blue} \textsl{\small $^{[PP]}[$#1$]$}}}
\def\EC#1{{\color{green} \textsl{\small $^{[EC]}[$#1$]$}}}
\def\AJ#1{{\color{red} \textsl{\small $^{[AJ]}[$#1$]$}}}
\def\CB#1{{\color{orange} \textsl{\small $^{[CB]}[$#1$]$}}}
\def\TM#1{{\color{red} \textsl{\small $^{[TM]}[$#1$]$}}}
\def\JS#1{{\color{brown} \textsl{\small $^{[JS]}[$#1$]$}}}

\def\FA#1{{\color{gray} \textsl{\small $^{[FA]}[$#1$]$}}}
\def\AB#1{{\color{green} \textsl{\small $^{[AB]}[$#1$]$}}}
\def\LE#1{{\color{red} \textsl{\small $^{[LE]}[$#1$]$}}}
\def\UB#1{{\color{orange} \textsl{\small $^{[UB]}[$#1$]$}}}
\def\LW#1{{\color{purple} \textsl{\small $^{[LW]}[$#1$]$}}}
\def\GS#1{{\color{brown} \textsl{\small $^{[GS]}[$#1$]$}}}
\def\KE#1{{\color{blue} \textsl{\small $^{[KE]}[$#1$]$}}}
\fi

\newcommand\secref[1]{Sect.~\ref{#1}}

\newcommand\figref[1]{Fig.~\ref{#1}}

\newcommand\appref[1]{Appendix~\ref{#1}}

\bibpunct{(}{)}{;}{a}{}{,} 

\newcommand\bpminrp{\ensuremath{G_\mathrm{BP}-G_\mathrm{RP}}}

\def\deg{\degr}

\def\ltsim{\ifmmode\stackrel{<}{_{\sim}}\else$\stackrel{<}{_{\sim}}$\fi}

\providecommand{\kms}{\,km\,s$^{-1}$}

\def\mh{[M/H]}
\def\a0{$A_{\rm 0}$}

\def\mg{$M_{\rm G}$}

\def\gbp{$G_{\rm BP}$}
\def\grp{$G_{\rm RP}$}

\def\msun{M$_\odot$}
\def\araa{ARA\&A}%
\def\apj{ApJ}%
\def\apjl{ApJ}%
\def\apjs{ApJS}%
\def\ao{Appl.~Opt.}%
\def\apss{Ap\&SS}%
\def\aap{A\&A}%
\def\mnras{MNRAS}%
\def\nar{New A Rev.}%
\def\prd{Phys.~Rev.~D}%
\def\prl{Phys.~Rev.~Lett.}%
\def\pasp{PASP}%
\def\memsai{Mem.~Soc.~Astron.~Italiana}%
\begin{document}

\title{\textit{Gaia} Data Release 4: Dormant black holes discovered in binaries}
\author{
{\it Gaia} Collaboration
\and T.~Mazeh\orcit{0000-0002-3569-3391}\inst{\ref{inst:0001},\ref{inst:0007}}
\and P.~Panuzzo\orcit{0000-0002-0016-8271}\inst{\ref{inst:0002},\ref{inst:0003}}
\and B.~Holl\orcit{0000-0001-6220-3266}\inst{\ref{inst:0004},\ref{inst:0005}}
\and K.~El-Badry\orcit{0000-0002-6871-1752}\inst{\ref{inst:0006},\ref{inst:0007}}
\and C.~Babusiaux\orcit{0000-0002-7631-348X}\inst{\ref{inst:0008}}
\and U.~Bastian\orcit{0000-0002-8667-1715}\inst{\ref{inst:0009}}
\and A.~Binnenfeld\orcit{0000-0002-9319-3838}\inst{\ref{inst:0010}}
\and L.~Eyer\orcit{0000-0002-0182-8040}\inst{\ref{inst:0004}}
\and A.~Jorissen\orcit{0000-0002-1883-4578}\inst{\ref{inst:0012},\ref{inst:0013}}
\and S.~Shahaf\orcit{0000-0001-9298-8068}\inst{\ref{inst:0014}}
\and H.-W.~Rix\orcit{0000-0003-4996-9069}\inst{\ref{inst:0007}}
\and F.~Arenou\orcit{0000-0003-2837-3899}\inst{\ref{inst:0002},\ref{inst:0003}}
\and D.~Bashi\orcit{0000-0002-9035-2645}\inst{\ref{inst:0018},\ref{inst:0019},\ref{inst:0020}}
\and K.~Dsilva\orcit{0000-0002-1476-9772}\inst{\ref{inst:0012},\ref{inst:0013}}
\and N.~Leclerc\orcit{0009-0001-5569-6098}\inst{\ref{inst:0002},\ref{inst:0003}}
\and L.~Mahy\orcit{0000-0003-0688-7987}\inst{\ref{inst:0025}}
\and A.~Mora\inst{\ref{inst:0026}}
\and O.~Orenstein\orcit{0009-0008-5052-6226}\inst{\ref{inst:0001},\ref{inst:0028}}
\and G.M.~Seabroke\orcit{0000-0003-4072-9536}\inst{\ref{inst:0029}}
\and \L{}.~Wyrzykowski\orcit{0000-0002-9658-6151}\inst{\ref{inst:0030},\ref{inst:0031}}
\and A.G.A.~Brown\orcit{0000-0002-7419-9679}\inst{\ref{inst:0032}}
\and A.~Vallenari\orcit{0000-0003-0014-519X}\inst{\ref{inst:0033}}
\and J.~Sahlmann\orcit{0000-0001-9525-3673}\inst{\ref{inst:0034}}
\and J.H.J.~de Bruijne\orcit{0000-0001-6459-8599}\inst{\ref{inst:0035}}
\and T.~Prusti\orcit{0000-0003-3120-7867}\inst{\ref{inst:0036},\ref{inst:0035}}
\and J.~Bakker\inst{\ref{inst:0034}}
\and A.~Barbier\orcit{0009-0004-0983-931X}\inst{\ref{inst:0039}}
\and M.~Biermann\orcit{0000-0002-5791-9056}\inst{\ref{inst:0009}}
\and O.L.~Creevey\orcit{0000-0003-1853-6631}\inst{\ref{inst:0041}}
\and C.~Ducourant\orcit{0000-0003-4843-8979}\inst{\ref{inst:0042}}
\and D.W.~Evans\orcit{0000-0002-6685-5998}\inst{\ref{inst:0020}}
\and C.~Jordi\orcit{0000-0001-5495-9602}\inst{\ref{inst:0044},\ref{inst:0045},\ref{inst:0046}}
\and S.A.~Klioner\orcit{0000-0003-4682-7831}\inst{\ref{inst:0047}}
\and U.~Lammers\orcit{0000-0001-8309-3801}\inst{\ref{inst:0034}}
\and L.~Lindegren\orcit{0000-0002-5443-3026}\inst{\ref{inst:0049}}
\and X.~Luri\orcit{0000-0001-5428-9397}\inst{\ref{inst:0044},\ref{inst:0051},\ref{inst:0045}}
\and F.~Mignard\orcit{0000-0002-9525-6505}\inst{\ref{inst:0041}}
\and S.~Randich\orcit{0000-0003-2438-0899}\inst{\ref{inst:0054}}
\and P.~Sartoretti\orcit{0000-0002-6574-7565}\inst{\ref{inst:0002},\ref{inst:0003}}
\and R.~Smiljanic\orcit{0000-0003-0942-7855}\inst{\ref{inst:0057}}
\and P.~Tanga\orcit{0000-0002-2718-997X}\inst{\ref{inst:0041},\ref{inst:0054}}
\and D.~Teyssier\orcit{0000-0002-6261-5292}\inst{\ref{inst:0034},\ref{inst:0026}}
\and N.A.~Walton\orcit{0000-0003-3983-8778}\inst{\ref{inst:0020}}
\and C.~Aerts\orcit{0000-0003-1822-7126}\inst{\ref{inst:0063},\ref{inst:0064},\ref{inst:0007}}
\and C.A.L.~Bailer-Jones\inst{\ref{inst:0007}}
\and M.~Cropper\orcit{0000-0003-4571-9468}\inst{\ref{inst:0029}}
\and R.~Drimmel\orcit{0000-0002-1777-5502}\inst{\ref{inst:0068}}
\and A.~Hutton\inst{\ref{inst:0034}}
\and F.~Jansen\inst{\ref{inst:0070}}
\and D.~Katz\orcit{0000-0001-7986-3164}\inst{\ref{inst:0003}}
\and M.G.~Lattanzi\orcit{0000-0003-0429-7748}\inst{\ref{inst:0068},\ref{inst:0073}}
\and C.~Nicolas\inst{\ref{inst:0039}}
\and C.~Soubiran\orcit{0000-0003-3304-8134}\inst{\ref{inst:0042}}
\and F.~Th\'{e}venin\orcit{0000-0002-5032-2476}\inst{\ref{inst:0041}}
\and F.~van Leeuwen\orcit{0000-0003-1781-4441}\inst{\ref{inst:0020}}
\and R.~Andrae\orcit{0000-0001-8006-6365}\inst{\ref{inst:0007},\ref{inst:0079}}
\and M.~Audard\orcit{0000-0003-4721-034X}\inst{\ref{inst:0004}}
\and R.~Blomme\orcit{0000-0002-2526-346X}\inst{\ref{inst:0025}}
\and J.~Casta\~{n}eda\orcit{0000-0001-7820-946X}\inst{\ref{inst:0082},\ref{inst:0044},\ref{inst:0045}}
\and F.~De Angeli\orcit{0000-0003-1879-0488}\inst{\ref{inst:0020}}
\and C.~Fabricius\orcit{0000-0003-2639-1372}\inst{\ref{inst:0045},\ref{inst:0044},\ref{inst:0051}}
\and M.~Fouesneau\orcit{0000-0001-9256-5516}\inst{\ref{inst:0007}}
\and Y.~Fr\'{e}mat\orcit{0000-0002-4645-6017}\inst{\ref{inst:0025}}
\and L.~Galluccio\orcit{0000-0002-8541-0476}\inst{\ref{inst:0041},\ref{inst:0092}}
\and A.~Guerrier\orcit{0009-0009-8218-5670}\inst{\ref{inst:0039}}
\and U.~Heiter\orcit{0000-0001-6825-1066}\inst{\ref{inst:0094}}
\and E.~Masana\orcit{0000-0002-4819-329X}\inst{\ref{inst:0045},\ref{inst:0044},\ref{inst:0051}}
\and R.~Messineo\inst{\ref{inst:0098}}
\and K.~Nienartowicz\orcit{0000-0001-5415-0547}\inst{\ref{inst:0099},\ref{inst:0005}}
\and F.~Pailler\orcit{0000-0002-4834-481X}\inst{\ref{inst:0039}}
\and W.~Roux\orcit{0000-0002-7816-1950}\inst{\ref{inst:0039}}
\and R.~Sordo\orcit{0000-0003-4979-0659}\inst{\ref{inst:0033}}
\and G.~Gracia-Abril\orcit{0009-0002-3537-2982}\inst{\ref{inst:0104},\ref{inst:0009}}
\and J.~Portell\orcit{0000-0002-8886-8925}\inst{\ref{inst:0082},\ref{inst:0044},\ref{inst:0045}}
\and M.~Altmann\orcit{0000-0002-0530-0913}\inst{\ref{inst:0009},\ref{inst:0110}}
\and K.~Benson\inst{\ref{inst:0029}}
\and J.~Berthier\orcit{0000-0003-1846-6485}\inst{\ref{inst:0110}}
\and P.W.~Burgess\orcit{0009-0002-6668-4559}\inst{\ref{inst:0020}}
\and D.~Busonero\orcit{0000-0002-3903-7076}\inst{\ref{inst:0068}}
\and G.~Busso\orcit{0000-0003-0937-9849}\inst{\ref{inst:0020}}
\and H.~C\'{a}novas\orcit{0000-0001-7668-8022}\inst{\ref{inst:0026}}
\and J.M.~Carrasco\orcit{0000-0002-3029-5853}\inst{\ref{inst:0051},\ref{inst:0044},\ref{inst:0045}}
\and B.~Carry\orcit{0000-0001-5242-3089}\inst{\ref{inst:0041}}
\and A.~Cellino\orcit{0000-0002-6645-334X}\inst{\ref{inst:0068}}
\and N.~Cheek\inst{\ref{inst:0122}}
\and G.~Clementini\orcit{0000-0001-9206-9723}\inst{\ref{inst:0123}}
\and Y.~Damerdji\orcit{0000-0002-3107-4024}\inst{\ref{inst:0124},\ref{inst:0125},\ref{inst:0126}}
\and M.~Davidson\orcit{0000-0001-9271-4411}\inst{\ref{inst:0127}}
\and P.~de Teodoro\inst{\ref{inst:0034}}
\and L.~Delchambre\orcit{0000-0003-2559-408X}\inst{\ref{inst:0125}}
\and A.~Dell'Oro\orcit{0000-0003-1561-9685}\inst{\ref{inst:0054}}
\and E.~Fraile Garcia\orcit{0000-0001-7742-9663}\inst{\ref{inst:0131}}
\and D.~Garabato\orcit{0000-0002-7133-6623}\inst{\ref{inst:0132},\ref{inst:0133}}
\and P.~Garc\'{i}a-Lario\orcit{0000-0003-4039-8212}\inst{\ref{inst:0034}}
\and N.~Garralda Torres\inst{\ref{inst:0135}}
\and P.~Gavras\orcit{0000-0002-4383-4836}\inst{\ref{inst:0131}}
\and R.~Haigron\inst{\ref{inst:0002},\ref{inst:0003}}
\and N.C.~Hambly\orcit{0000-0002-9901-9064}\inst{\ref{inst:0127}}
\and D.L.~Harrison\orcit{0000-0001-8687-6588}\inst{\ref{inst:0020}}
\and D.~Hatzidimitriou\orcit{0000-0002-5415-0464}\inst{\ref{inst:0141}}
\and J.~Hern\'{a}ndez\orcit{0000-0002-0361-4994}\inst{\ref{inst:0034}}
\and S.T.~Hodgkin\orcit{0000-0002-5470-3962}\inst{\ref{inst:0020}}
\and S.~Jamal\orcit{0000-0002-3929-6668}\inst{\ref{inst:0007}}
\and G.~Jevardat de Fombelle\orcit{0000-0001-6166-8221}\inst{\ref{inst:0004}}
\and S.~Jordan\orcit{0000-0001-6316-6831}\inst{\ref{inst:0009}}
\and A.~Krone-Martins\orcit{0000-0002-2308-6623}\inst{\ref{inst:0147},\ref{inst:0148}}
\and A.C.~Lanzafame\orcit{0000-0002-2697-3607}\inst{\ref{inst:0149},\ref{inst:0150}}
\and A.~Lobel\orcit{0000-0001-5030-019X}\inst{\ref{inst:0025}}
\and W.~L\"{o}ffler\orcit{0009-0003-1319-5601}\inst{\ref{inst:0009}}
\and A.~Lorca\orcit{0000-0002-7985-250X}\inst{\ref{inst:0153}}
\and O.~Marchal\orcit{0000-0001-7461-8928}\inst{\ref{inst:0154}}
\and P.M.~Marrese\orcit{0000-0002-8162-3810}\inst{\ref{inst:0092},\ref{inst:0156}}
\and A.~Moitinho\orcit{0000-0003-0822-5995}\inst{\ref{inst:0157},\ref{inst:0158}}
\and P.~Montegriffo\orcit{0000-0001-5013-5948}\inst{\ref{inst:0123}}
\and K.~Muinonen\orcit{0000-0001-8058-2642}\inst{\ref{inst:0160},\ref{inst:0161}}
\and M.~Nu\~{n}ez Campos\inst{\ref{inst:0153}}
\and I.~Oreshina-Slezak\inst{\ref{inst:0041}}
\and P.~Osborne\orcit{0000-0003-4482-3538}\inst{\ref{inst:0020}}
\and E.~Pancino\orcit{0000-0003-0788-5879}\inst{\ref{inst:0054}}
\and T.~Pauwels\inst{\ref{inst:0025}}
\and A.~Recio-Blanco\orcit{0000-0002-6550-7377}\inst{\ref{inst:0041}}
\and M.~Riello\orcit{0000-0002-3134-0935}\inst{\ref{inst:0020}}
\and A.C.~Robin\orcit{0000-0001-8654-9499}\inst{\ref{inst:0169}}
\and T.~Roegiers\orcit{0000-0002-1231-4440}\inst{\ref{inst:0170}}
\and L.M.~Sarro\orcit{0000-0002-5622-5191}\inst{\ref{inst:0171}}
\and C.~Siopis\orcit{0000-0002-6267-2924}\inst{\ref{inst:0012},\ref{inst:0013}}
\and M.~Smith\inst{\ref{inst:0029}}
\and A.~Sozzetti\orcit{0000-0002-7504-365X}\inst{\ref{inst:0068}}
\and E.~Utrilla\inst{\ref{inst:0176}}
\and K.~Weingrill\orcit{0000-0002-8163-2493}\inst{\ref{inst:0177}}
\and H.~Zhao\orcit{0000-0003-2645-6869}\inst{\ref{inst:0178}}
\and U.~Abbas\orcit{0000-0002-5076-766X}\inst{\ref{inst:0068}}
\and P.~\'{A}brah\'{a}m\orcit{0000-0001-6015-646X}\inst{\ref{inst:0180},\ref{inst:0181}}
\and A.~Abreu Aramburu\orcit{0000-0003-3959-0856}\inst{\ref{inst:0182}}
\and S.~Ahmed\orcit{0000-0001-8304-5586}\inst{\ref{inst:0020}}
\and V.S.~Akhmetov\orcit{0000-0001-8824-9385}\inst{\ref{inst:0068},\ref{inst:0185},\ref{inst:0186}}
\and B.~Alessi\orcit{0000-0003-3900-0254}\inst{\ref{inst:0157}}
\and D.~Almeida\orcit{0009-0007-7230-1434}\inst{\ref{inst:0157},\ref{inst:0158},\ref{inst:0190}}
\and G.~Altavilla\orcit{0000-0002-9934-1352}\inst{\ref{inst:0092},\ref{inst:0156}}
\and M.A.~\'{A}lvarez\orcit{0000-0002-6786-2620}\inst{\ref{inst:0132},\ref{inst:0133}}
\and F.~Anders\orcit{0000-0003-4524-9363}\inst{\ref{inst:0044},\ref{inst:0051},\ref{inst:0045}}
\and R.I.~Anderson\orcit{0000-0001-8089-4419}\inst{\ref{inst:0198}}
\and E.~Anglada Varela\orcit{0000-0001-7563-0689}\inst{\ref{inst:0153}}
\and T.~Antoja\orcit{0000-0003-2595-5148}\inst{\ref{inst:0044},\ref{inst:0051},\ref{inst:0045}}
\and S.~Baig\orcit{0009-0004-8992-680X}\inst{\ref{inst:0203}}
\and D.~Baines\orcit{0000-0002-6923-3756}\inst{\ref{inst:0034}}
\and S.G.~Baker\orcit{0000-0002-6436-1257}\inst{\ref{inst:0029}}
\and L.~Balaguer-N\'{u}\~{n}ez\orcit{0000-0001-9789-7069}\inst{\ref{inst:0045},\ref{inst:0044},\ref{inst:0051}}
\and Z.~Balog\orcit{0000-0003-1748-2926}\inst{\ref{inst:0009}}
\and C.~Barache\inst{\ref{inst:0110}}
\and A.~Barbieri\orcit{0009-0004-8303-0076}\inst{\ref{inst:0211},\ref{inst:0033},\ref{inst:0004}}
\and M.A.~Barstow\orcit{0000-0002-7116-3259}\inst{\ref{inst:0214}}
\and S.~Bartolom\'{e}\orcit{0000-0002-6290-6030}\inst{\ref{inst:0082},\ref{inst:0044},\ref{inst:0045}}
\and J.-L.~Bassilana\inst{\ref{inst:0218}}
\and N.~Baudeau\orcit{0009-0002-9116-3296}\inst{\ref{inst:0219}}
\and U.~Becciani\orcit{0000-0002-4389-8688}\inst{\ref{inst:0149}}
\and W.~Beordo\orcit{0000-0002-5094-1306}\inst{\ref{inst:0068},\ref{inst:0222}}
\and M.~Bernet\orcit{0000-0001-7503-1010}\inst{\ref{inst:0044},\ref{inst:0051},\ref{inst:0045}}
\and C.~Bertolotto\inst{\ref{inst:0098}}
\and S.~Bertone\orcit{0000-0001-9885-8440}\inst{\ref{inst:0068},\ref{inst:0228}}
\and L.~Bianchi\orcit{0000-0002-7999-4372}\inst{\ref{inst:0229}}
\and J.~Bland-Hawthorn\orcit{0000-0001-7516-4016}\inst{\ref{inst:0230}}
\and T.~Boch\orcit{0000-0001-5818-2781}\inst{\ref{inst:0154}}
\and C.~Boeche\inst{\ref{inst:0033}}
\and F.~Boix Duran\orcit{0009-0000-6092-1256}\inst{\ref{inst:0045},\ref{inst:0044},\ref{inst:0051}}
\and A.~Bombrun\inst{\ref{inst:0236}}
\and D.~Bossini\orcit{0000-0002-9480-8400}\inst{\ref{inst:0211},\ref{inst:0033}}
\and S.~Bouquillon\inst{\ref{inst:0110}}
\and J.~Braine\orcit{0000-0003-1740-1284}\inst{\ref{inst:0042}}
\and L.~Bramante\inst{\ref{inst:0098}}
\and E.~Breedt\orcit{0000-0001-6180-3438}\inst{\ref{inst:0020}}
\and N.~Brouillet\orcit{0000-0002-3274-7024}\inst{\ref{inst:0042}}
\and B.~Bucciarelli\orcit{0000-0002-5303-0268}\inst{\ref{inst:0068},\ref{inst:0222}}
\and A.G.~Butkevich\orcit{0000-0002-4098-3588}\inst{\ref{inst:0068}}
\and R.~Buzzi\orcit{0000-0001-9389-5701}\inst{\ref{inst:0068}}
\and I.~Caballero\orcit{0000-0001-7675-7956}\inst{\ref{inst:0248}}
\and D.~Cabezas\inst{\ref{inst:0122}}
\and E.~Caffau\orcit{0000-0001-6011-6134}\inst{\ref{inst:0003}}
\and R.~Cancelliere\orcit{0000-0002-9120-3799}\inst{\ref{inst:0251}}
\and T.~Cantat-Gaudin\orcit{0000-0001-8726-2588}\inst{\ref{inst:0007}}
\and C.~Cantero Mitjans\orcit{0000-0003-2073-782X}\inst{\ref{inst:0004}}
\and D.~Capilla Guilarte\inst{\ref{inst:0020}}
\and R.~Carballo\orcit{0000-0001-7412-2498}\inst{\ref{inst:0255}}
\and M.I.~Carnerero\orcit{0000-0001-5843-5515}\inst{\ref{inst:0068}}
\and L.~Casamiquela\orcit{0000-0001-5238-8674}\inst{\ref{inst:0003}}
\and A.R.~Casey\orcit{0000-0003-0174-0564}\inst{\ref{inst:0258},\ref{inst:0259}}
\and G.~Cassam-Chena\"{i}\inst{\ref{inst:0260}}
\and M.~Castellani\orcit{0000-0002-7650-7428}\inst{\ref{inst:0092}}
\and A.~Castro-Ginard\orcit{0000-0002-9419-3725}\inst{\ref{inst:0051},\ref{inst:0044},\ref{inst:0045}}
\and V.~Cesare\orcit{0000-0003-1119-4237}\inst{\ref{inst:0265}}
\and S.~Chamarthi\inst{\ref{inst:0020}}
\and P.~Charlot\orcit{0000-0002-9142-716X}\inst{\ref{inst:0042}}
\and C.~Chaudet\orcit{0000-0003-2535-0202}\inst{\ref{inst:0005}}
\and L.~Chemin\orcit{0000-0002-3834-7937}\inst{\ref{inst:0269},\ref{inst:0154}}
\and A.~Chiavassa\orcit{0000-0003-3891-7554}\inst{\ref{inst:0041}}
\and N.~Chornay\orcit{0000-0002-8767-3907}\inst{\ref{inst:0005}}
\and D.~Chosson\orcit{0009-0009-2092-5514}\inst{\ref{inst:0002},\ref{inst:0003}}
\and M.~Chritin\inst{\ref{inst:0004}}
\and W.J.~Cooper\orcit{0000-0003-3501-8967}\inst{\ref{inst:0203},\ref{inst:0068}}
\and T.~Cornez\inst{\ref{inst:0218}}
\and A.~Couanon\inst{\ref{inst:0218}}
\and S.~Cowell\inst{\ref{inst:0020}}
\and N.~Cristi-Cambiaso\orcit{0009-0005-2053-1671}\inst{\ref{inst:0041},\ref{inst:0282}}
\and M.~Crosta\orcit{0000-0003-4369-3786}\inst{\ref{inst:0068},\ref{inst:0284}}
\and C.~Crowley\orcit{0000-0002-9391-9360}\inst{\ref{inst:0285}}
\and M.~Cruz Reyes\orcit{0000-0003-2443-173X}\inst{\ref{inst:0286}}
\and C.~Dafonte\orcit{0000-0003-4693-7555}\inst{\ref{inst:0132},\ref{inst:0133}}
\and M.~Dal Ponte\orcit{0000-0003-1056-2747}\inst{\ref{inst:0033}}
\and M.~David\orcit{0000-0002-4172-3112}\inst{\ref{inst:0290}}
\and P.~de Laverny\orcit{0000-0002-2817-4104}\inst{\ref{inst:0041}}
\and R.~De March\orcit{0000-0003-0567-842X}\inst{\ref{inst:0098}}
\and G.~De Somma\orcit{0000-0002-5819-3461}\inst{\ref{inst:0293},\ref{inst:0294}}
\and R.~de Souza\orcit{0009-0007-7669-0254}\inst{\ref{inst:0295}}
\and A.~de Torres\inst{\ref{inst:0285}}
\and E.F.~del Peloso\inst{\ref{inst:0009}}
\and M.~Delbo\orcit{0000-0002-8963-2404}\inst{\ref{inst:0041}}
\and A.~Delgado\inst{\ref{inst:0131}}
\and J.-B.~Delisle\orcit{0000-0001-5844-9888}\inst{\ref{inst:0004}}
\and L.~Denglos\inst{\ref{inst:0039}}
\and T.E.~Dharmawardena\orcit{0000-0002-9583-5216}\inst{\ref{inst:0007},\ref{inst:0259},\ref{inst:0258}}
\and F.~Di Giacomo\orcit{0000-0002-9180-1019}\inst{\ref{inst:0033}}
\and C.~Diener\inst{\ref{inst:0020},\ref{inst:0307}}
\and E.~Distefano\orcit{0000-0002-2448-2513}\inst{\ref{inst:0149}}
\and C.~Dolding\orcit{0009-0003-7199-6108}\inst{\ref{inst:0029}}
\and I.~Dolgakov\orcit{0009-0009-8144-3789}\inst{\ref{inst:0047}}
\and H.~Enke\orcit{0000-0002-2366-8316}\inst{\ref{inst:0177}}
\and J.J.~Escribano\inst{\ref{inst:0026}}
\and P.~Esquej\inst{\ref{inst:0131}}
\and M.~Fabrizio\orcit{0000-0001-5829-111X}\inst{\ref{inst:0092},\ref{inst:0156}}
\and S.~Faes\orcit{0009-0005-3013-7774}\inst{\ref{inst:0002}}
\and S.~Faigler\orcit{0000-0002-8368-5724}\inst{\ref{inst:0001}}
\and M.~Fatovi\'{c}\orcit{0000-0003-1911-4326}\inst{\ref{inst:0318},\ref{inst:0319},\ref{inst:0293}}
\and G.~Fedorets\orcit{0000-0002-8418-4809}\inst{\ref{inst:0321}}
\and A.~Fernandez Centeno\inst{\ref{inst:0122}}
\and J.~Fern\'{a}ndez-Hern\'{a}ndez\inst{\ref{inst:0131}}
\and P.~Fernique\orcit{0000-0002-3304-2923}\inst{\ref{inst:0154}}
\and A.~Fienga\orcit{0000-0002-4755-7637}\inst{\ref{inst:0325},\ref{inst:0326}}
\and F.~Figueras\orcit{0000-0002-3393-0007}\inst{\ref{inst:0044},\ref{inst:0051},\ref{inst:0045}}
\and L.~Filipello\orcit{0009-0004-1059-5316}\inst{\ref{inst:0068},\ref{inst:0222}}
\and C.~Fouron\inst{\ref{inst:0219}}
\and M.~Gai\orcit{0000-0001-9008-134X}\inst{\ref{inst:0068}}
\and N.~Gaillard\orcit{0009-0007-9914-4109}\inst{\ref{inst:0034},\ref{inst:0335}}
\and M.~Galinier\orcit{0000-0001-7920-0133}\inst{\ref{inst:0336}}
\and A.~Garcia-Serrano\orcit{0009-0001-7124-2766}\inst{\ref{inst:0045},\ref{inst:0044},\ref{inst:0051}}
\and A.~Garofalo\orcit{0000-0002-5907-0375}\inst{\ref{inst:0123}}
\and E.~Gerlach\orcit{0000-0002-9533-2168}\inst{\ref{inst:0047}}
\and R.~Geyer\orcit{0000-0001-6967-8707}\inst{\ref{inst:0047}}
\and P.~Giacobbe\orcit{0000-0001-7034-7024}\inst{\ref{inst:0068}}
\and G.~Gilmore\orcit{0000-0003-4632-0213}\inst{\ref{inst:0020},\ref{inst:0345}}
\and S.~Girona\orcit{0000-0002-1975-1918}\inst{\ref{inst:0346}}
\and G.~Giuffrida\orcit{0000-0002-8979-4614}\inst{\ref{inst:0092}}
\and A.~Gomboc\orcit{0000-0002-0908-914X}\inst{\ref{inst:0348}}
\and A.~Gomez\orcit{0000-0002-3796-3690}\inst{\ref{inst:0132}}
\and J.~Gonz\'{a}lez-N\'{u}\~{n}ez\orcit{0000-0001-5311-5555}\inst{\ref{inst:0122},\ref{inst:0351}}
\and E.~Gosset\inst{\ref{inst:0125}}
\and M.~Granvik\orcit{0000-0002-5624-1888}\inst{\ref{inst:0160},\ref{inst:0354}}
\and V.~Gregori Barrera\inst{\ref{inst:0045},\ref{inst:0044},\ref{inst:0051}}
\and B.~Grieger\orcit{0000-0002-9420-4295}\inst{\ref{inst:0153}}
\and R.~Guerra\orcit{0000-0002-9850-8982}\inst{\ref{inst:0034}}
\and R.~Guti\'{e}rrez-S\'{a}nchez\orcit{0009-0003-1500-4733}\inst{\ref{inst:0360}}
\and J.-L.~Halbwachs\orcit{0000-0003-2968-6395}\inst{\ref{inst:0154}}
\and S.~Harnqvist\orcit{0000-0002-6315-5531}\inst{\ref{inst:0127}}
\and M.~Haywood\orcit{0000-0003-0434-0400}\inst{\ref{inst:0003}}
\and A.~Helmi\orcit{0000-0003-3937-7641}\inst{\ref{inst:0364}}
\and S.L.~Hidalgo\orcit{0000-0002-0002-9298}\inst{\ref{inst:0365},\ref{inst:0366}}
\and T.~Hilger\orcit{0000-0003-1646-0063}\inst{\ref{inst:0047}}
\and D.~Hobbs\orcit{0000-0002-2696-1366}\inst{\ref{inst:0049}}
\and C.~Hottier\orcit{0000-0002-3498-3944}\inst{\ref{inst:0002}}
\and H.E.~Huckle\inst{\ref{inst:0029}}
\and P.~Huijse\orcit{0000-0003-3541-1697}\inst{\ref{inst:0063},\ref{inst:0372}}
\and J.~Hurtado Moreno\inst{\ref{inst:0082},\ref{inst:0044},\ref{inst:0045}}
\and M.~Illingworth\inst{\ref{inst:0127}}
\and \'{O}.~Jim\'{e}nez-Arranz\orcit{0000-0001-7434-5165}\inst{\ref{inst:0049}}
\and J.~Juaristi Campillo\inst{\ref{inst:0009}}
\and T.~Juhasz\inst{\ref{inst:0180}}
\and Z.~Kaczmarek\orcit{0009-0007-4089-5012}\inst{\ref{inst:0009}}
\and I.N.~Kallimanis\orcit{0009-0003-9842-7087}\inst{\ref{inst:0033},\ref{inst:0211}}
\and P.~Kervella\orcit{0000-0003-0626-1749}\inst{\ref{inst:0003},\ref{inst:0384}}
\and S.~Khanna\orcit{0000-0002-2604-4277}\inst{\ref{inst:0068}}
\and G.~Kordopatis\orcit{0000-0002-9035-3920}\inst{\ref{inst:0041}}
\and A.J.~Korn\orcit{0000-0002-3881-6756}\inst{\ref{inst:0094}}
\and \'{A}.~K\'{o}sp\'{a}l\orcit{0000-0001-7157-6275}\inst{\ref{inst:0180}}
\and Z.~Kostrzewa-Rutkowska\inst{\ref{inst:0032},\ref{inst:0135}}
\and K.~Kruszy\'{n}ska\orcit{0000-0002-2729-5369}\inst{\ref{inst:0391},\ref{inst:0030}}
\and V.~Lainey\orcit{0000-0003-1618-4281}\inst{\ref{inst:0110}}
\and S.~Lambert\orcit{0000-0001-6759-5502}\inst{\ref{inst:0394}}
\and A.F.~Lanza\orcit{0000-0001-5928-7251}\inst{\ref{inst:0149}}
\and C. F. P.~Laporte\inst{\ref{inst:0003},\ref{inst:0397}}
\and A.~Latorre\inst{\ref{inst:0044}}
\and J.-F.~Le Campion\inst{\ref{inst:0042}}
\and Y.~Lebreton\orcit{0000-0002-4834-2144}\inst{\ref{inst:0003},\ref{inst:0401}}
\and T.~Lebzelter\orcit{0000-0002-0702-7551}\inst{\ref{inst:0181}}
\and S.~Leccia\orcit{0000-0001-5685-6930}\inst{\ref{inst:0293}}
\and I.~Lecoeur-Taibi\orcit{0000-0003-0029-8575}\inst{\ref{inst:0005}}
\and G.~Lecoutre\inst{\ref{inst:0169}}
\and S.~Liao\orcit{0000-0002-9346-0211}\inst{\ref{inst:0073},\ref{inst:0068},\ref{inst:0408}}
\and L.~Liberato\orcit{0000-0003-3433-6269}\inst{\ref{inst:0041}}
\and E.~Licata\orcit{0000-0002-5203-0135}\inst{\ref{inst:0068}}
\and T.A.~Lister\orcit{0000-0002-3818-7769}\inst{\ref{inst:0391}}
\and Z.~Liu\orcit{0009-0004-6815-5794}\inst{\ref{inst:0110}}
\and J.~L\'{o}pez-Miralles\orcit{0000-0002-6187-2713}\inst{\ref{inst:0248}}
\and C.~Loup\inst{\ref{inst:0154}}
\and M.~Madar\'{a}sz\orcit{0009-0005-4037-5506}\inst{\ref{inst:0180},\ref{inst:0416}}
\and K.~Makan\orcit{0000-0003-3157-1191}\inst{\ref{inst:0177}}
\and H.~Manche\inst{\ref{inst:0110}}
\and R.~Manick\orcit{0000-0001-7633-7038}\inst{\ref{inst:0002}}
\and R.G.~Mann\orcit{0000-0002-0194-325X}\inst{\ref{inst:0127}}
\and M.~Manteiga\orcit{0000-0002-7711-5581}\inst{\ref{inst:0132},\ref{inst:0133}}
\and C.P.~Marcellino\orcit{0009-0004-1508-1218}\inst{\ref{inst:0149}}
\and J.M.~Marchant\orcit{0000-0002-3678-3145}\inst{\ref{inst:0424}}
\and M.~Marconi\orcit{0000-0002-1330-2927}\inst{\ref{inst:0293}}
\and D.~Mar\'{i}n Pina\orcit{0000-0001-6482-1842}\inst{\ref{inst:0044},\ref{inst:0045},\ref{inst:0428}}
\and S.~Marinoni\orcit{0000-0001-7990-6849}\inst{\ref{inst:0092},\ref{inst:0156}}
\and D.J.~Marshall\orcit{0000-0003-3956-3524}\inst{\ref{inst:0431}}
\and J.~Mart\'{i}n Lozano\orcit{0009-0001-2435-6680}\inst{\ref{inst:0122}}
\and L.~Martin Polo\inst{\ref{inst:0122}}
\and J.M.~Mart\'{i}n-Fleitas\orcit{0000-0002-8594-569X}\inst{\ref{inst:0153}}
\and G.~Marton\orcit{0000-0002-1326-1686}\inst{\ref{inst:0180}}
\and C.~Mas\inst{\ref{inst:0004}}
\and D.~Mascarenhas\orcit{0000-0003-1574-4304}\inst{\ref{inst:0218}}
\and A.~Masip\orcit{0000-0003-1419-0020}\inst{\ref{inst:0082},\ref{inst:0044},\ref{inst:0045}}
\and S.~Massalkhi\orcit{0000-0002-7387-9787}\inst{\ref{inst:0441}}
\and P.J.~McMillan\orcit{0000-0002-8861-2620}\inst{\ref{inst:0214}}
\and J.~Meichsner\orcit{0000-0002-9900-7864}\inst{\ref{inst:0047}}
\and J.~Merc\orcit{0000-0001-6355-2468}\inst{\ref{inst:0444},\ref{inst:0365}}
\and S.~Messina\orcit{0000-0002-2851-2468}\inst{\ref{inst:0149}}
\and Sz.~M\'{e}sz\'{a}ros\orcit{0000-0001-8237-5209}\inst{\ref{inst:0180},\ref{inst:0448}}
\and N.R.~Millar\inst{\ref{inst:0020}}
\and A.~Mints\orcit{0000-0002-8440-1455}\inst{\ref{inst:0177}}
\and D.~Mohamed\inst{\ref{inst:0451}}
\and A.~Mohandasan\orcit{0000-0001-5182-0330}\inst{\ref{inst:0169}}
\and D.~Molina\orcit{0000-0003-4814-0275}\inst{\ref{inst:0051},\ref{inst:0044},\ref{inst:0045}}
\and R.~Molinaro\orcit{0000-0003-3055-6002}\inst{\ref{inst:0293}}
\and L.~Moln\'{a}r\orcit{0000-0002-8159-1599}\inst{\ref{inst:0180},\ref{inst:0458}}
\and G.~Monari\orcit{0000-0002-6863-0661}\inst{\ref{inst:0154}}
\and M.~Mongui\'{o}\orcit{0000-0002-4519-6700}\inst{\ref{inst:0044},\ref{inst:0461}}
\and A.~Montero\inst{\ref{inst:0122}}
\and L.~Monti\orcit{0000-0002-2087-0535}\inst{\ref{inst:0123}}
\and S.~Moreira\orcit{0009-0008-5421-9979}\inst{\ref{inst:0157},\ref{inst:0158}}
\and D.~Morris\orcit{0000-0002-1952-6251}\inst{\ref{inst:0127}}
\and N.~Mowlavi\orcit{0000-0003-1578-6993}\inst{\ref{inst:0004}}
\and R.~Mudimadugula\inst{\ref{inst:0177}}
\and T.~Muraveva\orcit{0000-0002-0969-1915}\inst{\ref{inst:0123}}
\and C.~Murphy\inst{\ref{inst:0034}}
\and I.~Musella\orcit{0000-0001-5909-6615}\inst{\ref{inst:0293}}
\and Z.~Nagy\orcit{0000-0002-3632-1194}\inst{\ref{inst:0180}}
\and N.~Nardetto\orcit{0000-0002-7399-0231}\inst{\ref{inst:0041}}
\and C.~Navarrete\orcit{0000-0002-4777-9934}\inst{\ref{inst:0041},\ref{inst:0475}}
\and B.~O'Brien\orcit{0009-0004-2026-9952}\inst{\ref{inst:0127}}
\and A.~Ogden\inst{\ref{inst:0020}}
\and J.~Oliveira\inst{\ref{inst:0248}}
\and C.~Ordenovic\inst{\ref{inst:0041}}
\and I.~Ortiz de Landaluce\orcit{0000-0003-4899-1184}\inst{\ref{inst:0026}}
\and C.~Pagani\orcit{0000-0001-5477-4720}\inst{\ref{inst:0214}}
\and I.~Pagano\orcit{0000-0001-9573-4928}\inst{\ref{inst:0149}}
\and J.~Palacios Calatayud\inst{\ref{inst:0122}}
\and L.~Palaversa\orcit{0000-0003-3710-0331}\inst{\ref{inst:0319}}
\and P.A.~Palicio\orcit{0000-0002-7432-8709}\inst{\ref{inst:0041},\ref{inst:0365},\ref{inst:0366}}
\and L.~Pallas-Quintela\orcit{0000-0001-9296-3100}\inst{\ref{inst:0132},\ref{inst:0133}}
\and M.~Pawlak\orcit{0000-0002-5632-9433}\inst{\ref{inst:0049}}
\and S.~Payne-Wardenaar\inst{\ref{inst:0009}}
\and S.~Pearson\inst{\ref{inst:0032}}
\and A.~Penttil\"{a}\orcit{0000-0001-7403-1721}\inst{\ref{inst:0160}}
\and X.~P\'{e}rez-Couto\orcit{0000-0001-5797-252X}\inst{\ref{inst:0132},\ref{inst:0133}}
\and S.~Perina\orcit{0000-0001-6189-3883}\inst{\ref{inst:0068}}
\and J.~Phillips\inst{\ref{inst:0020}}
\and M.~Pinamonti\orcit{0000-0002-4445-1845}\inst{\ref{inst:0068}}
\and F.-X.~Pineau\orcit{0000-0002-2335-4499}\inst{\ref{inst:0154}}
\and E.~Plachy\orcit{0000-0002-5481-3352}\inst{\ref{inst:0180}}
\and G.~Plum\inst{\ref{inst:0260}}
\and E.~Poggio\orcit{0000-0003-3793-8505}\inst{\ref{inst:0068}}
\and A.~Polidoro\inst{\ref{inst:0218}}
\and D.~Pourbaix$^\dagger$\orcit{0000-0002-3020-1837}\inst{\ref{inst:0012},\ref{inst:0505}}
\and A.~Pr\v{s}a\orcit{0000-0002-1913-0281}\inst{\ref{inst:0506}}
\and L.~Pulone\orcit{0000-0002-5285-998X}\inst{\ref{inst:0092}}
\and M.~Rainer\orcit{0000-0002-8786-2572}\inst{\ref{inst:0508}}
\and C.M.~Raiteri\orcit{0000-0003-1784-2784}\inst{\ref{inst:0068}}
\and P.~Ramos\orcit{0000-0002-5080-7027}\inst{\ref{inst:0510},\ref{inst:0044},\ref{inst:0045}}
\and M.~Ramos-Lerate\orcit{0009-0005-4677-8031}\inst{\ref{inst:0026}}
\and M.~Ratajczak\orcit{0000-0002-3218-2684}\inst{\ref{inst:0030}}
\and P.~Re Fiorentin\orcit{0000-0002-4995-0475}\inst{\ref{inst:0068}}
\and C.~Reyl\'{e}\orcit{0000-0003-2258-2403}\inst{\ref{inst:0169}}
\and L.~Rimoldini\orcit{0000-0002-0306-585X}\inst{\ref{inst:0005}}
\and C.~Rios Diaz\inst{\ref{inst:0131}}
\and V.~Ripepi\orcit{0000-0003-1801-426X}\inst{\ref{inst:0293}}
\and A.~Riva\orcit{0000-0002-6928-8589}\inst{\ref{inst:0068}}
\and G.~Rixon\orcit{0000-0003-4399-6568}\inst{\ref{inst:0020}}
\and N.~Robichon\orcit{0000-0003-4545-7517}\inst{\ref{inst:0003}}
\and C.~Robin\inst{\ref{inst:0218}}
\and M.~Romero-G\'{o}mez\orcit{0000-0003-3936-1025}\inst{\ref{inst:0044},\ref{inst:0051},\ref{inst:0045}}
\and N.~Rowell\orcit{0000-0003-3809-1895}\inst{\ref{inst:0127}}
\and D.~Ruz Mieres\orcit{0000-0002-9455-157X}\inst{\ref{inst:0020}}
\and K.A.~Rybicki\orcit{0000-0002-9326-9329}\inst{\ref{inst:0030}}
\and G.~Sadowski\orcit{0000-0002-3411-1003}\inst{\ref{inst:0012},\ref{inst:0013}}
\and A.~S\'{a}ez N\'{u}\~{n}ez\orcit{0009-0001-6078-0868}\inst{\ref{inst:0045},\ref{inst:0044},\ref{inst:0051}}
\and A.~Sagrist\`{a} Sell\'{e}s\orcit{0000-0001-6191-2028}\inst{\ref{inst:0009}}
\and L.~Sairam\orcit{0000-0001-8102-3033}\inst{\ref{inst:0020}}
\and J.~Saiz Santos\inst{\ref{inst:0131}}
\and V.~Sanchez Gimenez\orcit{0000-0003-1797-3557}\inst{\ref{inst:0045},\ref{inst:0044},\ref{inst:0051}}
\and N.~Sanna\orcit{0000-0001-9275-9492}\inst{\ref{inst:0054}}
\and T.~Santana-Ros\orcit{0000-0002-0143-9440}\inst{\ref{inst:0542},\ref{inst:0044}}
\and M.~Sarasso\orcit{0000-0001-5121-0727}\inst{\ref{inst:0068}}
\and M.~Sch\"{o}lch\orcit{0009-0001-3227-2145}\inst{\ref{inst:0044},\ref{inst:0051},\ref{inst:0045}}
\and M.~Schultheis\orcit{0000-0002-6590-1657}\inst{\ref{inst:0041}}
\and E.~Sciacca\orcit{0000-0002-5574-2787}\inst{\ref{inst:0149}}
\and D.~S\'{e}gransan\orcit{0000-0003-2355-8034}\inst{\ref{inst:0004}}
\and M.~Semczuk\orcit{0000-0002-8191-8918}\inst{\ref{inst:0044},\ref{inst:0051},\ref{inst:0045}}
\and E.~Serpell\orcit{0009-0005-2537-1793}\inst{\ref{inst:0554}}
\and A.~Siebert\orcit{0000-0001-8059-2840}\inst{\ref{inst:0154},\ref{inst:0556}}
\and L.~Siltala\orcit{0000-0002-6938-794X}\inst{\ref{inst:0160},\ref{inst:0558}}
\and E.~Slezak\inst{\ref{inst:0041}}
\and R.L.~Smart\orcit{0000-0002-4424-4766}\inst{\ref{inst:0068},\ref{inst:0203}}
\and O.N.~Snaith\orcit{0000-0003-1414-1296}\inst{\ref{inst:0260},\ref{inst:0563},\ref{inst:0564}}
\and E.~Solano\orcit{0000-0003-1885-5130}\inst{\ref{inst:0360}}
\and T.~Soler-Terricabras\orcit{0009-0004-1989-9754}\inst{\ref{inst:0044},\ref{inst:0051},\ref{inst:0045}}
\and F.~Solitro\inst{\ref{inst:0098}}
\and D.~Souami\orcit{0000-0003-4058-0815}\inst{\ref{inst:0003},\ref{inst:0571}}
\and F.~Spoto\orcit{0000-0001-7319-5847}\inst{\ref{inst:0572}}
\and L.A.~Squillante\orcit{0009-0007-6460-9279}\inst{\ref{inst:0098}}
\and I.A.~Steele\orcit{0000-0001-8397-5759}\inst{\ref{inst:0424}}
\and H.~Steidelm\"{u}ller\inst{\ref{inst:0047}}
\and M.~Stuhlinger\inst{\ref{inst:0122}}
\and L.~Szabados\orcit{0000-0002-2046-4131}\inst{\ref{inst:0180}}
\and M.~Szil\'{a}gyi\orcit{0000-0002-3648-433X}\inst{\ref{inst:0180}}
\and F.~Taris\inst{\ref{inst:0110}}
\and M.B.~Taylor\orcit{0000-0002-4209-1479}\inst{\ref{inst:0580}}
\and R.~Teixeira\orcit{0000-0002-6806-6626}\inst{\ref{inst:0295}}
\and T.~Tepper-Garcia\orcit{0000-0002-1081-883X}\inst{\ref{inst:0230}}
\and L.~Tolomei\orcit{0000-0002-3541-3230}\inst{\ref{inst:0098}}
\and N.~Tonello\orcit{0000-0003-0550-1667}\inst{\ref{inst:0346}}
\and F.~Torra\orcit{0000-0002-8429-299X}\inst{\ref{inst:0131},\ref{inst:0044},\ref{inst:0045}}
\and G.~Torralba Elipe\orcit{0000-0001-8738-194X}\inst{\ref{inst:0132},\ref{inst:0590},\ref{inst:0133}}
\and M.~Trabucchi\orcit{0000-0002-1429-2388}\inst{\ref{inst:0211},\ref{inst:0033},\ref{inst:0004}}
\and E.~Trentin\orcit{0000-0002-3899-566X}\inst{\ref{inst:0293}}
\and M.~Tsantaki\orcit{0000-0002-0552-2313}\inst{\ref{inst:0054}}
\and C.~Turon\orcit{0000-0003-1236-5157}\inst{\ref{inst:0003}}
\and A.~Ulla\orcit{0000-0001-6424-5005}\inst{\ref{inst:0598},\ref{inst:0599}}
\and N.~Unger\orcit{0000-0003-3993-7127}\inst{\ref{inst:0004}}
\and M.~van Leeuwen\orcit{0000-0001-9698-2392}\inst{\ref{inst:0020}}
\and O.~Vanel\orcit{0000-0002-7898-0454}\inst{\ref{inst:0002},\ref{inst:0003}}
\and A.~Vecchiato\orcit{0000-0003-1399-5556}\inst{\ref{inst:0068}}
\and M.~Dirk\orcit{0009-0000-5181-7924}\inst{\ref{inst:0605},\ref{inst:0068}}
\and D.~Vicente\orcit{0000-0002-1584-1182}\inst{\ref{inst:0346}}
\and E.~Villar\orcit{0009-0004-9526-4224}\inst{\ref{inst:0135},\ref{inst:0044},\ref{inst:0045}}
\and S.~Voutsinas\inst{\ref{inst:0127}}
\and M.~Weiler\inst{\ref{inst:0045},\ref{inst:0044},\ref{inst:0051}}
\and M.~Wicker\orcit{0009-0006-7642-0943}\inst{\ref{inst:0030}}
\and A.~Yoldas\inst{\ref{inst:0020}}
\and J.~Zorec\orcit{0000-0003-1257-6915}\inst{\ref{inst:0617}}
\and S.~Zucker\orcit{0000-0003-3173-3138}\inst{\ref{inst:0618},\ref{inst:0001}}
\and A.~\v{Z}upi\'{c}\orcit{0009-0002-0811-2931}\inst{\ref{inst:0132},\ref{inst:0133}}
}
\institute{
School of Physics and Astronomy, Tel Aviv University, Tel Aviv 6997801, Israel\label{inst:0001}
\and UNIDIA, Observatoire de Paris, Universit\'{e} PSL, CNRS, 5 Place Jules Janssen, 92190 Meudon, France\label{inst:0002}
\and LIRA, Observatoire de Paris, Universit\'{e} PSL, Sorbonne Universit\'{e}, Universit\'{e} Paris Cit\'{e}, CY Cergy Paris Universit\'{e}, CNRS, 5 Place Jules Janssen, 92190 Meudon, France\label{inst:0003}
\and Department of Astronomy, University of Geneva, Chemin Pegasi 51, 1290 Versoix, Switzerland\label{inst:0004}
\and Department of Astronomy, University of Geneva, Chemin d'Ecogia 16, 1290 Versoix, Switzerland\label{inst:0005}
\and Department of Astronomy, California Institute of Technology, 1200 E. California Blvd., Pasadena, CA 91125, USA\label{inst:0006}
\and Max Planck Institute for Astronomy, K\"{o}nigstuhl 17, 69117 Heidelberg, Germany\label{inst:0007}
\and Univ. Grenoble Alpes, CNRS, IPAG, 38000 Grenoble, France\label{inst:0008}
\and Astronomisches Rechen-Institut, Zentrum f\"{u}r Astronomie der Universit\"{a}t Heidelberg, M\"{o}nchhofstr. 12-14, 69120 Heidelberg, Germany\label{inst:0009}
\and Institute of Physics, Ecole Polytechnique F\'ed\'erale de Lausanne (EPFL), Observatoire de Sauverny, 1290 Versoix, Switzerland\label{inst:0010}
\and Institut d'Astronomie et d'Astrophysique, Universit\'{e} Libre de Bruxelles CP 226, Avenue Franklin Roosevelt 50, 1050 Brussels, Belgium\label{inst:0012}
\and Brussels Laboratory of the Universe (BLU-ULB), Universit\'{e} libre de Bruxelles, Brussels, Belgium\label{inst:0013}
\and Department of Particle Physics and Astrophysics, Weizmann Institute of Science, Rehovot 7610001, Israel\label{inst:0014}
\and Astrophysics Group, Cavendish Laboratory, University of Cambridge, JJ Thomson Avenue, Cambridge CB3 0HE, United Kingdom\label{inst:0018}
\and Department of Physics, Bar-Ilan University, Ramat Gan 5290002, Israel\label{inst:0019}
\and Institute of Astronomy, University of Cambridge, Madingley Road, Cambridge CB3 0HA, United Kingdom\label{inst:0020}
\and Royal Observatory of Belgium, Ringlaan 3, 1180 Brussels, Belgium\label{inst:0025}
\and Telespazio UK S.L. for European Space Agency (ESA), European Space Astronomy Centre (ESAC), Camino bajo del Castillo, s/n, 28692 Villanueva de la Ca\~{n}ada, 28692 Madrid, Spain\label{inst:0026}
\and Department of Computer Science and Applied Mathematics, Weizmann Institute of Science, Rehovot 7610001, Israel\label{inst:0028}
\and Mullard Space Science Laboratory, University College London, Holmbury St Mary, Dorking, Surrey RH5 6NT, United Kingdom\label{inst:0029}
\and Astronomical Observatory, University of Warsaw, Al. Ujazdowskie 4, 00-478 Warszawa, Poland\label{inst:0030}
\and Astrophysics Division, National Centre for Nuclear Research, Pasteura 7, 02-093, Warsaw, Poland\label{inst:0031}
\and Leiden Observatory, Leiden University, Einsteinweg 55, 2333 CC Leiden, The Netherlands\label{inst:0032}
\and INAF - Osservatorio astronomico di Padova, Vicolo Osservatorio 5, 35122 Padova, Italy\label{inst:0033}
\and European Space Agency (ESA), European Space Astronomy Centre (ESAC), Camino bajo del Castillo, s/n, 28692 Villanueva de la Ca\~{n}ada, 28692 Madrid, Spain\label{inst:0034}
\and European Space Agency (ESA), European Space Research and Technology Centre (ESTEC), Keplerlaan 1, 2201AZ Noordwijk, The Netherlands\label{inst:0035}
\and Department of Theoretical Physics and Astrophysics, Faculty of Science, Masaryk University, Kotl\'{a}\v{r}sk\'{a} 2, 611 37 Brno, Czechia\label{inst:0036}
\and CNES Centre Spatial de Toulouse, 18 avenue Edouard Belin, 31401 Toulouse Cedex 9, France\label{inst:0039}
\and Universit\'{e} C\^{o}te d'Azur, Observatoire de la C\^{o}te d'Azur, CNRS, Laboratoire Lagrange, Bd de l'Observatoire, CS 34229, 06304 Nice Cedex 4, France\label{inst:0041}
\and Laboratoire d'astrophysique de Bordeaux, Univ. Bordeaux, CNRS, B18N, all{\'e}e Geoffroy Saint-Hilaire, 33615 Pessac, France\label{inst:0042}
\and Institut de Ci\`{e}ncies del Cosmos (ICCUB), Universitat  de  Barcelona  (UB), Mart\'{i} i  Franqu\`{e}s  1, 08028 Barcelona, Spain\label{inst:0044}
\and Institut d'Estudis Espacials de Catalunya (IEEC), c. Esteve Terradas 1, 08860 Castelldefels (Barcelona), Spain\label{inst:0045}
\and Institut d'Estudis Catalans (IEC), c. del Carme 47, 08001 Barcelona, Spain\label{inst:0046}
\and Lohrmann Observatory, Technische Universit\"{a}t Dresden, Mommsenstra{\ss}e 13, 01062 Dresden, Germany\label{inst:0047}
\and Lund Observatory, Division of Astrophysics, Department of Physics, Lund University, Box 118, 22100 Lund, Sweden\label{inst:0049}
\and Departament de F\'{i}sica Qu\`{a}ntica i Astrof\'{i}sica (FQA), Universitat de Barcelona (UB), c. Mart\'{i} i Franqu\`{e}s 1, 08028 Barcelona, Spain\label{inst:0051}
\and INAF - Osservatorio Astrofisico di Arcetri, Largo Enrico Fermi 5, 50125 Firenze, Italy\label{inst:0054}
\and Nicolaus Copernicus Astronomical Center, Polish Academy of Sciences, ul. Bartycka 18, 00-716 Warsaw, Poland\label{inst:0057}
\and Institute of Astronomy, KU Leuven, Celestijnenlaan 200D, 3001 Leuven, Belgium\label{inst:0063}
\and Department of Astrophysics/IMAPP, Radboud University, P.O.Box 9010, 6500 GL Nijmegen, The Netherlands\label{inst:0064}
\and INAF - Osservatorio Astrofisico di Torino, via Osservatorio 20, 10025 Pino Torinese (TO), Italy\label{inst:0068}
\and European Space Agency (ESA, retired), European Space Research and Technology Centre (ESTEC), Keplerlaan 1, 2201AZ Noordwijk, The Netherlands\label{inst:0070}
\and Shanghai Astronomical Observatory, Chinese Academy of Sciences, 80 Nandan Road, Shanghai 200030, People's Republic of China\label{inst:0073}
\and Deutsches Zentrum f\"{u}r Astrophysik, Postplatz 1, 02826 G\"{o}rlitz, Germany\label{inst:0079}
\and DAPCOM Data Services, Vilabella, 5-7, 08500 Vic, Barcelona, Spain\label{inst:0082}
\and INAF - Osservatorio Astronomico di Roma, Via Frascati 33, 00078 Monte Porzio Catone (Roma), Italy\label{inst:0092}
\and Observational Astrophysics, Division of Astronomy and Space Physics, Department of Physics and Astronomy, Uppsala University, Box 524, 751 20 Uppsala, Sweden\label{inst:0094}
\and ALTEC S.p.a, Corso Marche, 79,10146 Torino, Italy\label{inst:0098}
\and Sednai S\`{a}rl, Geneva, Switzerland\label{inst:0099}
\and Gaia DPAC Project Office, ESAC, Camino bajo del Castillo, s/n, Urbanizaci\'{o}n Villafranca del Castillo, Villanueva de la Ca\~{n}ada, 28692 Madrid, Spain\label{inst:0104}
\and LTE, Observatoire de Paris, Universit\'{e} PSL, Sorbonne Universit\'{e}, Universit\'{e} de Lille, LNE, CNRS, 61 avenue de l'Observatoire, Paris, 75014, France\label{inst:0110}
\and Serco Gesti\'{o}n de Negocios for European Space Agency (ESA), European Space Astronomy Centre (ESAC), Camino bajo del Castillo, s/n, 28692 Villanueva de la Ca\~{n}ada, 28692 Madrid, Spain\label{inst:0122}
\and INAF - Osservatorio di Astrofisica e Scienza dello Spazio di Bologna, via Piero Gobetti 93/3, 40129 Bologna, Italy\label{inst:0123}
\and CRAAG - Centre de Recherche en Astronomie, Astrophysique et G\'{e}ophysique, Route de l'Observatoire Bp 63 Bouzareah 16340 Algiers, Algeria\label{inst:0124}
\and Institut d'Astrophysique et de G\'{e}ophysique, Universit\'{e} de Li\`{e}ge, 19c, All\'{e}e du 6 Ao\^{u}t, B-4000 Li\`{e}ge, Belgium\label{inst:0125}
\and Research Center in Applied Mathematics, CRMA. Sidi Abdellah Scientific and Technological Hub, Algeria\label{inst:0126}
\and Institute for Astronomy, University of Edinburgh, Royal Observatory, Blackford Hill, Edinburgh EH9 3HJ, United Kingdom\label{inst:0127}
\and Starion for European Space Agency (ESA), European Space Astronomy Centre (ESAC), Camino bajo del Castillo, s/n, 28692 Villanueva de la Ca\~{n}ada, 28692 Madrid, Spain\label{inst:0131}
\and Universidade da Coru\~{n}a (UDC), Department of Computer Science and Information Technologies, Campus de Elvi\~{n}a s/n, 15071, A Coru\~{n}a, Galicia, Spain\label{inst:0132}
\and CIGUS CITIC, Centre for Information and Communications Technologies Research, Universidade da Coru\~{n}a, Campus de Elvi\~{n}a s/n, 15071 A Coru\~{n}a, Galicia, Spain\label{inst:0133}
\and ATG Europe for European Space Agency (ESA), European Space Astronomy Centre (ESAC), Camino bajo del Castillo, s/n, 28692 Villanueva de la Ca\~{n}ada, 28692 Madrid, Spain\label{inst:0135}
\and Department of Physics, Section of Astrophysics, Astronomy and Mechanics, National and Kapodistrian University of Athens, University Campus Zografos, GR 15784, Athens, Greece\label{inst:0141}
\and Donald Bren School of Information and Computer Sciences, University of California, Irvine, CA 92697, USA\label{inst:0147}
\and Instituto de Astrof\'{i}sica e Ci\^{e}ncias do Espa\c{c}o, Faculdade de Ci\^{e}ncias, Universidade de Lisboa, Campo Grande, 1749-016 Lisboa, Portugal\label{inst:0148}
\and INAF - Osservatorio Astrofisico di Catania, via S. Sofia 78, 95123 Catania, Italy\label{inst:0149}
\and Dipartimento di Fisica e Astronomia "Ettore Majorana", Universit\`{a} di Catania, Via S. Sofia 64, 95123 Catania, Italy\label{inst:0150}
\and Aurora Technology for European Space Agency (ESA), European Space Astronomy Centre (ESAC), Camino bajo del Castillo, s/n, 28692 Villanueva de la Ca\~{n}ada, 28692 Madrid, Spain\label{inst:0153}
\and Universit\'{e} de Strasbourg, CNRS, Observatoire astronomique de Strasbourg, UMR 7550,  11 rue de l'Universit\'{e}, 67000 Strasbourg, France\label{inst:0154}
\and Space Science Data Center - ASI, Via del Politecnico SNC, 00133 Roma, Italy\label{inst:0156}
\and Universidade de Lisboa - Faculdade de Ci\^{e}ncias, Campo Grande, 1749-016 Lisboa, Portugal\label{inst:0157}
\and LIP, Laboratory for Instrumentation and Experimental Particle Physics, Av. Prof. Gama Pinto 2, Lisbon 1649-003, Portugal\label{inst:0158}
\and Department of Physics, University of Helsinki, P.O. Box 64, 00014 Helsinki, Finland\label{inst:0160}
\and Finnish Geospatial Research Institute FGI, Vuorimiehentie 5, 02150 Espoo, Finland\label{inst:0161}
\and Universit\'{e} Marie et Louis Pasteur, CNRS, Observatoire des Sciences de l’Univers THETA Franche-Comt\'{e} Bourgogne, Institut UTINAM, Observatoire de Besan\c{c}on, BP~1615, 25010 Besan\c{c}on Cedex, France\label{inst:0169}
\and HE Space Operations BV for European Space Agency (ESA), European Space Research and Technology Centre (ESTEC), Keplerlaan 1, 2201AZ Noordwijk, The Netherlands\label{inst:0170}
\and Dpto. de Inteligencia Artificial, UNED, c/ Juan del Rosal 16, 28040 Madrid, Spain\label{inst:0171}
\and Aurora Technology for European Space Agency (ESA), European Space Astronomy Centre (ESAC), Camino bajo del Castillo, s/n, 28692 Villanueva de la Ca\~{n}ada, 28692 Madrid, Spain\label{inst:0176}
\and Leibniz Institute for Astrophysics Potsdam (AIP), An der Sternwarte 16, 14482 Potsdam, Germany\label{inst:0177}
\and Institute of Astronomy and Physics, Inner Mongolia University, Hohhot 010021, People's Republic of China\label{inst:0178}
\and Konkoly Observatory, HUN-REN Research Centre for Astronomy and Earth Sciences, MTA Centre of Excellence, H-1121, Konkoly Thege Mikl\'os \'ut 15-17, Budapest, Hungary\label{inst:0180}
\and University of Vienna, Department of Astrophysics, T\"{u}rkenschanzstra{\ss}e 17, A1180 Vienna, Austria\label{inst:0181}
\and Universidad Complutense de Madrid, Av. Complutense, s/n, Moncloa - Aravaca, 28040 Madrid, Spain\label{inst:0182}
\and Main Astronomical Observatory, National  Academy of Sciences of Ukraine, 27 Akademika Zabolotnoho St, 03143 Kyiv, Ukraine\label{inst:0185}
\and Institute of Astronomy, V.N.Karazin Kharkiv National University, Svobody sq. 4, 61022, Kharkiv, Ukraine\label{inst:0186}
\and CENTRA - Centro de Astrof\'{i}sica e Gravita\c{c}\~{a}o, IST, Universidade de Lisboa, 1049-001 Lisboa, Portugal\label{inst:0190}
\and Institut f\"ur Astrophysik und Geophysik, Georg-August-Universit\"at G\"ottingen, Friedrich-Hund-Platz 1, 37077 G\"ottingen, Germany\label{inst:0198}
\and Centre for Astrophysics Research, University of Hertfordshire, College Lane, AL10 9AB, Hatfield, United Kingdom\label{inst:0203}
\and Department of Physics and Astronomy G. Galilei, University of Padova, Vicolo dell'Osservatorio 3, 35122, Padova, Italy\label{inst:0211}
\and School of Physics and Astronomy, University of Leicester, University Road, Leicester LE1 7RH, United Kingdom\label{inst:0214}
\and Thales Services for CNES Centre Spatial de Toulouse, 18 avenue Edouard Belin, 31401 Toulouse Cedex 9, France\label{inst:0218}
\and Telespazio for CNES Centre Spatial de Toulouse, 18 avenue Edouard Belin, 31401 Toulouse Cedex 9, France\label{inst:0219}
\and University of Turin, Department of Physics, Via Pietro Giuria 1, 10125 Torino, Italy\label{inst:0222}
\and University of Maryland, College Park, MD, USA\label{inst:0228}
\and EURIX S.r.l., Corso Vittorio Emanuele II 61, 10128, Torino, Italy\label{inst:0229}
\and Sydney Institute for Astronomy, School of Physics, University of Sydney, NSW 2006, Australia\label{inst:0230}
\and bombrunbecker GmbH, Bergstr. 6, 69120 Heidelberg, Germany\label{inst:0236}
\and SSC Space for European Space Agency (ESA), European Space Astronomy Centre (ESAC), Camino bajo del Castillo, s/n, 28692 Villanueva de la Ca\~{n}ada, 28692 Madrid, Spain\label{inst:0248}
\and University of Turin, Department of Computer Sciences, Corso Svizzera 185, 10149 Torino, Italy\label{inst:0251}
\and Dpto. de Matem\'{a}tica Aplicada y Ciencias de la Computaci\'{o}n, Univ. de Cantabria, ETS Ingenieros de Caminos, Canales y Puertos, Avda. de los Castros s/n, 39005 Santander, Spain\label{inst:0255}
\and Monash University, 10 College Walk, Monash University, Clayton, VIC 3800, Australia\label{inst:0258}
\and Center for Computational Astrophysics, Flatiron Institute, 162 Fifth Ave, New York, NY 10010, USA\label{inst:0259}
\and GEPI, Observatoire de Paris, Universit\'{e} PSL, CNRS, 5 Place Jules Janssen, 92190 Meudon, France\label{inst:0260}
\and IRA, Medicina Radio Astronomical Station, INAF, Via Fiorentina 3513, 40059, Medicina (BO), Italy\label{inst:0265}
\and Universidad Andres Bello, Facultad de Ciencias Exactas, Departamento de Ciencias F\'{\i}sicas - Instituto de Astrof\'{\i}sica, Fernandez Concha 700, Las Condes, Santiago, Chile\label{inst:0269}
\and Centre d’Etudes et de Recherche de Grasse (CERGA), ACRI-ST, Avenue Nicolas Copernic, Grasse, 06130, Provence-Alpes-C\^{o}te-d’Azur, France\label{inst:0282}
\and University of Turin, Mathematical Department "G.Peano", Via Carlo Alberto 10, 10123 Torino, Italy\label{inst:0284}
\and HE Space Operations BV for European Space Agency (ESA), European Space Astronomy Centre (ESAC), Camino bajo del Castillo, s/n, 28692 Villanueva de la Ca\~{n}ada, 28692 Madrid, Spain\label{inst:0285}
\and Department of Physics and Astronomy, Johns Hopkins University, Baltimore, MD 21218, USA\label{inst:0286}
\and University of Antwerp, Onderzoeksgroep Toegepaste Wiskunde, Middelheimlaan 1, 2020 Antwerp, Belgium\label{inst:0290}
\and INAF - Osservatorio Astronomico di Capodimonte, Via Moiariello 16, 80131, Napoli, Italy\label{inst:0293}
\and Istituto Nazionale di Fisica Nucleare (INFN) -- Sezione di Napoli, Complesso Universitario di Monte Sant'Angelo, Edificio G, Via Cinthia, 80126 Napoli, Italy\label{inst:0294}
\and Instituto de Astronomia, Geof\`{i}sica e Ci\^{e}ncias Atmosf\'{e}ricas, Universidade de S\~{a}o Paulo, Rua do Mat\~{a}o, 1226, Cidade Universitaria, 05508-900 S\~{a}o Paulo, SP, Brazil\label{inst:0295}
\and State Secretariat for Education, Research and Innovation (SERI), Switzerland\label{inst:0307}
\and Dipartimento di Fisica "Ettore Pancini'', Universit\`{a} di Napoli Federico II, Via Cintia 80126, Naples, Italy\label{inst:0318}
\and Ru{\dj}er Bo\v{s}kovi\'{c} Institute, Bijeni\v{c}ka cesta 54, 10000 Zagreb, Croatia\label{inst:0319}
\and Finnish Centre for Astronomy with ESO, University of Turku, FI-20014 Turku, Finland\label{inst:0321}
\and Universit\'{e} C\^{o}te d'Azur, Observatoire de la C\^{o}te d'Azur, CNRS, Laboratoire G\'{e}oazur, Bd de l'Observatoire, CS 34229, 06304 Nice Cedex 4, France\label{inst:0325}
\and IMCCE, Observatoire de Paris, Universit\'{e} PSL, CNRS, Sorbonne Universit{\'e}, Univ. Lille, 77 av. Denfert-Rochereau, 75014 Paris, France\label{inst:0326}
\and Forest, Nature and Landscape Unit, KU Leuven, Celestijnenlaan 200E, 3001 Leuven-Heverlee, Belgium\label{inst:0335}
\and Istituto di Astrofisica e Planetologia Spaziali, Istituto Nazionale di Astrofisica, via del Fosso del Cavaliere, 100, Rome, Italy\label{inst:0336}
\and Institute of Astrophysics, FORTH, Crete, Greece\label{inst:0345}
\and Barcelona Supercomputing Center (BSC), Pla\c{c}a Eusebi G\"{u}ell 1-3, 08034-Barcelona, Spain\label{inst:0346}
\and Center for Astrophysics and Cosmology, University of Nova Gorica, Vipavska 13, 5000 Nova Gorica, Slovenia\label{inst:0348}
\and Escola de Enxe\~{n}ar\'{i}a de Telecomunicaci\'{o}n, Universidade de Vigo, Campus Lagoas-Marcosende, 36310 Vigo, Galicia, Spain\label{inst:0351}
\and Asteroid Engineering Laboratory, Lule\aa{} University of Technology, Box 848, 981 28 Kiruna, Sweden\label{inst:0354}
\and Departamento de Astrof\'{i}sica, Centro de Astrobiolog\'{i}a (CSIC-INTA), ESA-ESAC. Camino Bajo del Castillo s/n. 28692 Villanueva de la Ca\~{n}ada, Madrid, Spain\label{inst:0360}
\and Kapteyn Astronomical Institute, University of Groningen, Landleven 12, 9747 AD Groningen, The Netherlands\label{inst:0364}
\and IAC - Instituto de Astrofisica de Canarias, Via L\'{a}ctea s/n, 38200 La Laguna S.C., Tenerife, Spain\label{inst:0365}
\and Department of Astrophysics, University of La Laguna, Via L\'{a}ctea s/n, 38200 La Laguna S.C., Tenerife, Spain\label{inst:0366}
\and Millennium Institute of Astrophysics, Nuncio Monse\~{n}or Sotero Sanz 100, Of. 104, Providencia, Santiago, Chile\label{inst:0372}
\and French-Chilean Laboratory for Astronomy, IRL 3386, CNRS and U. de Chile, Casilla 36-D, Santiago, Chile\label{inst:0384}
\and Las Cumbres Observatory, 6740 Cortona Drive Suite 102, Goleta, CA 93117, USA\label{inst:0391}
\and SYRTE, Observatoire de Paris, Universit\'{e} PSL, CNRS, Sorbonne Universit\'{e}, LNE, 61 avenue de l'Observatoire 75014 Paris, France\label{inst:0394}
\and Kavli IPMU (WPI), UTIAS, The University of Tokyo, Kashiwa, Chiba 277-8583, Japan\label{inst:0397}
\and Universit\'{e} Rennes, CNRS, IPR (Institut de Physique de Rennes) - UMR 6251, 35000 Rennes, France\label{inst:0401}
\and University of Chinese Academy of Sciences, No.19(A) Yuquan Road, Shijingshan District, Beijing 100049, People's Republic of China\label{inst:0408}
\and Department of Experimental Physics, Institute of Physics, University of Szeged, D\'{o}m t\'{e}r 9, 6720 Szeged, Hungary\label{inst:0416}
\and Astrophysics Research Institute, Liverpool John Moores University, 146 Brownlow Hill, Liverpool L3 5RF, United Kingdom\label{inst:0424}
\and Institut f\"{u}r Theoretische Astrophysik, Zentrum f\"{u}r Astronomie der Universit\"{a}t Heidelberg, M\"{o}nchhofstr. 12-14, 69120 Heidelberg, Germany\label{inst:0428}
\and Institut de Recherche en Astrophysique et Plan\'{e}tologie (IRAP), CNRS, CNES, Universit\'{e} de Toulouse, France\label{inst:0431}
\and Quasar Science Resources, S.L. for European Space Agency (ESA), European Space Astronomy Centre (ESAC), Camino bajo del Castillo, s/n, 28692 Villanueva de la Ca\~{n}ada, 28692 Madrid, Spain\label{inst:0441}
\and Astronomical Institute, Faculty of Mathematics and Physics, Charles University, V Hole\v{s}ovi\v{c}k{\'a}ch 2, 180 00 Prague, Czech Republic\label{inst:0444}
\and ELTE E\"{o}tv\"{o}s Lor\'and University, Gothard Astrophysical Observatory, 9700, Szombathely, Szent Imre H. st. 112, Hungary\label{inst:0448}
\and SII for CNES Centre Spatial de Toulouse, 18 avenue Edouard Belin, 31401 Toulouse Cedex 9, France\label{inst:0451}
\and Institute of Physics and Astronomy, ELTE E\"{o}tv\"{o}s Lor\'and University, H-1117, P\'azm\'any P\'eter s\'et\'any 1A, Budapest, Hungary\label{inst:0458}
\and Dribia Data Research S.L., Pg. de Gr\`acia, 55, 3r 4a, 08007 Barcelona\label{inst:0461}
\and Departamento de F\'{i}sica, Universidad T\'{e}cnica Federico Santa Mar\'{i}a, Vicu\~{n}a Mackenna 3939, San Joaqu\'{i}n, Santiago de Chile, Chile\label{inst:0475}
\and F.R.S.-FNRS, Rue d'Egmont 5, 1000 Brussels, Belgium\label{inst:0505}
\and Villanova University, Department of Astrophysics and Planetary Science, 800 E Lancaster Avenue, Villanova PA 19085, USA\label{inst:0506}
\and INAF - Osservatorio Astronomico di Brera, via E. Bianchi, 46, 23807 Merate (LC), Italy\label{inst:0508}
\and National Astronomical Observatory of Japan, 2-21-1 Osawa, Mitaka, Tokyo 181-8588, Japan\label{inst:0510}
\and Departamento de F\'{\i}sica, Ingenier\'{\i}a de Sistemas y Teor\'{\i}a de la Se\~{n}al, Universidad de Alicante, Carr. San Vicente del Raspeig, s/n, 03690 San Vicente del Raspeig, Alicante, Spain\label{inst:0542}
\and Telespazio Germany for European Space Agency (ESA), European Space Operations Centre (ESOC), Robert-Bosch Strasse 5, 64293 Darmstadt, Germany\label{inst:0554}
\and Centre de Donn\'{e}es Astronomique de Strasbourg, Strasbourg, France\label{inst:0556}
\and Department of Systems Innovation, University of Tokyo, Tokyo, 113-8656, Japan\label{inst:0558}
\and Research Software Engineering, Newcastle University, Newcastle upon Tyne,  NE4 5TG, England, United Kingdom\label{inst:0563}
\and Astrophysics Group, Department of Physics and Astronomy, University of Exeter, Exeter EX4 4QL, United Kingdom\label{inst:0564}
\and naXys, Department of Mathematics, University of Namur, Rue de Bruxelles 61, 5000 Namur, Belgium\label{inst:0571}
\and Harvard-Smithsonian Center for Astrophysics, 60 Garden St., MS 15, Cambridge, MA 02138, USA\label{inst:0572}
\and H H Wills Physics Laboratory, University of Bristol, Tyndall Avenue, Bristol BS8 1TL, United Kingdom\label{inst:0580}
\and Escuela Superior de Ingenier\'{i}a y Tecnolog\'{i}a - Universidad Internacional de la Rioja, Spain\label{inst:0590}
\and Applied Physics Department, Universidade de Vigo, 36310 Vigo, Spain\label{inst:0598}
\and Centro de Investigaci\~{o}n Mari\~{n}a, Universidade de Vigo, CIM/GEOMA, 36310 Vigo, Galicia, Spain\label{inst:0599}
\and University of Hertfordshire, Hertfordshire, United Kingdom\label{inst:0605}
\and Sorbonne Universit\'{e}, CNRS, UMR7095, Institut d'Astrophysique de Paris, 98bis bd. Arago, 75014 Paris, France\label{inst:0617}
\and Department of Earth and Planetary Sciences, Tel Aviv University, Tel Aviv 6997801, Israel\label{inst:0618}
}

\date{Received 7 September 2026 / Accepted 14 November 2026}

\abstract 
{
Stellar mass black holes (BHs) in binary systems provide key constraints on massive-star evolution and supernova mechanisms. The millions of binaries identified in \gaia DR4 now offer an unprecedented opportunity to reveal dormant stellar mass BHs through their dynamical effect on luminous companion stars.}
%
{We present a list of \gaia DR4 binaries with robust orbits that may have dormant BH companions.}
%
%
{We searched the different \gaia DR4 binary catalogues for binaries with highly significant orbits and massive unseen companions, with masses higher than $5\,M_{\odot}$ and more than twice the mass of the luminous star, ruling out a main-sequence star as the unseen massive secondary. }
%
%
{
We constructed a list of 26 high-confidence binary systems hosting a BH, 23 of which were previously unknown.
The list includes 20 binaries with periods of $\sim600$--$3\,000$ days. The periods of the other 6 are shorter than $\sim 200$ days, and they include one very short-period binary with a period of $1.88$ d.
One of the BHs is circled by a white dwarf and two others by subdwarf B (sdB) stars. Most BH masses are below $20\,M_{\odot}$, except for two systems with masses of $\sim31$ (\gaia BH3) and $\sim 37\,M_{\odot}$ (a previously unknown object). Most binaries are at a distance of $1$--$2$ kpc, except for five that are closer than $0.6$ kpc, with one at a distance of only 200 pc. }
%
{\gaia DR4 has increased the number of known binaries with dormant BHs by an order of magnitude, demonstrating the potential of \gaia to detect dormant BH.
Although the detected BH sample is small, it is enough to suggest that the Milky Way might host $10^5$ or more dormant BH binaries.
}


\titlerunning{dormant BH binaries of DR4}
\authorrunning{Gaia Collaboration}
\maketitle
\nolinenumbers 

\section{Introduction}

Stellar mass black holes (BHs) in binary systems 
are key probes of massive-star evolution \cite[e.g.][]{mirabel17, heger23}, supernova mechanisms, and the physics governing binary interactions \citep[e.g.][]{podsi03, Kruckow2024}. To date, the majority of confirmed BHs have been identified in X-ray binaries, where accretion onto the BH generates luminous high-energy emission
\citep[e.g.][]{remillard06,Corral-Santana2016, draghis25}.
However, X-ray binaries are inherently biased towards short-period interacting systems, leaving the predicted population of detached dormant BH binaries \citep[e.g.][]{mashian17, breivik17, chawla22, wagg26} largely undetected. 

The \gaia mission of the European Space Agency \citep{gaia16} provides an unprecedented opportunity to detect dormant BHs through their dynamical effects on luminous companion stars. 
\gaia delivers 
high-precision astrometry for more than a billion sources \citep{lindegren18}, enabling the identification of a few million astrometric binary systems \citep{nss23,DR4-DPACP-297,DR4-DPACP-216}.
Additionally, the Radial Velocity Spectrometer (RVS) on board the satellite
\citep{DR2-DPACP-46}
delivers line-of-sight Doppler velocities for tens of millions of relatively bright stars, allowing for the detection of hundreds of thousands of spectroscopic binaries \citep{nss23,DR3-DPACP-178,DR4-DPACP-297}.
The large number of binaries opens a new window for identifying rare binaries with dormant BH companions, only a few of which were discovered before \gaia \citep[e.g.][]{Giesers2018, Giesers2019,Mahy2022,Shenar2022}.
If the unseen mass is substantially higher than the mass of the luminous star 
and exceeds the maximum neutron-star mass, approximately $2$–$3\,M_{\odot}$ \citep[e.g.][]{oppenheimer39, rhoades74}, 
the system is a candidate host for a dormant BH.

Recent studies have demonstrated the power of the large-scale search for binary orbits. The \gaia DR3 catalogue of the astrometric orbits published in 2022 \citep{nss23}, which was based on data spanning $\sim 1\,000$ days, led to the identification of a few binary candidates with dormant BH companions. Ground-based 
radial velocity (RV) measurements by \citet{El-Badry2023_bh1, El-Badry2023_bh2} confirmed two binaries, \gaia BH1 and BH2, as hosting BHs of $\sim 9\, M_{\odot}$, with orbital periods of 185 and 1277 days, respectively. Larger samples of binaries suspected to host white dwarfs (WDs) and neutron stars were also discovered \citep{Shahaf2024, El-Badry2024_ns, El-Badry2026}.

The preparation of the new catalogues of astrometric and spectroscopic binaries for \gaia DR4, based on 
a dataset that roughly doubles the number of observations and
the temporal baseline relative to DR3, has led to the identification of several dozen additional candidates of dormant BH binaries. This sample is presented here. The candidate list includes \gaia BH3, already reported by \citet{GaiaCollaboration2024}, with an orbital period of 4200 days and a mass of $33\,M_{\odot}$, further demonstrating the potential of \gaia data for detecting non-interacting BHs in wide binaries.

The extended time span of DR4 significantly improves the sensitivity to longer-period systems, enabling the detection of binaries with orbital periods beyond those accessible in DR3, as shown by \gaia BH3. 
The increased number of measurements and the improved processing of the astrometric and spectroscopic data allow us to identify systems with fainter magnitudes, smaller orbital amplitudes, shorter periods, and larger distances that remained undetected in the earlier release.

The candidates presented here were selected from the DR4 Non-Single-Stars (NSS) catalogue \citep{DR4-DPACP-297,2026gdr4.reptE..11A}, with orbital solutions that suggest high-mass unseen companions, with masses higher than $\sim 5\, M_{\odot}$.
A binary like this 
does not necessarily host a BH. The companion might instead be a luminous star whose flux is diluted by the primary or an unresolved short-period inner binary within a hierarchical triple system \citep[e.g.][]{rivinius20,bodensteiner20,mazeh_faigler20, El-Badry2021_lb1, El-Badry2022_unicorn, Jayasinghe2023, Tanikawa2025}. These alternatives must be ruled out before the detection of a BH is claimed.

In addition, some orbital solutions might be spurious due to erroneous measurements \citep[see e.g.][]{bashi22, DR3-DPACP-178, Simon2026,DR3-DPACP-164}. 
We applied selection criteria to reject spurious orbital solutions and
likely hierarchical triple systems.
We assessed the robustness of the orbital solutions using the available astrometric and spectroscopic constraints and performed a few verifications of ground-based RV observations for a subset of the candidates.

Still, we treated the selected systems only as candidates.
We note that unlike previous Gaia releases, the DR4 release includes individual epoch measurements \citep{DR4-DPACP-297}. We therefore encourage an independent reanalysis of the orbital solutions,
together with follow-up ground-based observations to establish the nature of the unseen companions.

This paper is structured as follows: 
\secref{sec:methods}
details the analysis we conducted to build the catalogue of dormant BH binaries,
\secref{sec:table} presents our final list of 
solid candidates,
\secref{sec:interesting} discusses some interesting discovered systems, including the previously known Cygnus X-1, which does not appear in our list, 
\secref{sec:statistical} presents some statistical features of the sample, and
\secref{sec:discussion} briefly discusses our findings.

\section{Methods}\label{sec:methods}

The catalogue of candidate binary systems hosting a BH 
presented here was built by selecting two-body orbital solutions from the DR4 NSS catalogue \citep{2026gdr4.reptE..11A} that is stored in tables \TBOTable and \TBOSuppTable.
These tables contain a few solution types:
 \begin{itemize}
     \item  astrometric solutions,
      \item spectroscopic solutions,
      \item astro-spectro solutions, for which astrometric and spectroscopic epoch data are combined, and
      \item eclipsing binaries.
 \end{itemize}

In this performance verification paper, we only considered astrometric binary solutions with \fieldName{solution_type}=\fieldName{Orbital}, spectroscopic binary solutions with \fieldName{solution_type}=\fieldName{SB1}, and combined solutions with \fieldName{solution_type}=\fieldName{AstroSpectroSB1}. 
We did not consider other types of NSS solutions, such as astrometric accelerations, spectroscopic trends, multiple orbits, or resolved pairs, which require an additional detailed analysis.

\subsection{Astrometric orbits}\label{sec:astroorb}

We started by selecting BH candidates from astrometric orbits \citep{DR3-DPACP-163,DR4-DPACP-216} on the basis of their astrometric mass function, which is defined as
\begin{equation}\label{eq:amf}
f_{M,a}=
\left(\frac{a_0}{\varpi_{\mathrm{corr}}}\right)^3 
P^{-2}\, ,
\end{equation}
%
where 
$a_0$ is the derived semi-major axis of the orbit of the photocentre,
$P$ is the orbital period in years, provided by the solution, and
$\varpi_{\mathrm{corr}}$ is the parallax, 
corrected for the parallax bias 
(\fieldName{tentative_parallax_bias} from the 
\fieldName{gaia_source} table). 

Although the parallax bias estimation was computed for single stars \citep{DR4-DPACP-207}, the validation study presented in \citet{DR4-DPACP-215} showed that parallaxes of astrometric binaries are improved when corrected for this bias \citep[see also][]{Nagarajan2024_bias}. This correction is particularly important for sources with small parallaxes, which would otherwise produce unrealistically high 
mass-function values.
The uncertainty of $f_{M,a}$ was computed by Monte Carlo sampling of the orbital parameters using the uncertainties and the published correlation matrix. We added a Gaussian noise of 7\,$\mu$as to the parallax to take the uncertainty on the parallax bias into account, which according to \cite{DR4-DPACP-207} has a formal uncertainty of 2\,$\mu$as and a systematic error of about 5\,$\mu$as.

For an astrometric binary, the mass function depends on the masses of the components and on their flux ratio \citep[e.g.][]{DR3-DPACP-163}; for an invisible companion, it represents the minimum mass of the unseen companion, which we defined as $M_2$. 
For all astrometric orbits with solution type \texttt{Orbital}, we computed the astrometric mass function and selected sources with $f_{M,a}>2\,M_\odot$. This resulted in a starting sample of 103 sources, including \gaia BH1 and \gaia 
BH2\footnote{In DR3, the \gaia BH2 system was present in the \fieldName{two_body_orbit} table as \fieldName{AstroSpectroSB1} solution. In DR4, the NSS pipeline did not produce a combined solution, resulting in two published solutions---an \fieldName{Orbital} and an \fieldName{SB1} one.} from table \TBOTable, and no source from table \TBOSuppTable. 
We also considered \fieldName{OrbitalPoorlyConstrained} solutions with high mass functions. Of these, 25 have $f_{M,a}>2\, M_\odot$, but the uncertainties are always too large to make these candidates compelling. We did not pursue any further analysis of these sources for which the nature can be assessed with RV follow-up. 
\fieldName{OrbitalAlternative} solutions \citep{DR4-DPACP-223} do not contain any high mass function by construction.

The first step of our analysis was to assess the reliability of the selected astrometric orbital solutions.
As noted by \citet{DR4-DPACP-216}, some astrometric solutions are unreliable because of partially resolved sources, which generate a spurious astrometric signal. A signal like this can easily result in an astrometric solution that is clustered around specific periods that correspond to beat frequencies between the satellite precession period and one year \citep{DR3-DPACP-164}, frequently with high mass functions. 

As suggested by \citet{DR4-DPACP-216}, we used the parameter \fieldName{astro_scanangle_ampl35_over_error} from the DR4 \fieldName{spurious_signal} table, representing the significance of the astrometric signal as function of the scan angle, to identify unreliable solutions. In our sample, 20 sources had \fieldName{astro_scanangle_ampl35_over_error} $>5$ and period shorter than one year and were flagged as unreliable.  

We performed a supplementary test to exclude spurious solutions based on the bootstrap technique \citep{10.1214/aos/1176344552} described in Appendix~\ref{sec:bootstrap}. 
This technique allowed us to identify 56 sources for which we considered the 
published period and/or semi-major axis 
as unreliable.
We also used the phase-distance correlation (PDC) approach of \citet{Binnenfeld2023, Binnenfeld2026} to identify scan-induced spurious periodicities. By statistically accounting for the dependence of the astrometric signal on the scanning angle, this method served as an additional diagnostic of unreliable orbital solutions. Ultimately, none of the solid solutions showed a suspicious scan-angle dependence in the PDC analysis.

We examined the \gaia epoch RVs \citep{DR4-DPACP-240}, where available, and determined whether they vary, as expected from the astrometric orbit. We found 16 sources for which the epoch RVs are incompatible, and 15 of these were also identified as unreliable by the bootstrapping analysis or using the \fieldName{spurious_signal} table. The remaining source, \gaia DR4 4254464831022874240, is analysed in Appendix \ref{sec:spur_rvs}; we consider this candidate to be potentially unreliable.

For all remaining candidates with a reliable orbit, we extracted the epoch photometry, folded with the orbital phase, and looked for the presence of eclipses. Four sources with edge-on orbits show eclipses at the minima of the separation, which excludes a BH companion; they were set as refuted in the sample.

The NSS catalogue provides estimates for masses of the two components of a large fraction of the two-body orbital solutions \citep[see][]{2026gdr4.reptE..11A} in the \fieldName{nss_masses} table. 
Four luminous sources with reliable orbits (\gaia DR4 2013448099637948672, 4104288482014341760, 5350445548988371456, and 5523827331394385536) lack an estimate of their luminous companions. Given their brightness and their moderate astrometric mass functions, we 
classified them as `uncertain' candidates.
We also classified candidates as `uncertain' if the minimum mass of the unseen companion satisfied  $M_{2,min}\le 2\,M_1$, where $M_1$ is the mass of the luminous component. In these cases we cannot rule out the possibility that the visible source is an evolved star or a stripped star, with a main-sequence (MS) companion. 
One of these sources is \gaia DR4 442992311418593664 (HIP 15429), which was identified as a stripped star with a Be companion \citep{2025A&A...701A...9M}; we consequently classified it as refuted. Finally, we classified as `uncertain' \gaia DR4 5476577876477650944, which is a low-mass star with an astrometric mass function and $M_2$ below 3. This might indicate a neutron-star companion. 

For two sources with reliable orbits and high astrometric mass functions, \gaia DR4 482419939396318208 and 2047645660063606144,  the NSS pipeline did not produce an estimate of the mass of the luminous star because according to their position in the Hertzsprung--Russell (HR) diagram, they can be classified as subdwarf B (sdB) stars \citep{1986A&A...155...33H}, which are not covered by the isochrones used in the mass determination pipeline. We assumed for the luminous star of these two sources $M_1=0.45\pm 0.1\, M_\odot$ \citep[e.g.][]{2002MNRAS.336..449H, 2026A&A...707A...6D}. 

Because the masses provided in the \fieldName{nss_masses} were not computed assuming that the companion is dark, we recomputed the value of the mass of the unseen companion $M_2$ for all solid BH cases
using Eq.~15 of \citet{DR3-DPACP-163}. To estimate the confidence interval, we used a Monte Carlo sampling of the orbital parameters and the luminous component mass, $M_1$. 

We found 60 unreliable solutions, 5 
eclipsing or refuted, 17 uncertain candidates, and 19 solid BH cases, in addition to \gaia BH1 and BH2.
Interestingly, the line integral analysis (LIA) \citep{DR4-DPACP-236} independent analysis identified five systems as BH candidates, all of which are included in our list. 

\subsection{RV orbits}\label{sec:SB1}

We considered the $356\,545$ DR4 spectroscopic solutions with \texttt{solution\_type = `SB1'} in the NSS catalogue \citep{DR4-DPACP-270,DR3-DPACP-178,2026gdr4.reptE..11A} and applied the following filters to construct a sample of robust RV orbits:

\begin{itemize}
    \item \fieldName{significance}$>20$,
    \item \fieldName{rv_n_good_obs_primary}$>20$, and
    \item \fieldName{all_source_rvs.grvs_mag}$<13.5$ because the RVS spectra become increasingly noisy for fainter sources.
\end{itemize}

After applying these three thresholds, we were left with $96\,380$ systems. We then cross-matched this sample with the NSS \texttt{nss\_masses} table and retained mass estimates with \texttt{combination\_method = `SB1\_M1'} or \texttt{`ORBITAL\_SB1\_M1'}. 
We subsequently applied three additional criteria for the minimum mass of the unseen companion, $M_{2,\rm min}$ (\fieldName{m2_lower} in the archive):

\begin{itemize}
    \item \textit{I:} The lower estimate of the secondary mass provided by NSS, 
     is
    $M_{2,\rm min}>5\,M_{\odot}$. This reduced the sample to 135 systems.
    \item \textit{ II:} 
    The unseen component 
    remains more massive than the luminous star when three times the uncertainty of both masses, $M_{2,\min}-3\sigma(M_{2,\min})>M_1+3\sigma(M_1)$ is taken into account. We assumed $\frac{\sigma(M_{2,\min})}{M_{2,\min}}=3\frac{\sigma(K_1)}{K_1}$, where $K_1$ is the primary RV semi-amplitude. This reduced the sample to 50 systems.
    \item \textit{III:} We further required $M_{2,\min}>2M_1$, which left 
    8 systems 
    included in our catalogue.
\end{itemize}

Two of the eight systems, \gaia DR4 2922533968571295488 and \gaia DR4 5864966688135985920, lie only marginally above the $M_{2,\min}=2M_1$ boundary, with $M_{2,\min}/M_1\simeq2.23$ and $2.07$, respectively, and were therefore classified as `uncertain' candidates. The luminous mass of a third system, \gaia DR4 2170359438392059776, is poorly constrained, with $\sigma(M_1)/M_1\simeq0.35$. Moreover, its epoch astrometry yields an astrometric orbit with the same period as the RV orbit ($P=49.2$ days). The comparison of the measured RV semi-amplitude with that predicted from the astrometric orbit indicates that the companion must be luminous; consistently, the flux ratio estimated by the NSS pipeline is 0.79. We therefore excluded this system
from our candidate list.

Three systems can be ruled out due to the astrometric motion expected from their relatively long periods and large orbital amplitudes, which are not detected in the epoch astrometry. We note that all three are classified as variable in the archive \citep{DR4-DPACP-244,DR4-DPACP-255}, two of them as Be- or $\gamma$ Cas-type stars. \gaia DR4 5606657871648966016 was ruled out because its photometric modulation clearly displays an eclipse. This analysis left us with only one confirmed candidate, \gaia DR4 6081751760764752640, located on the MS.

\subsection{Combined orbits}

The last group of binary solutions that we analysed was the group with \fieldName{solution_type}=\fieldName{AstroSpectroSB1}, which is the result of the joint fitting of epoch astrometric data and epoch RVs.
Initially, we selected BH candidates on the basis of the astrometric mass function, as defined by Eq.~\ref{eq:amf}, and only considered sources with $f_{M,a}>2\,$\msun. This resulted in a starting sample of 14 sources for \fieldName{solution_type}=\fieldName{AstroSpectroSB1} (including \gaia BH3) from table \TBOTable and one system from the  \TBOSuppTable table.

As done for the astrometric solutions, we cross-matched the sample with the \texttt{spurious\_signal} table to determine whether any solution had \texttt{astro\_scanangle\_ampl35\_over\_error} $>5$ and $P<1$~yr, but we found non. The eccentricity of two sources was higher than 0.98, and they were classified as unreliable.
Similarly, 
we classified all sources (9) for which $M_{2,\rm min}\le 2M_1$ or $f_{M,a} <3$  as 'uncertain'.
We thus had three solid BH cases in addition to \gaia BH3.

The solid candidates from astrometric, RV, and combined orbits constitute 26 solid BH cases, including the already published \gaia BH1, BH2, and BH3. 
They are listed together with their main characteristics in Table~\ref{tab:list}.

\begin{figure*}
    \centering
    \includegraphics[width=\textwidth]{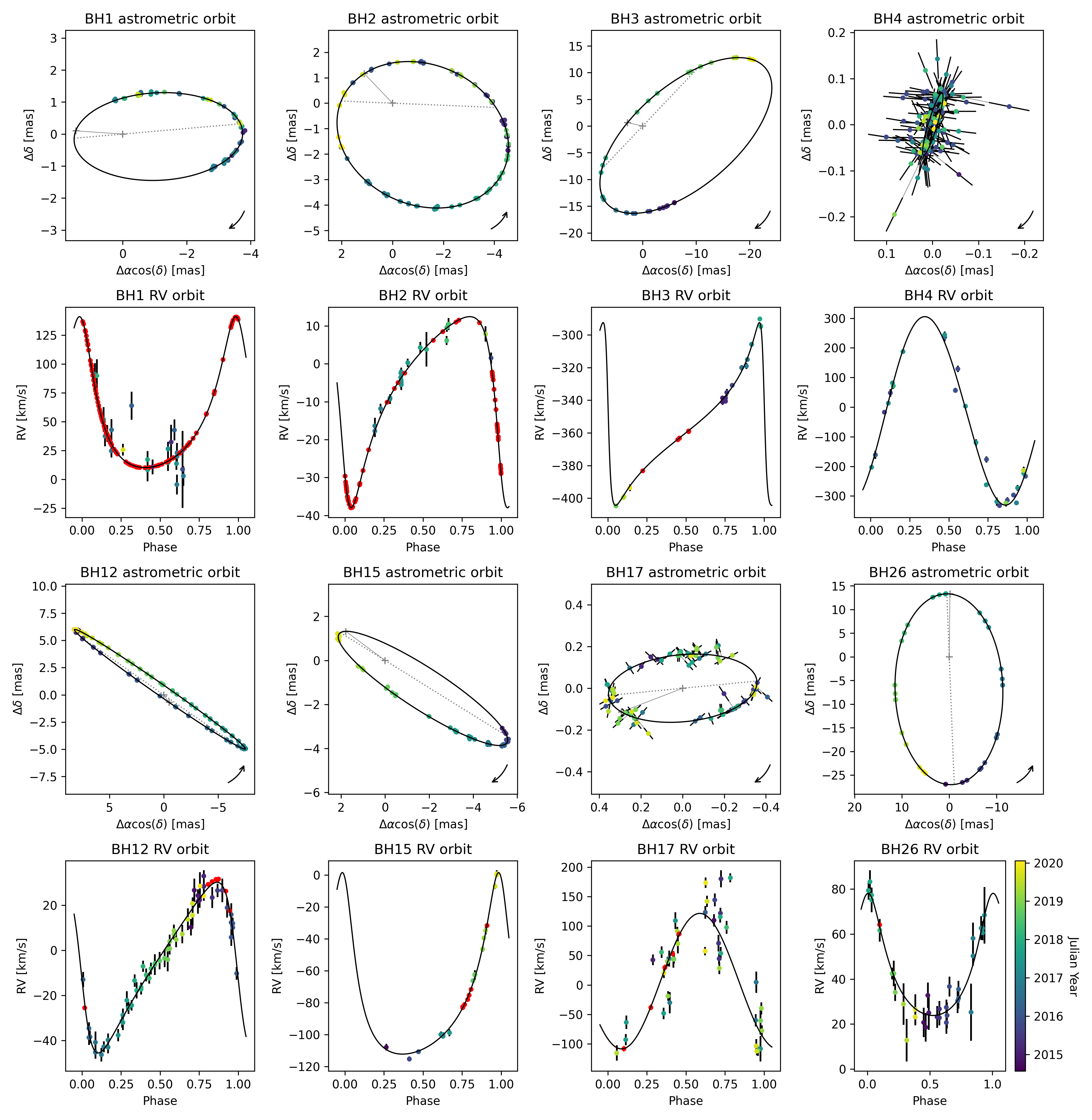}
    \caption{Astrometric and RV orbits for solid candidates with combined orbits, compared with epoch astrometry and RVs. In the astrometric orbit panels, the circles with error bars, colour-coded with the epoch time, show transit-averaged astrometry measurements. The dotted lines show the line of nodes, and the position of the periastron is marked with a plus and is connected to the position of the barycentre, while the arrow shows the sense of the orbital motion. In the RV orbit panels, circles show RV measurements from either \gaia RVS (colour-coded with the epoch time) or ground-based measurements (in red).}
    \label{fig:orbits_1}
\end{figure*}

\begin{figure*}
    \centering
    \includegraphics[width=\textwidth]{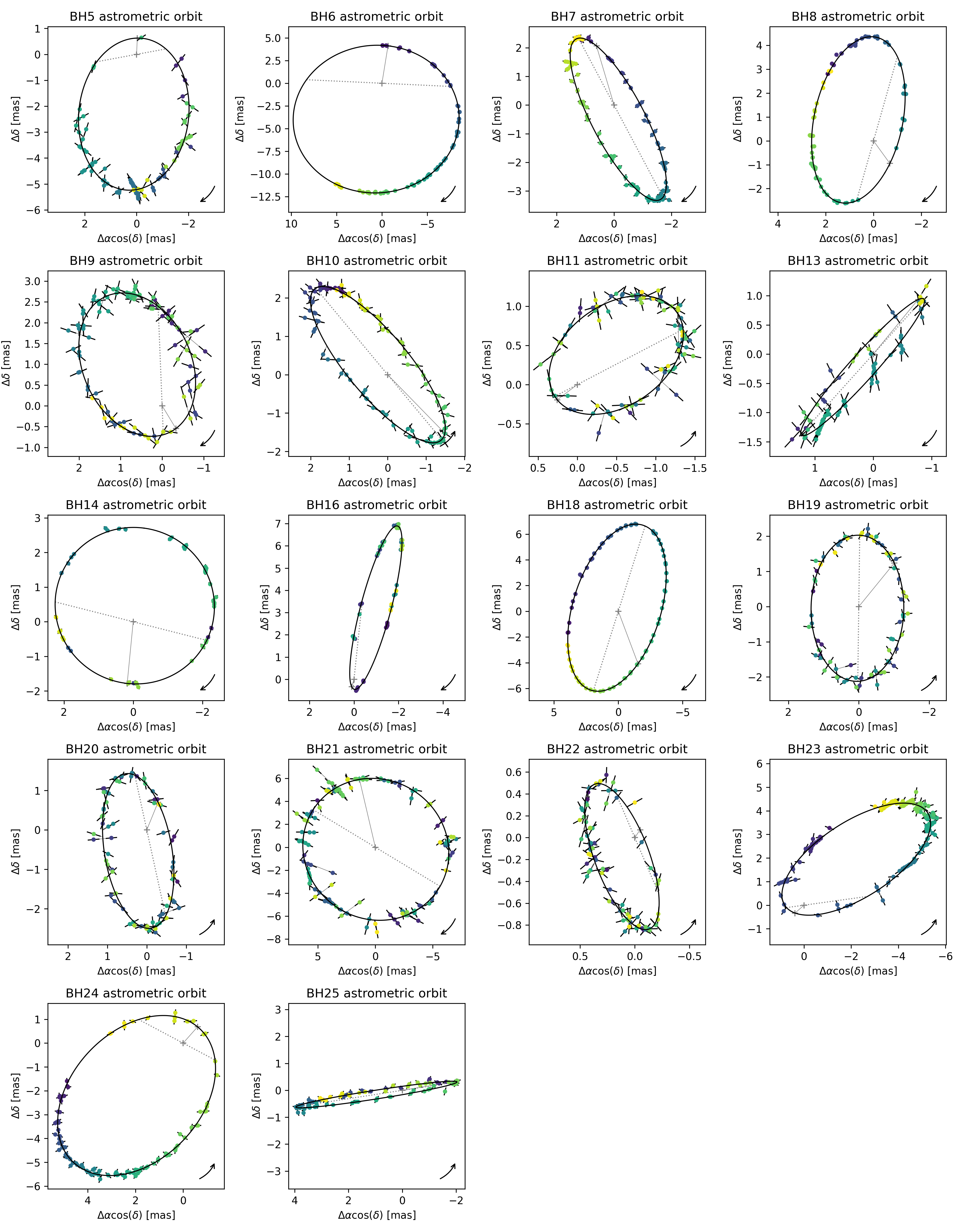}
    \caption{Astrometric orbits for solid candidates with purely astrometric orbits, compared with epoch astrometry, as in Fig.~\ref{fig:orbits_1}.}
    \label{fig:orbits_2}
\end{figure*}

\subsection{Improved orbits}\label{sec:improved}

We recalculated the orbital parameters for a small set of sources of our sample by combining astrometric data and RVs, with the same type of algorithm as used in the NSS pipeline for the \fieldName{AstroSpectroSB1} solutions. The epoch astrometry, extracted from the archive, was binned per transit, using the tool provided by the NSS team.\footnote{Available at \url{https://www.cosmos.esa.int/web/gaia/dr4-nss-tools}.}

The recomputed orbits were produced for \gaia BH1, BH2, and BH3 using RVS and ground-based RVs available in the literature: 
\citet{2024PASP..136a4202N} for \gaia BH1, 
\citet{El-Badry2026}
for \gaia BH2, 
and \citet{GaiaCollaboration2024} 
and \citet{2026A&A...713L...9V} for \gaia BH3. 
We also recomputed combined orbits for \gaia BH4, BH15, and BH17. For BH4 we used only RVS measurements and for BH17 only RVs from this work (\secref{sec:appendix-follow-up}),
while for BH15, we used RVs from the RVS spectra and from this work. The precision of the resulting orbital parameters is higher, which reduces the uncertainty of the mass of the dark companion.
Figures~\ref{fig:orbits_1} and \ref{fig:orbits_2} display the astrometric and RV orbits of the 26 systems.

\subsection{Orbital validation with confirmation RV observations}
\label{sec:appendix-follow-up}

In the course of selecting the sample of BH candidates, we obtained ground-based verification spectra of a few objects, with the aim of   
measuring RVs to validate the \gaia orbital solutions. 
As our cuts for selecting BH candidates evolved after choosing objects for verification, not all the sources we observed are included in the BH candidates catalogue.

We obtained 82 spectra of 15 sources using the
FEROS \citep{Kaufer1999}, HERMES \citep{2011A&A...526A..69R}, and SOPHIE \citep{2008SPIE.7014E..0JP} spectrographs. The details are provided in \appref{app:follow-up}, and Table~\ref{tab:followup_rvs} lists all measured RVs.

\begin{figure*}
    \centering
    \includegraphics[width=\textwidth]{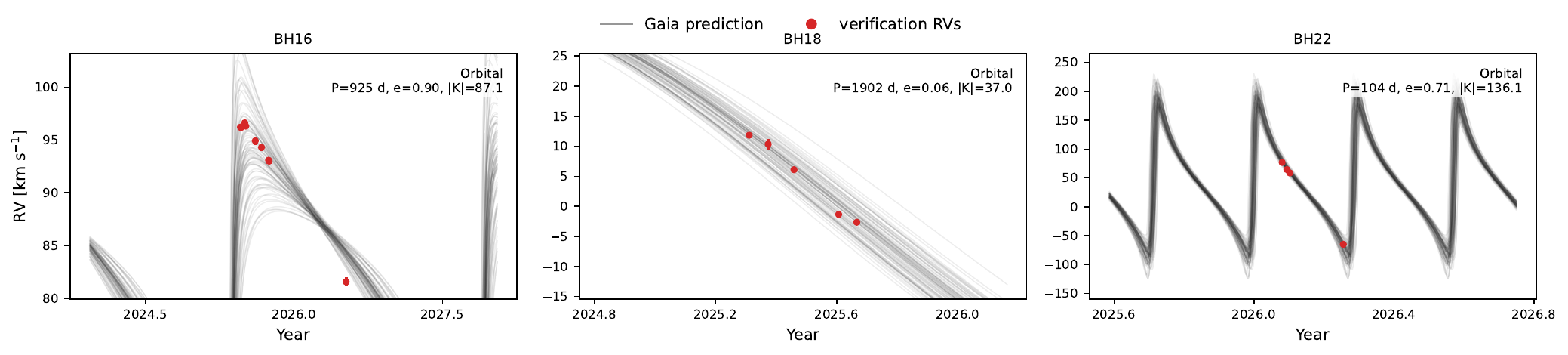}
    \caption{Comparison of ground-based verification RVs (red points) with predictions of the {\it Gaia} astrometric solution (grey lines) for three 'solid' BH candidates with \texttt{Orbital} solutions. The systemic velocity is set to the value that best matched the RVs. The RVs appear to be consistent with the astrometric solutions.  }
    \label{fig:follow-up}
\end{figure*}

Verification RVs for 
`solid' BH candidates are included in \figref{fig:orbits_1}, 
while \figref{fig:follow-up} compares the verification RVs with predictions of the \gaia solution for three other purely astrometric `solid' BH candidates. In all cases, the agreement appears to be good, although the RVs sometimes span only a small fraction of the orbital period of the system. Figure~\ref{fig:follow-up-other} shows similar data for sources we observed that are not in the final sample of `solid' candidates. 

\gaia DR4 4235627310590648832 (BH16) is an astrometric solid candidate, which has a high eccentricity ($e=0.90$), and our observations seem to confirm this high value. 
\gaia DR4 4306674419080509312 (BH17) is the solid astrometric candidate with the shortest period ($P=21.649$ days), and our observations nicely confirm the solution. 
We note that this source displays a regular periodic photometric modulation of $1.04$ days and an amplitude of $\sim1\%$. This is probably due to stellar rotation, consistent with the relatively early type of the star.
\gaia DR4 5318768172295153664 (BH22) has the second-shortest period ($P=104.20$ days) among the astrometric solid candidates, and its orbit is also nicely confirmed by our observations.

\begin{figure}
\centering
  \includegraphics[width=\hsize]{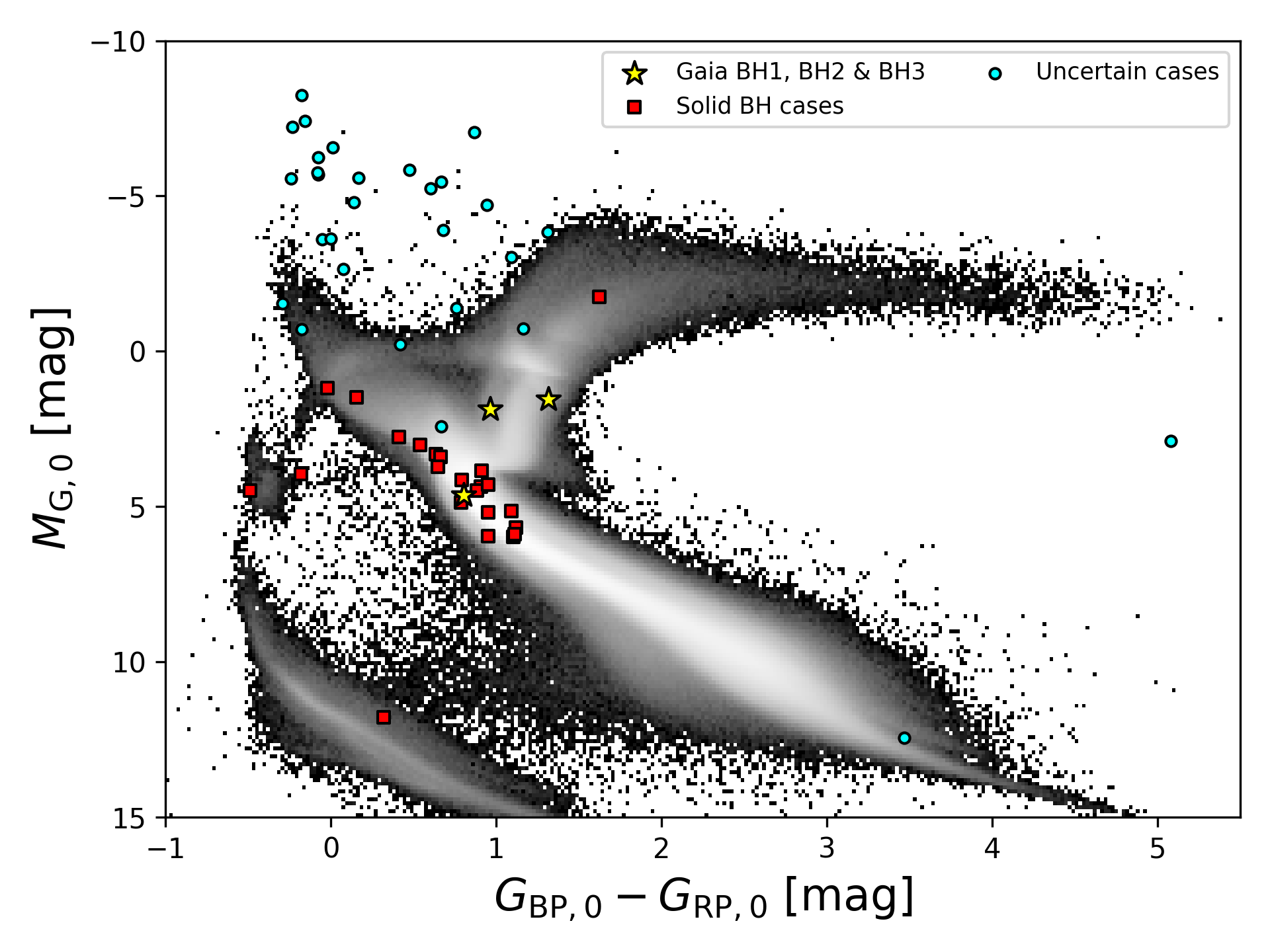}
    \caption{CMD of solid and uncertain BH candidates. The density map in the background shows the CMD of low-extinction stars in the solar neighbourhood.
    }
    \label{fig:hr_candidates}
\end{figure}


\begin{figure}
\centering
  \includegraphics[width=\hsize]
  {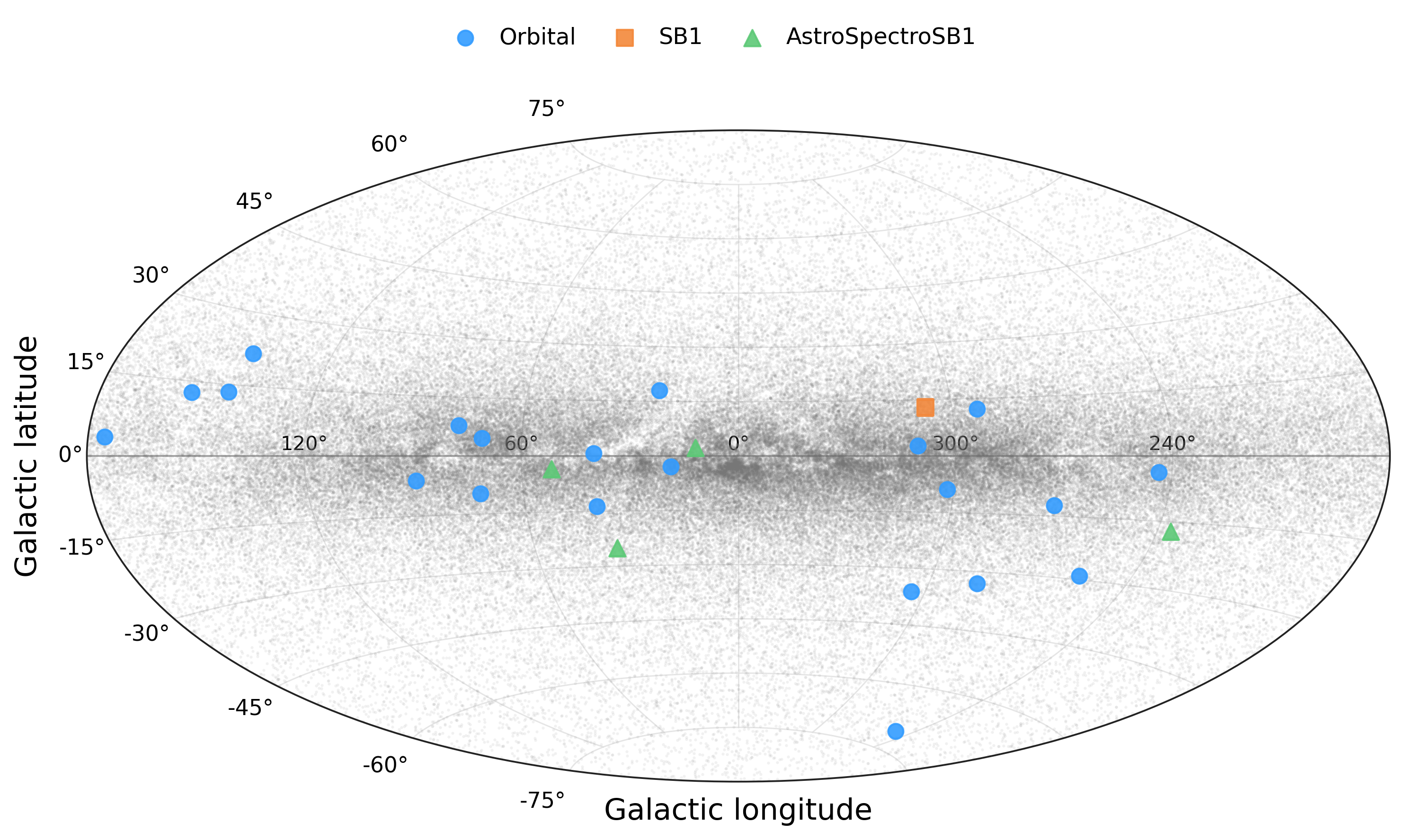}
    \caption{Galactic positions of the 'solid' BH binaries.
    }
    \label{fig:gal_candidates}
\end{figure}

\section{Catalogue of dormant BH in binaries}
\label{sec:table}

As described in the previous sections, we built a catalogue of candidate binary systems hosting stellar BH. Twenty-six of them (including the already published \gaia BH1, BH2, and BH3) are considered as solid, and their main characteristics, including the mass of the dark companion, are reported in Table~\ref{tab:list}.

The full dataset, including uncertain, unreliable, and refuted candidates, for a total of 126 entries is published as part of the \gaia DR4 archive. The detailed description of the archive table is provided in \secref{sec:datamodel}.

Figure \ref{fig:hr_candidates} shows the position of solid and uncertain candidates in the colour-magnitude diagram (CMD). The extinction in the $G$, \gbp\, and \grp\ were extracted from GSP-Phot results from the Apsis pipeline \citep{DR4-DPACP-237} or were estimated from extinction maps of \citet{2022A&A...661A.147L}.
We note that most of the uncertain candidates are brighter than $M_{G,0}=0$.
The Galactic coordinates of the \gaia systems are presented in Fig.~\ref{fig:gal_candidates}.

\begin{table*}
\centering
\caption{Main parameters of the `solid' BH candidates.}\label{tab:list}
\label{tab:solid_bh_candidates}
\scriptsize
\setlength{\tabcolsep}{2.8pt}
\renewcommand{\arraystretch}{1.32}
\begin{tabular}{llccccccccccll}
\hline
\hline
 Name & \gaia DR4  & $G$ & $G_{\mathrm{BP-RP}}$ & \mg & \mh\tablefootmark{a}& $\varpi_{\mathrm{corr}}$\tablefootmark{b} & $P$ & $a_0$ & $e$ & $M_1$ & $M_2$ & Type\tablefootmark{c} & \\
\gaia & \fieldName{source_id}& (mag) & (mag) & (mag) & (dex) & (mas) & (d) & (mas) & & ($M_\odot$) & ($M_\odot$) & \\
\hline
BH1\tablefootmark{d} & 4373465352415301632 & 13.79 & 1.18 & 5.41 & $-0.12$ & ${2.114}\pm 0.012$ & $185.425\pm 0.002$ & $2.651\pm $ 0.024& $0.432275(62)$ & $0.93^{+0.08}_{-0.08}$ & $8.69^{+0.20}_{-0.20}$ & O \\
BH2\tablefootmark{d} & 5870569352746779008 & 12.30 & 1.50 & 1.94 & ${-0.14}$\tablefootmark{e}& ${0.848}\pm 0.007$ & $1276.85\pm 0.22$ & $3.6839\pm 0.0072$ & $0.51744(75)$ & $0.97^{+0.06}_{-0.06}$ & $8.89^{+0.15}_{-0.15}$ & O,S  \\
BH3\tablefootmark{d} & 4318465066420528000 & 11.25 & 1.22 & 2.41 & ${-1.87}$ & ${1.715}\pm 0.012$ & $4399.63\pm 29.11$ & $28.15\pm 0.16$ & $0.7393(16)$ & $0.81^{+0.05}_{-0.05}$ & $31.11^{+0.62}_{-0.60}$ & A   \\
\hline
BH4\tablefootmark{d} & 6081751760764752640 & 13.43 & 0.78 & 4.00 & ${-0.17}$ & ${1.327}\pm 0.018$ & $1.877802(12)$ & $0.071\pm 0.015$ & ${0.031\pm 0.008}$ & $1.12^{+0.02}_{-0.03}$ & ${8.89^{+0.71}_{-0.28}}$ & S   \\
BH5 & 269409795101728128 & 17.08 & 1.66 & 6.31 & ${-1.26}$ & ${0.704}\pm 0.066$ & $1174\pm 13$ & $3.46\pm 0.48$ & $0.79\pm 0.07$ & $0.71^{+0.01}_{-0.00}$ & $12.84^{{+7.58}}_{{-4.80}}$ & O  \\
BH6\tablefootmark{f} & 482419939396318208 & 14.81 & -0.08 & 5.30 & --- & ${1.251}\pm 0.020$ & $2951\pm 276$ & $10.5\pm 1.2$ & $0.49\pm 0.01$ & $0.45^{+0.10}_{-0.10}$ & $9.80^{{+1.67}}_{-1.57}$ & O  \\
BH7 & 1107730481491145216 & 15.36 & 0.84 & 3.73 & ${-0.26}$& ${0.472}\pm 0.021$ & $1821\pm 25$ & $3.183\pm 0.028$ & $0.19\pm 0.02$ & $1.11^{+0.09}_{-0.08}$ & $14.30^{{+1.92}}_{{-1.57}}$ & O   \\
BH8 & 1857856724589659776 & 14.26 & 0.70 & 3.34 & ${-0.03}$ & ${0.656}\pm 0.013$ & $1828\pm 25$ & $3.961\pm 0.059$ & $0.48\pm 0.01$ & $1.31^{+0.08}_{-0.08}$ & $11.01^{{+0.64}}_{{-0.61}}$ & O \\
BH9 & 1967933059893033472 & 16.77 & 1.31 & 4.66 & ${-0.35}$ & ${0.380}\pm 0.039$ & $1333.3\pm 7.1$ & $1.847\pm 0.061$ & $0.64\pm 0.04$ & $0.92^{+0.07}_{-0.06}$ & $10.23^{{+3.39}}_{{-2.32}}$ & O  \\
BH10\tablefootmark{f} & 2047645660063606144 & 16.44 & 0.17 & 4.65 & --- & ${0.439}\pm 0.030$ & $1820\pm 62$ & $2.57\pm 0.07$ & $0.15\pm 0.03$ & $0.45^{+0.10}_{-0.10}$ & $8.88^{{+1.97}}_{{-1.50}}$ & O  \\
BH11 & 2078568806098099840 & 15.71 & 1.06 & 5.42 & ${0.13}$& ${0.876}\pm 0.023$ & $164.13\pm 0.19$ & $0.948\pm0.043$ & $0.66\pm 0.06$ & $0.94^{+0.04}_{-0.01}$ & $7.87^{{+1.05}}_{{-0.92}}$ & O  \\
BH12 & 2898663433685425024 & 12.12 & 0.67 & 3.42 & ${-0.11}$& ${1.818}\pm 0.005$ & $1790.3\pm 2.5$ & $10.558\pm 0.011$ & $0.426\pm 0.001$ & $1.15^{+0.09}_{-0.09}$ & $9.40^{+0.42}_{-0.41}$ & A  \\
BH13 & 3454703849879783936 & 16.32 & 1.36 & 4.65 & ${-0.09}$& ${0.464}\pm 0.042$ & $1147\pm 16$ & $1.572\pm 0.049$ & $0.19\pm 0.05$ & $1.42^{+0.09}_{-0.08}$ & $6.03^{{+1.54}}_{{-1.10}}$ & O  \\
BH14 & 4103755493819511168 & 14.29 & 0.92 & 3.01 & ${0.32}$ \tablefootmark{g}& ${0.555}\pm 0.019$ & $1237.0\pm 3.3$ & $2.356\pm 0.023$ & $0.21\pm 0.01$ & $2.03^{+0.10}_{-0.07}$ & $9.74^{{+0.83}}_{{-0.73}}$ & O  \\
BH15\tablefootmark{d} & 4144158418573343744 & 12.87 & 2.86 & 0.72 & ${-1.29}$\tablefootmark{h}& ${0.369}\pm 0.016$ & $2620.7\pm 3.5$ & $4.60\pm 0.12$ & $0.490\pm 0.012$ & $0.80^{+0.10}_{-0.10}$ & $37.4^{+1.7}_{-1.7}$ & A  \\
BH16 & 4235627310590648832 & 14.34 & 1.12 & 4.80 & ${0.00}$& ${1.235}\pm 0.016$ & $925.48\pm 0.93$ & $4.18\pm 0.19$ & $0.90\pm 0.02$ & $0.91^{+0.05}_{-0.05}$ & $7.59^{{+0.98}}_{-0.88}$ & O  \\
BH17\tablefootmark{d} & 4306674419080509312 & 12.57 & 0.94 & 3.10 & ${-0.01}$ & ${1.281}\pm 0.009$ & $21.6491217(28)$ & $0.358\pm 0.010$ & ${0.002\pm 0.055}$ & $2.18^{+0.20}_{-0.02}$ & ${7.82^{+1.47}_{-1.29}}$ & O &  \\
BH18 & 4631221011454900864 & 14.55 & 0.88 & 4.32 & ${0.03}$ & ${0.901}\pm 0.011$ & $1902\pm 15$ & $6.732\pm 0.064$ & $0.06\pm 0.01$ & $1.01^{+0.08}_{-0.08}$ & $17.23^{{+0.71}}_{{-0.68}}$ & O \\
BH19 & 4649839827835173120 & 16.19 & 1.16 & 5.76 & ${0.32}$ & ${0.821}\pm 0.029$ & $621.99\pm 1.76$ & $2.078\pm 0.036$ & $0.04\pm 0.03$ & $0.86^{+0.07}_{-0.02}$ & $7.05^{{+0.76}}_{{-0.66}}$ & O  \\
BH20 & 4794771545020267136 & 16.37 & 0.96 & 5.98 & ${-0.39}$ & ${0.832}\pm 0.027$ & $585.95\pm 1.36$ & $2.136\pm 0.044$ & $0.43\pm 0.03$ & $0.71^{+0.03}_{-0.00}$ & $7.82^{{+0.81}}_{{-0.71}}$ & O  \\
BH21\tablefootmark{i} & 4967649197068254080 & 18.30 & 0.32 & 11.80 & ---& ${5.019}\pm 0.114$ & $172.78\pm 0.13$ & $6.461\pm 0.092$ & $0.03\pm 0.02$ & $0.37^{+0.03}_{-0.03}$ & $10.24^{+0.79}_{{-0.73}}$ & O \\
BH22 & 5318768172295153664 & 14.67 & 1.01 & 4.77 & ${-0.07}$ & ${1.044}\pm 0.011$ & $104.20\pm 0.05$ & $0.990\pm 0.060$ & $0.71\pm 0.04$ & $0.93^{+0.05}_{-0.07}$ & $12.14^{{+2.00}}_{{-1.78}}$ & O  \\
BH23 & 5370984769776187008 & 16.74 & 1.14 & 6.06 & ${0.06}$& ${0.730}\pm 0.046$ & $2144\pm 116$ & $4.33\pm 0.26$ & $0.85\pm 0.03$ & $0.83^{+0.03}_{-0.03}$ & $7.49^{{+2.10}}_{{-1.78}}$ & O  \\
BH24 & 5599968713481553664 & 16.01 & 0.91 & 5.12 & ${-0.35}$ & ${0.664}\pm 0.026$ & $2117\pm 59$ & $4.222\pm 0.094$ & $0.76\pm 0.01$ & $0.86^{+0.07}_{-0.07}$ & $9.16^{{+1.35}}_{{-1.13}}$ & O  \\
BH25 & 5842914917272391424 & 15.58 & 1.18 & 4.77 & ${-0.10}$& ${0.689}\pm 0.019$ & $1397\pm 13$ & $3.032\pm 0.033$ & $0.32\pm 0.02$ & $0.92^{+0.34}_{-0.08}$ & $7.37^{{+0.67}}_{{-0.61}}$ & O   \\
BH26 & 6905816175086865792 & 13.36 & 1.16 & 6.01 & ${0.16}$& ${3.387}\pm 0.014$ & $1984.4\pm 5.1$ & $20.181\pm 0.032$ & $0.340\pm 0.003$ & $0.83^{+0.02}_{-0.02}$ & $8.13^{+0.87}_{-0.79}$ & A   \\
\hline
\end{tabular}
\tablefoot{
\tablefoottext{a}{Metallicity from the mean XP spectra by the Apsis pipeline. Unreliable values from the archive have been dropped.}
\tablefoottext{b}{Parallax including the bias correction.}
\tablefoottext{c}{NSS \fieldName{solution_type} in the archive. `O'=\fieldName{Orbital}, `A'=\fieldName{AstroSpectroSB1}, `S'=\fieldName{SB1}.}
\tablefoottext{d}{Improved orbit.}
\tablefoottext{e}{Metallicity from the mean XP spectra by the Apsis pipeline.}
\tablefoottext{f}{sdB star.}
\tablefoottext{g}{Metallicity from the ESP-HS module of the Apsis pipeline.}
\tablefoottext{h}{Metallicity from \citet{Andrae2023}.} 
\tablefoottext{i}{WD.}}
\end{table*}


We emphasise  that this catalogue is clearly not complete, primarily because it was built using only two-body orbital solutions from the NSS catalogue. 
More BH candidates can be uncovered by analysing other NSS solution types, most notably long-period systems in astrometric acceleration and spectroscopic trend solutions. 

In constructing the catalogue, we also considered only solutions with a rather high mass function or high companion mass for convenience. These selections might exclude genuine BH-hosting binary systems. 
For example, \citet{2024NatAs...8.1583W} claimed a mass-gap BH in \gaia DR3 3425577610762832384, which is not included in our sample because its mass function is relatively low.

Moreover, a number of filters were applied in the construction of the NSS catalogue to remove spurious solutions. This clearly limits the completeness of the catalogue. Further candidates of BH-hosting binaries might then be found by analysing the archive epoch astrometry and RV data (see e.g. Sect.~\ref{sec:cygx1}).

After the DR3 publication, catalogues of BH candidates were assembled based on summary statistics by \citet{Andrew2022} and \citet{Muller-Horn2026} to overcome the strict filters in the DR3 NSS catalogue. We cross-matched their catalogues with ours, but found no common candidate, with the exception of the already known \gaia BH2 and BH3. Many of their candidates are now present in the DR4 \fieldName{nss_two_body_orbit} table through the improved processing of the astrometric binaries, but none has a high mass function. 
The main reason why the catalogues of \citet{Andrew2022} and \citet{Muller-Horn2026} do not contain any of the new solid candidates of this work is that they both were built by selecting sources with \texttt{rv\_method\_used}=1, that is, sources for which the RV was derived from the combination of the epoch RVs \citep{DR3-DPACP-159}, which is used only for sources with $G_{\mathrm{RVS}}<12$.
Except for BH15, all other solid candidates are on the MS or at fainter absolute magnitudes. The limit $G_{\mathrm{RVS}}<12$ is equivalent to selecting MS sources within $\sim$700pc, which is a very small volume. Only BH12 and BH17 have \texttt{rv\_method\_used}=1 of the candidates on the MS.
It is interesting to note that \texttt{parallax\_over\_error} of BH12 is too low to be selected in the \citet{Andrew2022} and \citet{Muller-Horn2026} catalogues: the orbital motion is large enough to increase the error on the parallax beyond their threshold.

For the red giant branch (RGB), BH15 is the only new solid detection. It was lost in the above catalogues because its RVs did not change significantly in the time range of DR3 because its period is so long.

\section{Interesting systems}
\label{sec:interesting}

In this section, we discuss in short a few interesting BH binaries.

\subsection{\gaia BH4}

\gaia BH4 has the shortest orbital period of the candidates and is the only solid candidate with a spectroscopic solution. Although the source only has an SB1 solution in the \TBOTable table \citep{DR4-DPACP-270}, we found that fitting the source's epoch astrometry recovered a low-significance orbit with a period consistent with the SB1 orbit. This led us to jointly fit the \gaia astrometry and RVs (see Sec.~\ref{sec:improved}), since astrometry can constrain the inclination, and thus, the companion mass. 

The combination of RVs and astrometry yields good constraints for all relevant parameters with a period of $P=1.877802 \pm 0.000012 $ days, implying a BH companion of mass $\simeq$8.9\,M$_{\odot}$. 
We note that the epoch RV from the \gaia RVS shows larger scatter than expected from their uncertainties. This might result from an underestimation of the RV uncertainties due to some red noise in the spectra or to an additional RV variability due to~pulsations, for instance. The first explanation seems more likely.
An underestimation of the epoch RV errors can be the cause of the non-zero eccentricity and its small associated uncertainty.
\begin{figure}
\centering
  \includegraphics[width=0.8\hsize]{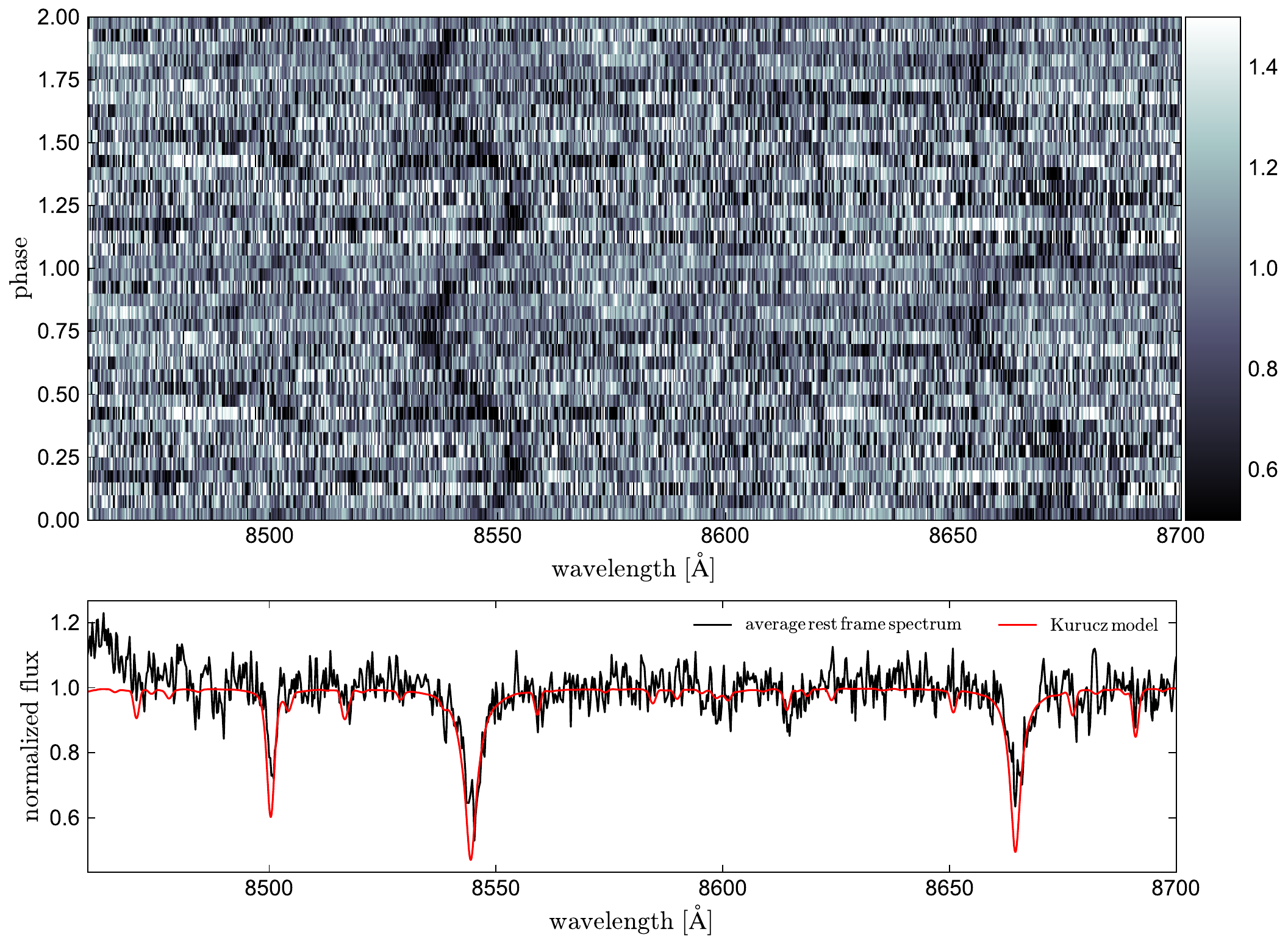}
    \caption{Top: Trailed RVS spectra of BH4 binary, sorted by orbital phase. Bottom: Mean rest-frame spectrum, with a Kurucz model spectrum overplotted in red (see text). 
      }
    \label{rvs-spectra-6081751760764752640}
\end{figure}
\begin{figure}
\centering
  \includegraphics[width=0.7\hsize]{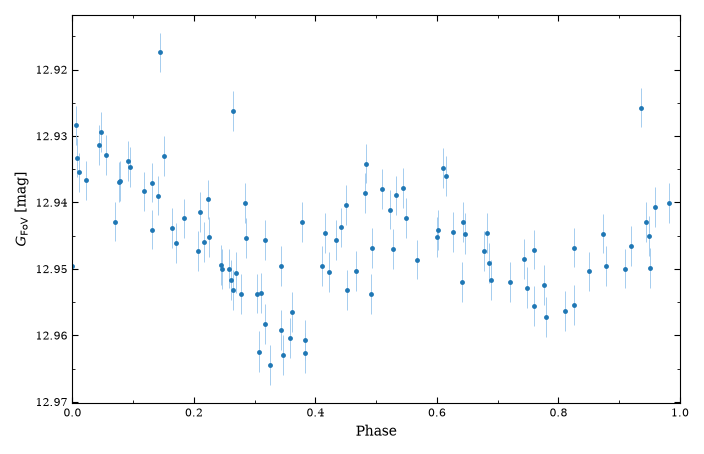}
    \caption{\textit{Gaia} G photometry of Gaia BH4, folded with a period of $1.87788$ days. }
    \label{fig:Gaia_G_folded_DR4-6081}
\end{figure}

The upper panel of Fig.\,\ref{rvs-spectra-6081751760764752640} shows the trailed RVS spectra. The orbital motion is obvious for the \ion{Ca}{II} triplet and for a few weaker metal lines. The lower panel shows a comparison of the mean rest-frame spectrum to a \citet{2005MSAIS...8...14K} model, with $T_{\rm eff} = 5750\,{\rm K}$, $\log\left(g/[{\rm cm\,s^{-2}]}\right)=4.5$, and solar abundances. It looks very much like a normal solar-type star. 

\gaia BH4 was also identified as solar-like variable based on its \gaia light curve. 
An independent analysis yielded a photometric period of
$P=0.938942\pm 0.0000078$ day. Twice this period,
$P_{\rm phot}=1.87788$ days, 
is consistent with the orbital period derived from the spectroscopic and astrometric measurements. 
Figure\,\ref{fig:Gaia_G_folded_DR4-6081} shows the \gaia epoch G-band photometry folded with twice the photometric period, with an amplitude of $\sim 0.01$ of the average flux. 

Assuming the photometric variability is dominated by ellipsoidal variation, we can connect it to the physical parameters of the binary,
\begin{equation}
A_{\rm ellip} \simeq \alpha \, \frac{M_2}{M_1} \left(\frac{R_1}{a}\right)^3 \sin^2 i \, ,
\end{equation}
where $\alpha$ is a coefficient of order unity that depends on limb- and gravity-darkening \citep[e.g.][]{Morris1993}.  
For the adopted binary parameters, the expected ellipsoidal semi-amplitude is approximately $0.6$\% for an orbital inclination of \(90^\circ\) and \(\alpha=1.3\). 
The high RV amplitude of $\sim 300$ km/s (see Fig.~\ref{fig:orbits_1}) implies a beaming variability \citep[e.g.][]{Beaming07, Beaming10} of $0.4$\%, modulated with the orbital period. The combination of the two effects necessitates a light curve of the system with a high signal-to-noise ratio (S/N) and careful analysis to further constrain the system.

\subsection{\gaia BH15}
 
\gaia BH15 likely hosts the most massive BH of the sample, with a mass of $\simeq 37.4\,M_\odot$.
According to our parallax estimation, the star is located at $2.76$ kpc in the direction of the Galactic bulge in the Sagittarius constellation. The source has an \fieldName{AstroSpectroSB1} solution, with \gaia RVS data covering most of its orbit (Fig.~\ref{fig:orbits_1}). The orbital solution is also validated and improved by ground-based RVs. 
The GSP-Phot pipeline derived a distance of $4.1$ kpc, overestimating the luminosity and temperature, and, consequently, the mass of the primary ($4.38M_\odot$). 

\begin{figure*}
\centering
  \includegraphics[width=\hsize]{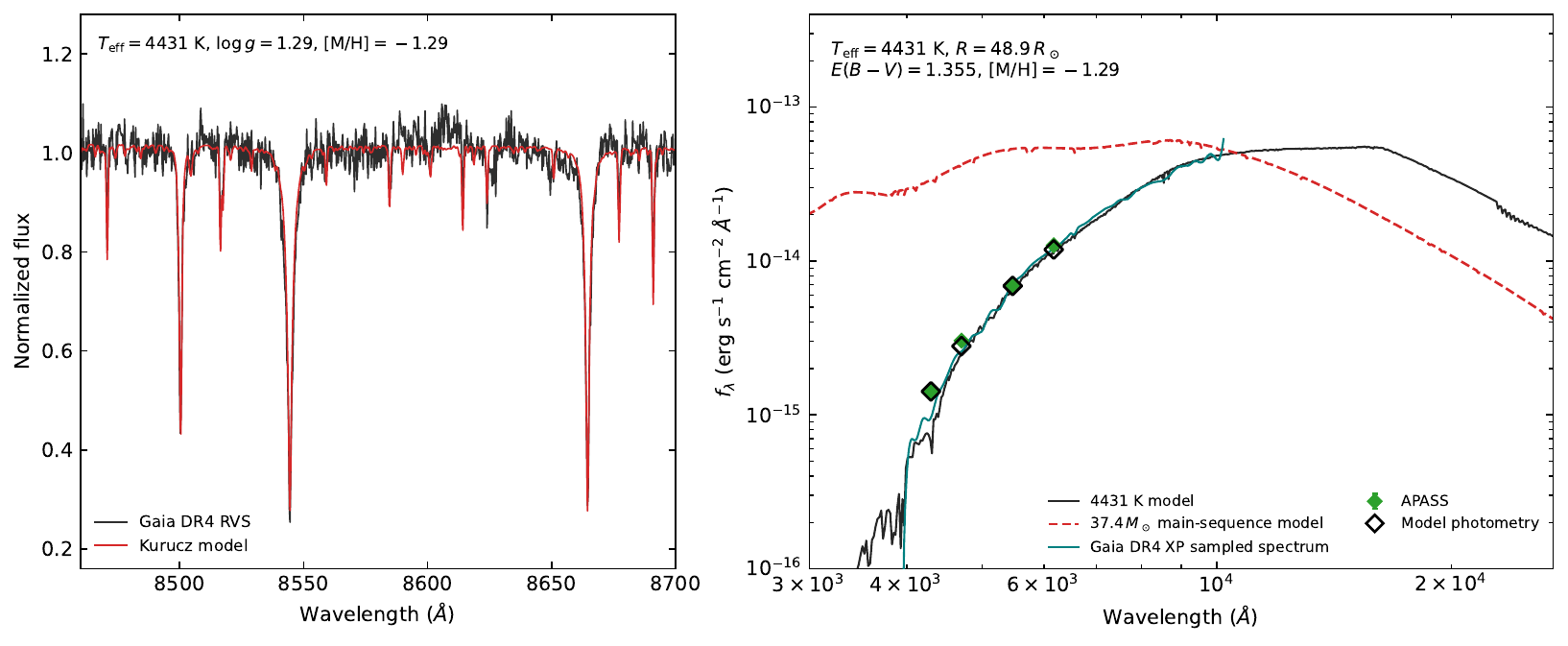}
    \caption{Left: RVS mean spectrum of \gaia BH15 compared with a Kurucz model spectrum \citep{2005MSAIS...8...14K}. The luminous star appears to be moderately metal poor and high on the giant branch. Right: Broadband SED and models. The SED is well fit by a single-star model with $R \approx 50\,R_\odot$. The dashed red line shows the predicted SED of an MS companion of the orbit-implied mass, which would be significantly brighter than the giant itself. 
    }
    \label{fig:rvs_spec_4144}
\end{figure*}

The metallicity provided by GSP-Phot is metal rich ($[\mathrm{M/H}]=0.14$), in contrast with the value estimated by GSP-Spec ($[\mathrm{M/H}]=-1.85$). 
\citet{Andrae2023} inferred $T_{\rm eff} = 4431$\,K, $\log\left[g/\left({\rm cm\,s^{-2}}\right)\right] = 1.29$, and $\rm [M/H] = -1.29$ from the DR3 XP spectrum, and these parameters match the DR4 RVS spectrum well (Fig.~\ref{fig:rvs_spec_4144}, left panel). Fitting the source’s broadband spectral energy distribution (SED) with this temperature and an extinction prior from the \citet{Green2019} 3D dust map, we found a best-fit extinction $A_V = 4.2 \pm 0.1$ and a radius $R= (49\pm 1)\,R_\odot$ (Fig.~\ref{fig:rvs_spec_4144}, right panel). Comparing these parameters to the MESA Isochrones and Stellar Tracks (MIST) evolutionary models \citep{Choi2016}, we inferred the mass of the luminous star to be $M_1=0.82_{-0.05}^{+0.03}\,M_{\odot}$. We inflated the uncertainties  to account for systematic uncertainties in the evolutionary models and adopted $M_1=0.8\pm 0.1\,M_\odot$. In summary, the primary star appears to be a low-metallicity luminous giant, and the GSP-Phot parameters are unreliable. 
Using this estimate of $M_1$, we obtained a BH mass of $37.4^{+1.7}_{-1.7}M_\odot$.

We computed the orbital motion of this system in the Galaxy, assuming the Milky Way gravitational potential from \citet{2017MNRAS.465...76M}. We found that the source has a low-energy retrograde orbit ($E=-2.03\times 10^5$ km$^2$ s$^{-2}$, $L_z=-141.3$ kpc \kms)\footnote{We use the same conventions as in \citet{2019MNRAS.488.1235M}.} in the Galaxy, with an apogalacticon at 5.6\,kpc and a perigalacticon at 0.3\,kpc from the Galaxy centre, so the system belongs to the inner region of the Galaxy.
This is in contrast with \gaia BH3, which has a high-energy retrograde orbit ($E = -1.29 \times 10^5$ km$^2$ s$^{-2}$, $L_z=-2.3 \times 10^3$ kpc \kms) and belongs to the cold stream ED-2 \citep{GaiaCollaboration2024,balbinot24}.

\citet{2021MNRAS.500.1385H} provided evidence of a population of accreted metal-poor stars in the inner region of the Galaxy, characterised by low-energy orbits. This population is likely the remnant of a satellite accreted in the first few billion years of the Galaxy’s existence, in addition to the population of low-metallicity stars born in situ. This raises the intriguing possibility that Gaia BH15, like Gaia BH3, is an accreted object. This possibility can be assessed by measuring the abundance pattern \citep[see][and reference within]{2021MNRAS.500.1385H}. However, the spectra we obtained do not have the quality needed for such an analysis.

\subsection{\gaia BH6, BH10, BH17, and BH21}

The stellar components of \gaia BH6 and BH10 appear to be hot subdwarfs according to their colour and luminosity. 
The \gaia light curve of BH10 reveals that the source is variable at the $\sim 0.01$ mag level, without a clear periodicity, and it was classified as an sdB variable by the \gaia variability pipeline. 
Interestingly, BH10 can be associated with the X-ray source 2SXPS J195054.5+354149, a relatively hard X-ray source in the {\it Swift} point-source catalogue \citep{Evans2020}. This source has an inferred unobscured flux of $F_{X}=\left(8.3\pm3.5\right)\times10^{-14}\,{\rm erg\,s^{-1}\,cm^{-2}}$ at 0.3-10 keV; at the 2.3 kpc distance of BH10, this corresponds to a luminosity of $L_X \simeq 5\times 10^{31}\,\rm erg\,s^{-1}$, which is unlikely to be intrinsic to the sdB. The angular separation between the \gaia source and the X-ray source is only 0.4 arcsec, while the X-ray 90\% positional uncertainty is 3.6 arcsec. 

To estimate the chance alignment probability, we calculated the density of X-ray sources within 25' of BH10 in the 2SXPS catalogue. Limiting our analysis to regions observed with a depth similar to that of BH10, we found an X-ray source density of $\Sigma_{X}=160\,{\rm deg^{-2}}$. Considering BH10 alone, this implies a probability of $\pi\left(3.6''\right)^{2}\Sigma_{{\rm X}}\approx0.05\%$ that BH10 falls within the 3.6'' {\it Swift} error circle by chance. Multiplying this probability by 26 to account for the look-elsewhere effect associated with searching for X-ray counterparts to 26 BHs would raise this to 1.3\%, which is still rather low. This suggests that BH10 is indeed likely to be physically associated with the X-ray source. However, given the typically weak winds of sdB stars and wide separation between the BH and sdB, the physical origin of the X-rays is unclear. One possibility is that the sdB has a closer companion, such as a WD or an M dwarf, making the system a triple. In this case, we expect coherent periodic variability in the light curve, which is not observed. Alternatively, the BH might be accreting gas still bound to the binary after a recent mass transfer event. We encourage further follow-up to understand the system better.

\gaia BH17 has an orbital period of 21.6 d and an eccentricity consistent with zero ($e = 0.002 \pm 0.055$). At this period, tidal forces acting on the star are expected to be too weak to have circularised the orbit after the BH formed. The near-circular orbit therefore suggests that the BH was born with little mass loss and only a small natal kick, since either would have induced a significant eccentricity (see discussion below). This system might thus place useful constraints on the physics of BH formation.

The stellar component of \gaia BH21 is classified as a WD based on its CMD location. The source falls on the upper envelope of the WD cooling track (Fig.~\ref{fig:hr_candidates}), indicating a low mass and a history of mass transfer. We fit the source's broadband SED with models for hydrogen-atmosphere WDs from \citet{Koester2010}, inferring a mass of $M_1 = (0.37\pm 0.01)\,M_\odot$, an effective temperature $T_{\rm eff} \approx 8600\,\rm K$, and a surface gravity $\log\left(g/[{\rm cm\,s^{-2}}]\right) \approx 7.43$. To account for systematic uncertainties in the models, we inflated the uncertainty to $M_1 = (0.37\pm 0.03)$ in our fits. BH21 is the nearest object in our sample at a distance of $\sim 200$ pc, and it is currently the nearest known BH to Earth. 

\subsection{Cygnus X-1}\label{sec:cygx1}

The archetypal BH binary Cygnus X-1,
\gaia DR4 2059383668236814720, which
hosts an O9.7 supergiant in a 5.6-day orbit \citep[e.g.][]{orosz11, miller-jones21}, does not have an astrometric orbital solution in \gaia DR4 because of its short period, and it was therefore not included in our analysis. However, when we folded the \gaia epoch astrometry of the luminous star with the known orbital period, we recovered an astrometric orbit with a semi-major axis of $0.043\pm 0.011$ mas, 
consistent with the value of \citet{miller-jones21}. 
We obtained a parallax of $0.4575\pm0.0087$ mas, and after we corrected for the parallax bias, we obtained $0.507$ mas, which is within $1\,\sigma$ range of the  parallaxes derived from the Very Long Baseline Array (VLBA) \citep[$0.46\pm0.04$ mas][]{miller-jones21}. A detailed analysis of this fascinating binary is beyond the scope of this paper.

\section{Statistical features of the BH sample}
\label{sec:statistical}

\begin{figure*}
    \centering
    \includegraphics[width=\textwidth]{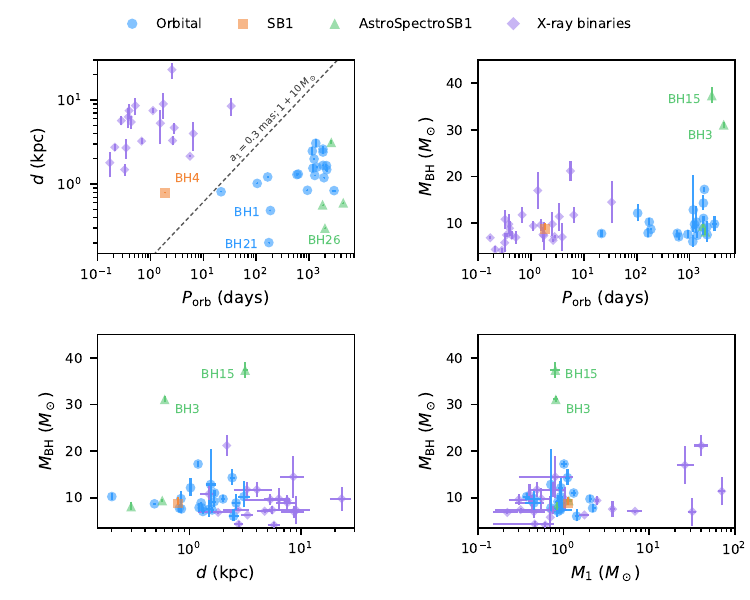}
    \caption{Basic properties of the 26 solid BHs compared to literature 19 BH X-ray binaries (purple). The blue, green, and orange symbols show Orbital, AstroSpectroSB1, and SB1 solutions, respectively. The dashed line in the top left panel shows a $0.3$ mas photocentre semi-major axis for a $1\,M_\odot$ star orbiting a $10\,M_\odot$ BH. Compared to X-ray binaries, the \gaia BH binaries have longer periods and closer distances. The BH mass distribution peaks at $8-10\,M_\odot$ but includes two objects above $30\,M_\odot$. The properties of the SB1 system BH4 are similar to those of the X-ray binaries.}
    \label{fig:statistics}
\end{figure*}

In Fig.~\ref{fig:statistics} we plot some features of the sample of 26 binaries and compare them to the sample of 19 X-ray binaries in the Milky Way and nearby galaxies with well-determined orbital periods and BH masses \citep[e.g.][]{remillard06, MacLeod2023}. Several features are worth highlighting.

\begin{itemize}[nosep]
\item 
The orbital periods of most X-ray binaries (except GRS 1915+105) are shorter than $10$ days, whereas the orbital periods of most \gaia binaries are $\gtrsim 100$ days.
This reflects the fact that the X-ray luminosity of the binaries is generated by accretion onto the compact object; only short-period binaries can support mass transfer onto the BH.  The properties of the SB1 system BH4 are similar to those of most of the X-ray binary population, but it is closer to the Sun than any X-ray binary. It can be regarded as an X-ray binary progenitor.
\item Most of the \gaia binaries are found at closer distances than the X-ray binaries, implying that they are an intrinsically more common population. 
\item 
The periods of only six of the \gaia binaries are shorter than 500 days, 
and all of them are found at distances closer than $\sim1$ kpc because the angular amplitudes of the astrometric orbits of short-period systems are too small (see the dashed line at the distance-period panel). Another reason is
the filter on the parallax significance applied in the NSS pipeline.
\item 
The periods of the two most massive BHs in the sample, \gaia BH3 and BH15, are between the longest periods in our list. 
It is not possible to conclude here whether this is a coincidence or reflects a genuine feature of how low-metallicity binary systems hosting massive BHs form, that is, by dynamical interactions in clusters or via isolated binary channel \citep[see][for discussion on the formation of the \gaia BH3 system]{2024OJAp....7E..38E,MarinPina2024,Iorio2024}.
\item Almost all \gaia BHs have luminous stars with masses $M_1\sim 1\,M_\odot$, while the X-ray binaries span a much wider mass range. This at least in part reflects the sensitivity of the \gaia satellite and the approach we used to select BH candidates. 

\end{itemize}

\begin{figure}
\centering
  \includegraphics[width=\columnwidth]{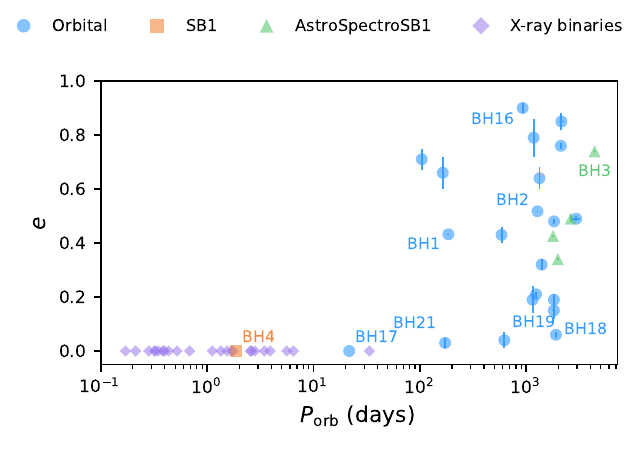}
    \caption{Period--eccentricity relation for the 26 solid BHs and X-ray binaries from the literature. Several individual objects discussed in the text are labelled.}
    \label{fig:e_P}
\end{figure}

Figure~\ref{fig:e_P} presents the eccentricity versus period of the two samples. The eccentricities of all binaries with periods shorter than $\sim 10$ days are consistent with zero, whereas the eccentricities of binaries with periods longer than $100$ days are spread over the whole [0,1] range. In between, in the range of $10$--$100$ days, lies only one dormant system, BH17, and one micro-quasar X-ray binary, GRS 1915+105 \citep{Steeghs13}, with a K-giant luminous star; their orbits are both almost circular. 
The observed eccentricity distribution and its dependence on the orbital period is clearly subject to observational biases, as noted, for example, by 
\citet[][]{Wu2025},
who claimed that the \gaia sensitivity to astrometric and spectroscopic orbits declines at high eccentricity. 

\section{Discussion}
\label{sec:discussion}

We constructed a list of 26 binaries with robust orbits that host dark companions with masses that indicate that the companions are BHs. 
\gaia DR4 has increased the number of known binaries with dormant BHs by an order of magnitude, and we anticipate additional discoveries by exploiting the \gaia data in the coming years. 

The sample includes one BH that is orbited by a WD, and two others are orbited by sdB stars. This is expected because we expect that most BH binaries, with optical stars below $\sim 8 M_{\odot}$,
end up as BH-WD systems. Because WDs are intrinsically faint, BH-WD binaries can only be detected at close distances and are likely underrepresented in the sample. sdBs are more luminous than WDs, but are short lived ($\sim 100$ Myr), so our discovery of two such objects suggests that they form frequently. 

Most BH masses in the sample are lower than $20M_{\odot}$, except for two objects, whose masses are $\sim30$ and $40M_{\odot}$. These two binaries display low metallicities that might reflect some particular evolutionary tracks
\citep[e.g.][]{balbinot24,2026A&A...713L...9V}. It is interesting that $\sim 10\%$ of the detected BH binaries host relatively massive BHs. 
%
The high masses we find are not simply a consequence of a selection bias favouring more massive BHs.
The published sample of astrometric binaries is limited to sources with $\varpi/\sigma(\varpi)>7$ \citep{DR4-DPACP-216}, while the semi-major axis of all BH-hosting systems with $P>1/\sqrt{f_{M,a}}$ years is larger than their parallax. As a consequence, the distance at which BH candidates can be discovered is in most cases dictated by the parallax precision and not by their mass.
We have to wait for \gaia DR5 \citep[e.g.][]{brown25}, which will further increase the BH binary sample,
to further study the mass distribution of BH in binaries with optical companions. 
It would then be interesting to  compare this distribution with that derived from gravitational-wave studies \citep[][]{abbott23,Bouhaddout25PhRvD,Fishbach26}, although the latter present masses of binaries that host two massive components, while the binaries considered here have an optical star with relatively low mass.  

Most of the BH binaries were detected by this work at distances of $1$--$2$ kpc, except for five systems within $0.6$ kpc, one of them at only $200$ pc. To obtain an order-of-magnitude estimate of the number of dormant BH binaries in the Galaxy, we compared the number of BH systems detected within $1$ kpc with the total number of stars in that volume. Assuming this ratio is typical throughout the Galaxy, we then scaled the BH binaries to the total number of stars in the Galaxy. We used the number of stars, most of which are M stars, only to scale our search volume to the whole Galaxy.

The sample of dormant BH systems with orbital periods of $\sim2000$ d includes $13$ binaries within $2.5$ kpc. For a thin Galactic disc in which the number of systems scales as the square of the distance, this corresponds to approximately two such binaries within $1$ kpc. The \gaia\ catalogue contains $\sim4\times10^{5}$ stars within $0.1$ kpc (\gaia\ Collaboration et al. 2026), implying $\sim10^{7}$--$10^{8}$ stars within $1$ kpc. This yields an occurrence rate of $\sim10^{-7}$ dormant BH binaries in this period range per star within $1$ kpc.  
For a Galaxy of $\sim10^{11}$ stars, this suggests $\sim10^{4}$ long-period dormant BH binaries at least. If a comparable number of systems with orbital periods shorter than $500$ d exists, as suggested by the nearby detections, the Galactic population of dormant BH binaries would be a few times $10^{4}$ at least.

These estimates remain highly uncertain, mainly because of the uncertainty in the total number of stars in the Galaxy. Furthermore, the metallicity dependence of the BH frequency is not clear, and nothing is known so far about dormant BH binaries with orbital periods longer than $\sim3000$ d and BHs around M stars. These factors are expected to become better known with \gaia\ DR5.

For comparison, 18 of the currently known X-ray binaries are located at distances between 1 and 10 kpc. A naive comparison therefore suggests a substantially lower space density than was inferred for dormant BH binaries. However, this does not imply the frequency of short-period BH binaries because the X-ray emitting phase only represents a relatively short stage in the evolution of these systems. 

In this context, we discovered only one short-period binary that hosts a BH with $\sim 8.9 M_{\odot}$---\gaia BH4, with a period of $\sim 1.88$ d. We have shown that the \gaia photometry modulation of this star is consistent with an ellipsoidal modulation. 
Interestingly, \citet{green23} analysed the Transiting Exoplanet Survey Satellite (TESS) 
\citep[][]{Ricker15} light curve of \gaia BH4 and did not identify this system as an ellipsoidal variable. On the other hand, our analysis of \gaia photometry suggests that \gaia BH4 could have been identified as a BH-binary based on photometry alone, an idea already suggested by \citet{gomel21,gomel2021_I}. 

 \citet{green25} analysed all TESS stars that they identified as ellipsoidal variables and found no indication of a star that might host a BH candidate. They suggested that the frequency of short-period binaries with BH companions is
less than one in $10^5$ solar-type stars in the solar neighbourhood, which is consistent with our finding of only one such short-period binary out of all \gaia DR4 SB1s stars. 
\gaia BH4 is a good example of how three types of observations (astrometry, RV, and photometry, all within the \gaia data) can contribute to the identification and study of BH-binaries.

The combination of the X-ray and the \gaia BH binaries shows a clear dependence of the eccentricity on the orbital period. All binaries with periods shorter than 10 days are circular, probably reflecting the tidal evolution  \citep{mathieumazeh88,bashi23} that took place after the formation of the BHs within these binaries. Most binaries with periods longer than 100 days are eccentric, but the eccentricities  of a few objects are close to zero. In between, in the range of $10$--$100$ days, there are only two systems, both with circular orbit. 
The circularity of the long-period binaries might suggest that their present-day eccentricity was not generated by tidal evolution, but by their formation and early dynamics.

As explained, we also used dedicated ground-based RV observations to validate the candidacy of some binaries. In the future, observers are invited to continue this effort to confirm the 26 binaries and the suspected systems in order to purify and enlarge the sample of known BH binaries. This includes deriving the SED of these binaries in order to ensure that the unseen companion really is a dark component, and precise RVs to ensure that the unseen companion is not a close binary itself. 

Many models have been proposed \citep[e.g.][]{Rastello2023, Gilkis2024, Fantoccoli2024, Li2024, Iorio2024, MarinPina2024, DiCarlo2024, Generozov2024, Kotko2024, Tanikawa2025,  Kruckow2024, Naoz2025,2026A&A...713A..58M, 2026A&A...712A.161M, 2026ApJ..1006...13O} 
to explain the formation of \gaia BH1, BH2, and BH3.
Together with other recent ground-based discoveries 
\citep[e.g.][]{Giesers2019, Mahy2022, Sahu2022, Mroz2022, Lam2023},
our sample constitutes a diverse sample of BH binaries 
that
can provide valuable constraints 
on their formation and evolution. 
This is especially valuable because common wisdom assumes that the BH progenitors were high-mass stars ($20$--$50\, M_{\odot}$) that passed through a supergiant phase with radii up to $\sim 1000\, R_{\odot}$
\citep[e.g.][]{hurley00}. This far exceeds the present-day separation, and in particular, the periastron distance of these systems.

\begin{acknowledgements} 
We are deeply thankful to the referee for the thoughtful comments. This work presents results from the European Space Agency (ESA) space mission {\it Gaia}. {\it Gaia} data are being processed by the {\it Gaia} Data Processing and Analysis Consortium (DPAC). Funding for the DPAC is provided by national institutions, in particular the institutions participating in the {\it Gaia} Multilateral Agreement (MLA). The {\it Gaia} mission website is \url{https://www.cosmos.esa.int/gaia}. The {\it Gaia} archive website is \url{https://archives.esac.esa.int/gaia}. The detailed list of acknowledgements for the {\it Gaia} mission and data processing can be found in \citet{DR4-DPACP-297} and at \url{https://gea.esac.esa.int/archive/documentation/GDR4/Miscellaneous/sec_acknowl}. Instructions for how to acknowledge the use of {\it Gaia} data are given at \url{https://www.cosmos.esa.int/web/gaia-users/credits}.
Based on observations made with the Mercator Telescope, operated on the island of La Palma by the Flemish Community, at the Spanish Observatorio del Roque de los Muchachos of the Instituto de Astrofisica de Canarias. Based on observations obtained with the HERMES spectrograph, which is supported by the Research Foundation - Flanders (FWO), Belgium, the Research Council of KU Leuven, Belgium, the Fonds National de la Recherche Scientifique (F.R.S.-FNRS), Belgium, the Royal Observatory of Belgium, the Observatoire de Gen\`eve, Switzerland and the Th\"uringer Landessternwarte Tautenburg, Germany. 
Based on observations made with ESO Telescopes at the La Silla Paranal Observatory under programme ID 116.29G9 and 117.2AS1. This publication has also made use of observations collected with the SOPHIE spectrograph on the 1.93-m telescope at Observatoire de Haute-Provence (CNRS), France (program 24B.PNPS.AREN) using support by the French Programme National de Physique Stellaire (PNPS).
\end{acknowledgements}

\begin{appendix}

\section{Bootstrap analysis of astrometric orbits}\label{sec:bootstrap}

In order to identify spurious solutions in the astrometric orbits, we developed a procedure inspired by standard bootstrap analysis \citep{10.1214/aos/1176344552}.
We replicated the fitting procedure that is implemented in the NSS pipeline in a code written in Julia. 
We extracted from the \gaia archive the epoch astrometry of the sources in the sample, and performed the filtering and binning of the charge-coupled device (CCD) data using the DR4 NSS tools provided by the DPAC \footnote{\url{https://www.cosmos.esa.int/web/gaia/dr4-nss-tools}}.

For each source, we randomly selected $N$ transits from the $N$ available transits, allowing for repetitions, and applied the fitting code, repeating this procedure 500 times. We classified a source as reliable if the 16th and 84th percentiles of both the semi-major axis and period distributions were within $3.5\sigma$ of the corresponding published values.

As for standard bootstrap analysis, we expect that for robust solutions, the distributions of orbital parameters are similar to what is expected from the published parameters and their uncertainties. On the contrary, bimodal/multimodal distributions would argue for an unreliable published solution.

\begin{figure}
    \centering
    \includegraphics[width=\hsize]{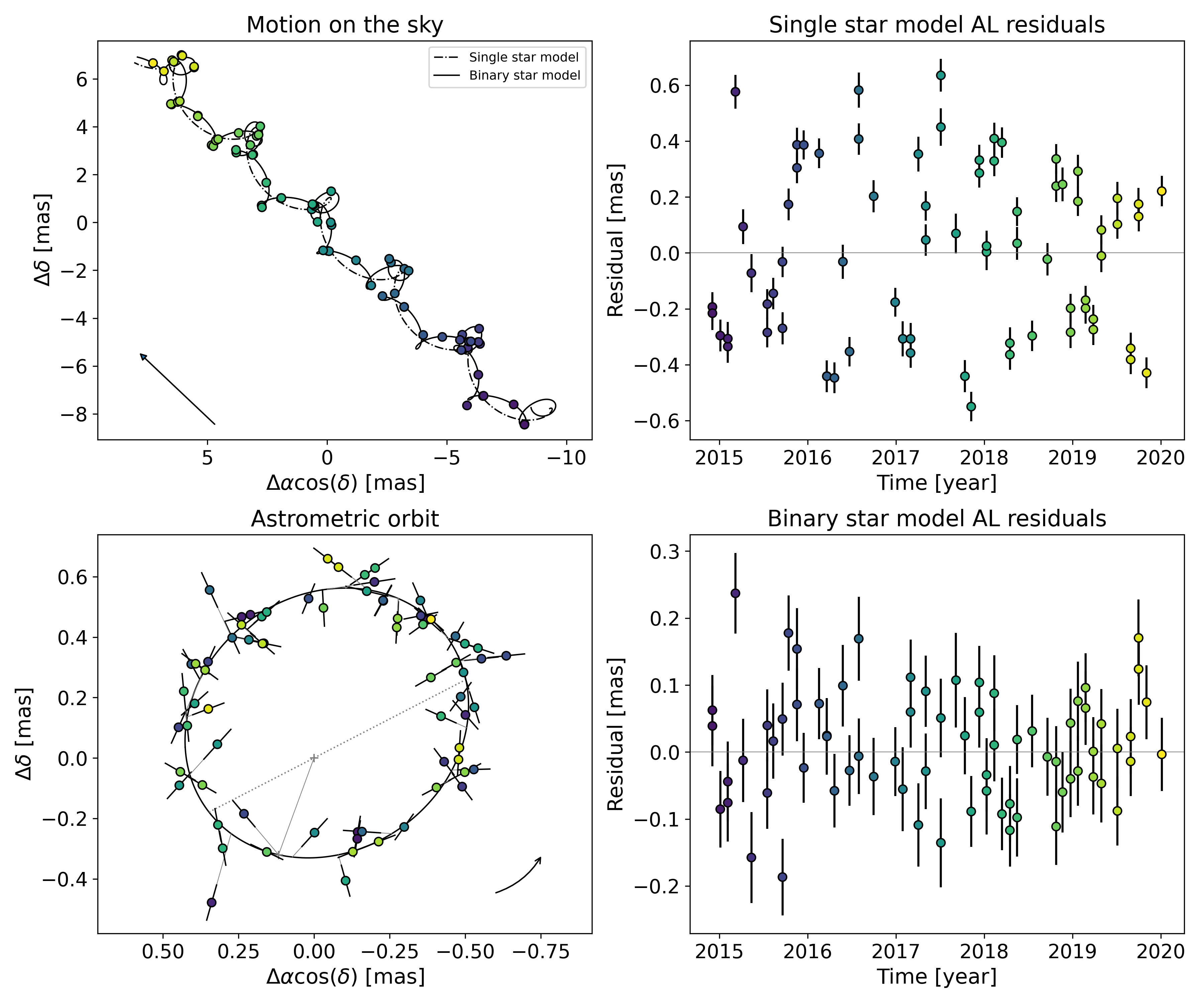}
    \caption{Orbital solution of \gaia DR4 2143673707068703744.}
    \label{fig:unrelorb}
\end{figure}

\begin{figure}
    \centering
    \includegraphics[width=\hsize]{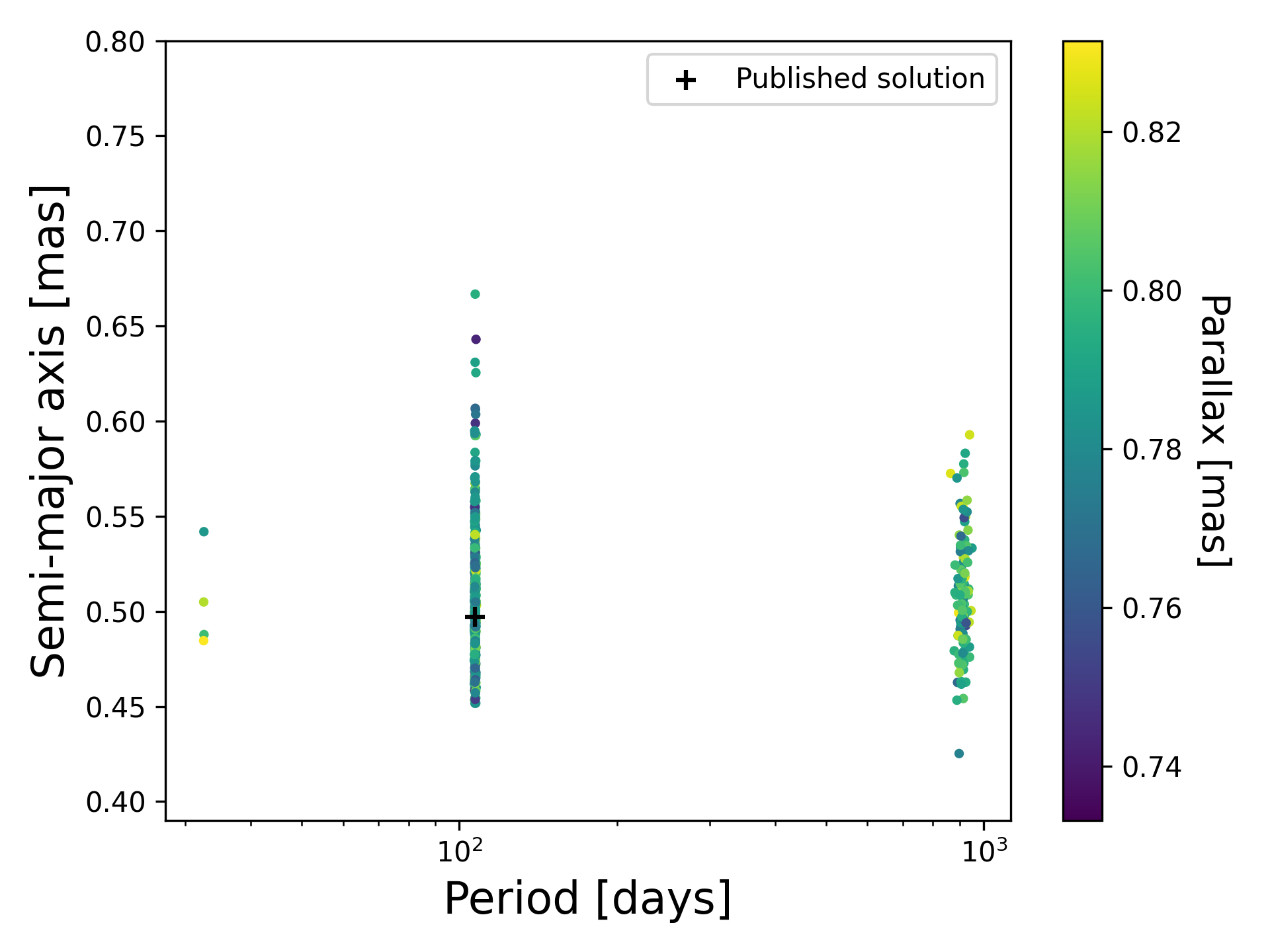}
    \caption{Distribution of the semi-major axis vs period from the bootstrap analysis of \gaia DR4 2143673707068703744.}
    \label{fig:bootunrel}
\end{figure}

An example of an unreliable NSS solution spotted with this analysis is \gaia DR4 2143673707068703744. This source has a significance of 17.3, a period of $107.20\pm 0.12$ days, a goodness of fit of 5.9 and a \fieldName{astro_scanangle_ampl35_over_error}=2.11. The fitted orbital solution, shown in Fig.~\ref{fig:unrelorb}, seems perfectly reasonable, and the residuals for the single star model (top-right panel) show the presence of a clear astrometric signal. 
Figure~\ref{fig:bootunrel} shows the distribution of the semi-major axis vs period from the bootstrap analysis for the same source. We can clearly note that the distribution of the periods is multimodal, with a relevant fraction of the bootstrap solutions with a period of about 900 days. 

\begin{figure}
    \centering
    \includegraphics[width=\hsize]{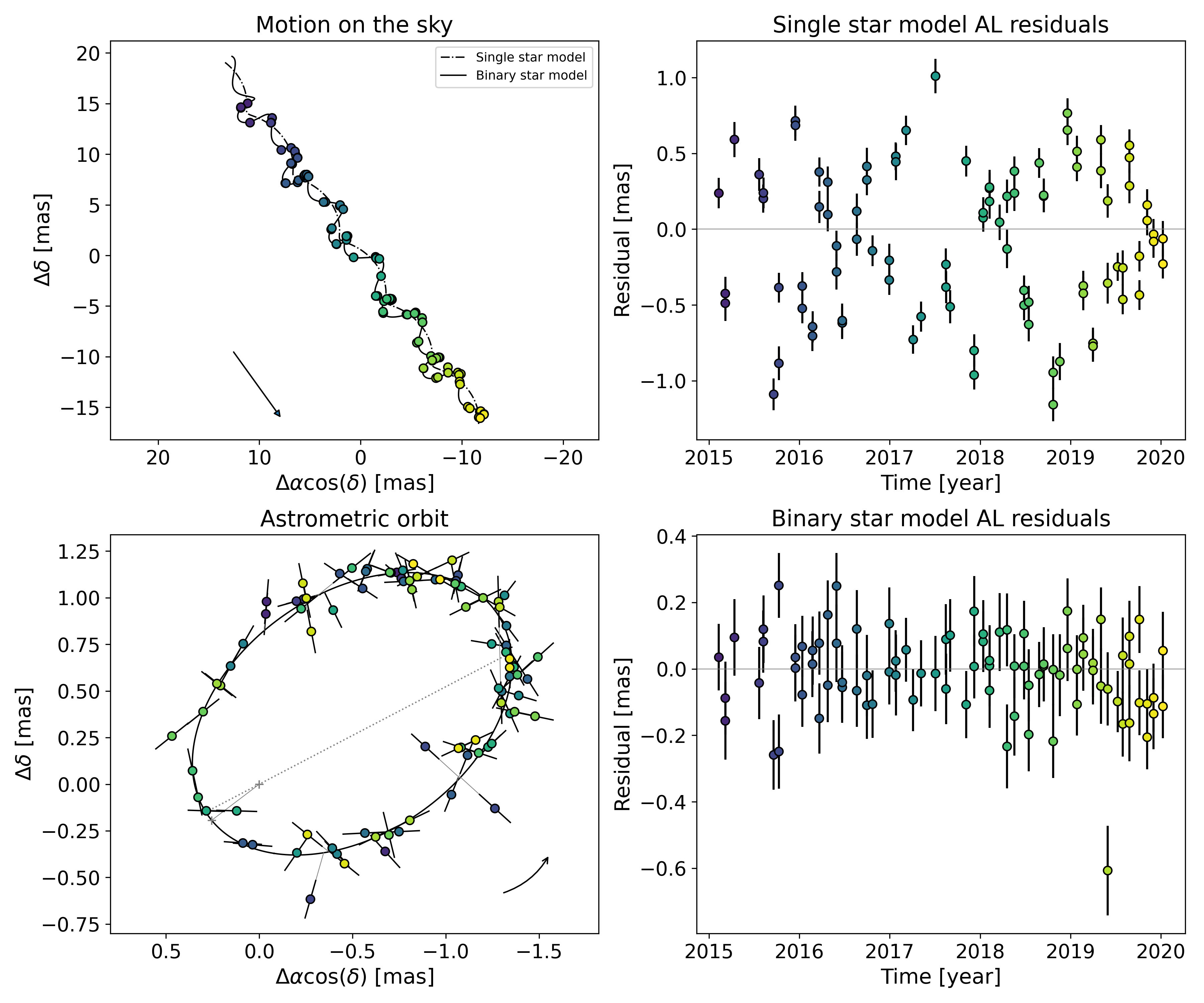}
    \caption{Orbital solution of \gaia DR4 2078568806098099840.}
    \label{fig:relorb}
\end{figure}

An example of well-behaving NSS solution is \gaia DR4 2078568806098099840, with $P=164.13\pm 0.19$ days, a significance of 22.2 and \fieldName{gof}=2.8. The fitted orbital solution, shown in Fig.~\ref{fig:relorb}, does not seem of greater quality than for the previous source, while the distribution of bootstrap solutions is unimodal and well centred on the published values.

\begin{figure}
    \centering
    \includegraphics[width=\hsize]{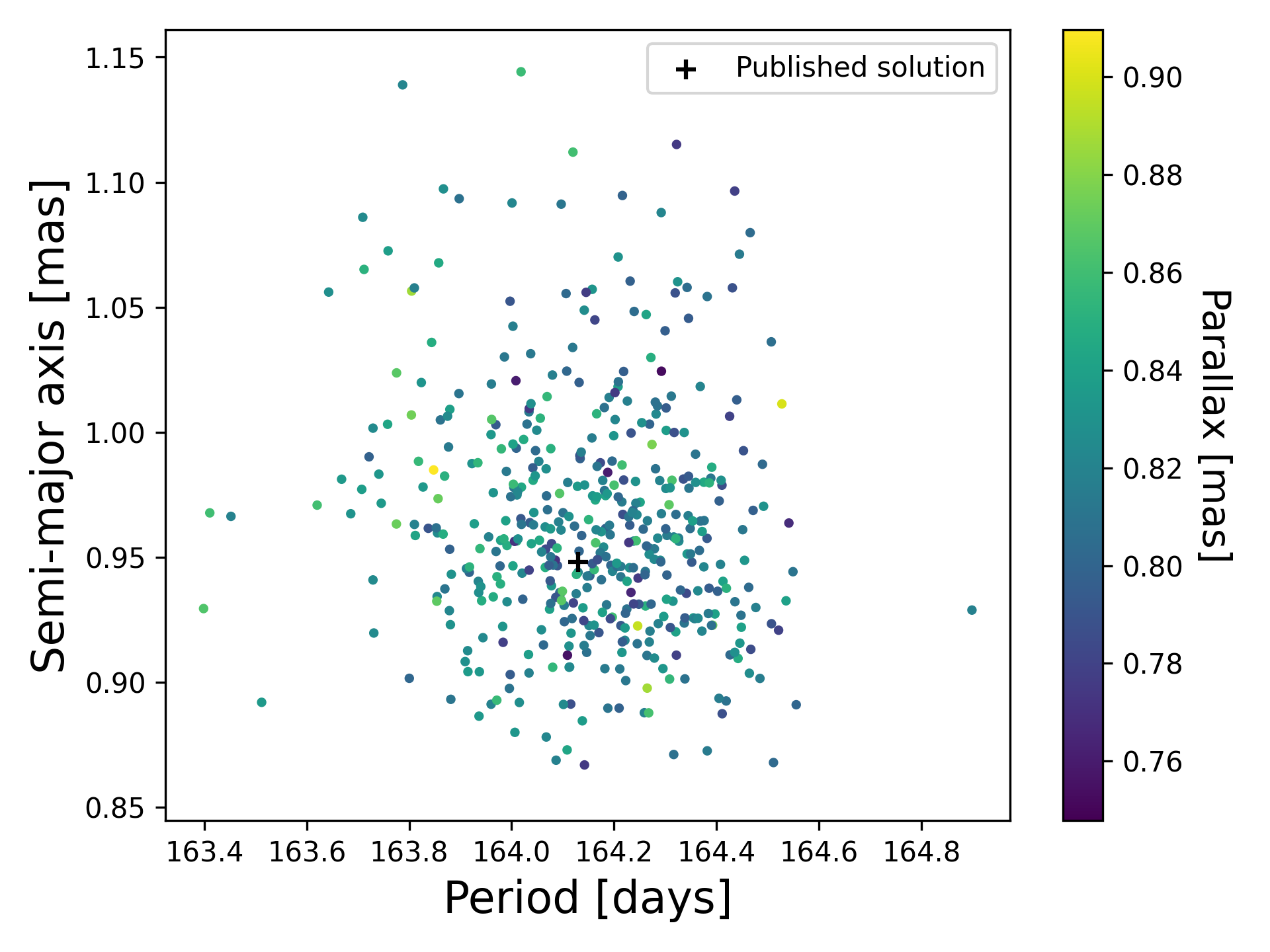}
    \caption{Distribution of the semi-major axis vs period from the bootstrap analysis of \gaia DR4 2078568806098099840.}
    \label{fig:bootrel}
\end{figure}

\section{A potentially spurious astrometric solution disfavoured by RVS data }\label{sec:spur_rvs}

\begin{figure*}
    \centering
    \includegraphics[width=\linewidth]{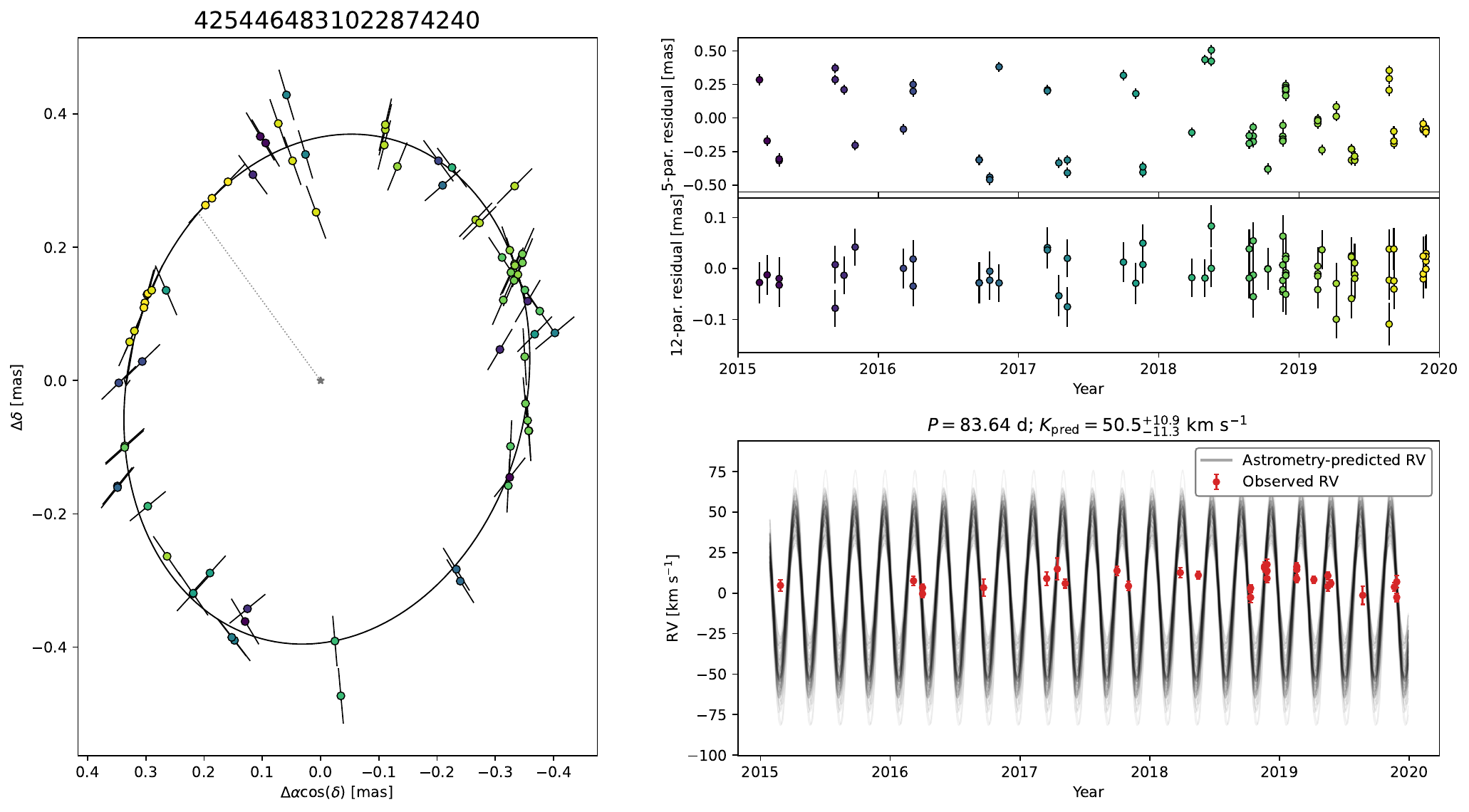}
    \caption{Astrometric BH candidate disfavoured by RVS data. Left panel: Best-fit astrometric orbit. Top-right panels: Residuals for a single-star and binary astrometric solution. The astrometric solution appears solid and corresponds to an astrometric mass function of $6.6\,M_\odot$. However, the bottom-right panel shows that the observed RVs are inconsistent with the predicted orbit. }
    \label{fig:spurious_example}
\end{figure*}

Figure~\ref{fig:spurious_example} shows astrometry and RVs for source 4254464831022874240, which appears to be a giant or red clump star in a circular orbit with $P_{\rm orb} \approx 83.7$ d and mass function $6.6\,M_\odot$. The astrometric orbit appears solid. However, the observed RV variability amplitude is significantly lower than predicted by the best-fit astrometric solution. The RVs independently show variability on a best-fit period of 83.3 d, but the best-fit amplitude is only $\approx 6\,{\rm km\,s^{-1}}$.  

We find that both the astrometric and RVs data can be adequately explained by a BH companion if the orbit is nearly face-on, with an inclination of $\approx 4\deg$. However, such a low inclination is geometrically improbable and is expected for only $\approx 0.3\%$ of randomly oriented orbits. This raises concern that the data could be misinterpreted \citep[e.g.][]{El-Badry2022_ngc2004}. The source's {\it Gaia} light curve does not show convincing period variability. We consider the source's nature uncertain: a face-on orbit hosting a BH is not excluded, but further investigation is required. 

\section{Data model description}\label{sec:datamodel}

Detailed information on all the dormant black holes candidates analysed in this article is provided as a table, in the public Gaia DR4 archives, called \fieldName{gaiadr4.bh_two_body_orbit}. Access to the table works like for all other source-oriented tables of DR4, that is,~via TAP (table access protocol), the \gaia archive web portal\footnote{\url{https://gea.esac.esa.int/archive/}} \citep{DR4-DPACP-209}, and through Virtual Observatory programmatic TAP access. 

In addition to the \gaia \fieldName{source_id}, we identify the candidates with an object identification number in the format \fieldName{Gaia-BHOI-nnnn}, where `BHOI' means Black Hole Object of Interest, and `nnnn' is a simple running number; solid BH candidates also identified with a name (e.g. \fieldName{Gaia BH1}) stored in the field \fieldName{gaiaBlackHoleName}. The field \fieldName{confidence_level} indicates if the candidate is considered solid (\fieldName{confidence_level=1}), uncertain (2) or refuted or unreliable (3), while the reason for which the candidate was considered as refuted or unreliable is stored in the field \fieldName{refute_reason}.

The table contains the orbital parameters of the systems with the same format of the NSS table \fieldName{gaiadr4.nss_two_body_orbit}.
For most systems, the orbital parameters are copied from the \fieldName{gaiadr4.nss_two_body_orbit} table, but for some systems we provide improved orbital parameters derived in this work (see Sect.~\ref{sec:improved}); such cases are indicated by the \fieldName{ special_solution_flag} field.
In the fields \fieldName{mass_function_astro} and \fieldName{mass_function_spectro} we stored the astrometric mass function (Eq.~\ref{eq:amf}) and spectroscopic mass function that we computed from the orbital parameters.

The table also contains the estimated masses of the two components. These estimations can come from the \fieldName{gaiadr4.nss_masses} table or from this work; the origin can be obtained from the fields \fieldName{m1ref} and \fieldName{m2ref}.
In addition, for the convenience of the table users, the \fieldName{gaiadr4.bh_two_body_orbit} contains a few fields copied from other DR4 tables, e.g. the $G$ magnitude, the \bpminrp\ colour index and interstellar extinction $A_G$, the parallax bias.

\section{Verification RVs}
\label{app:follow-up}

\par\vspace{1\baselineskip}
\begingroup
\setlength{\tabcolsep}{2pt}

\tablefirsthead{%
\hline\hline
Source & Time & Inst. & RV & $\sigma_{\rm RV}$ \\
 & HJD-2400000.5 & & (km s$^{-1}$) & (km s$^{-1}$) \\
\hline
}

\tablehead{%
\hline\hline
Source & Time & Inst. & RV & $\sigma_{\rm RV}$ \\
 & HJD-2400000.5 & & (km s$^{-1}$) & (km s$^{-1}$) \\
\hline
}

\tabletail{\hline}
\tablelasttail{\hline}

\topcaption{Ground-based verification RVs. Times are given as heliocentric Julian dates (HJD).
Sources without \textit{Gaia} BH designations are numbered
and identified in the table note below.
F, H, and S denote FEROS, HERMES, and SOPHIE,
respectively.\label{tab:followup_rvs}}

\begin{supertabular}{lcccc}

1$^{a}$ & 60790.244460 & F & 23.40 & 0.23 \\
 & 60845.120540 & F & 29.95 & 0.75 \\
 & 60865.013908 & F & 34.95 & 0.52 \\
 & 60900.050883 & F & 21.75 & 0.14 \\
 & 61122.291172 & F & 5.75 & 0.37 \\
 & 61134.203100 & F & 4.95 & 0.49 \\
 & 61225.048665 & F & $-15.85$ & 0.71 \\
\hline
Gaia BH16 & 60843.330400 & F & 96.22 & 0.09 \\
 & 60845.350900 & F & 96.17 & 0.16 \\
 & 60859.288800 & F & 96.63 & 0.15 \\
 & 60863.191200 & F & 96.31 & 0.13 \\
 & 60898.179860 & F & 94.92 & 0.33 \\
 & 60921.084539 & F & 94.31 & 0.28 \\
 & 60947.052523 & F & 93.09 & 0.23 \\
 & 60949.100545 & F & 93.00 & 0.21 \\
 & 61233.333262 & F & 81.58 & 0.36 \\
\hline
2$^{a}$ & 60789.239600 & F & $-44.08$ & 0.29 \\
 & 60812.212600 & F & $-44.09$ & 0.29 \\
 & 60843.067500 & F & $-44.16$ & 0.25 \\
 & 60899.055200 & F & $-46.24$ & 0.31 \\
 & 61121.362425 & F & $-45.03$ & 0.25 \\
 & 61222.056224 & F & $-39.38$ & 0.24 \\
\hline
Gaia BH18 & 60789.394300 & F & 11.83 & 0.18 \\
 & 60812.394200 & F & 10.35 & 0.74 \\
 & 60843.408100 & F & 6.09 & 0.22 \\
 & 60897.332600 & F & $-1.34$ & 0.45 \\
 & 60919.247906 & F & $-2.65$ & 0.28 \\
\hline
Gaia BH12 & 60696.139000 & F & 29.27 & 0.09 \\
 & 60741.147400 & F & 30.54 & 0.09 \\
 & 60787.996200 & F & 31.55 & 0.12 \\
 & 60811.962300 & F & 31.48 & 0.21 \\
 & 60817.002700 & F & 31.57 & 0.13 \\
 & 60898.393500 & F & 26.27 & 0.13 \\
 & 60945.329801 & F & 17.62 & 0.11 \\
 & 61071.199796 & F & $-25.46$ & 0.10 \\
\hline
3$^{a}$ & 60696.281900 & F & $-11.39$ & 0.11 \\
 & 60741.285200 & F & $-28.64$ & 0.25 \\
 & 60789.154000 & F & $-39.23$ & 0.12 \\
 & 60866.043900 & F & $-32.69$ & 0.23 \\
 & 60900.011400 & F & $-20.99$ & 0.26 \\
 & 61131.120165 & F & $-6.25$ & 0.10 \\
\hline
4$^{a}$ & 60696.155700 & F & 74.48 & 0.06 \\
 & 60741.176200 & F & 90.79 & 0.05 \\
 & 60789.016100 & F & 107.35 & 0.05 \\
 & 60936.345529 & F & 122.91 & 0.05 \\
 & 60947.309621 & F & 122.93 & 0.05 \\
 & 61071.262001 & F & 122.32 & 0.05 \\
\hline
5$^{a}$ & 60696.172900 & F & 49.87 & 0.30 \\
 & 60750.204900 & F & 55.89 & 0.35 \\
 & 60789.055000 & F & 61.87 & 0.73 \\
 & 61091.207570 & F & 105.57 & 0.49 \\
\hline
6$^{a}$ & 60696.268400 & F & 110.32 & 0.03 \\
 & 60790.010600 & F & 109.40 & 0.11 \\
 & 61087.169781 & F & 106.12 & 0.06 \\
\hline
7$^{a}$ & 60696.215900 & F & 57.86 & 0.07 \\
 & 60790.060200 & F & 28.18 & 0.08 \\
 & 60947.382367 & F & 83.49 & 0.06 \\
 & 61070.247226 & F & 80.64 & 0.08 \\
\hline
Gaia BH17 & 60843.294894 & F & $-38.00$ & 5.00 \\
 & 60845.248949 & F & 30.00 & 5.00 \\
 & 60846.316003 & F & 53.00 & 5.00 \\
 & 60847.208837 & F & 87.00 & 5.00 \\
 & 60861.239836 & F & $-108.00$ & 5.00 \\
\hline
Gaia BH22 & 61070.275226 & F & 76.90 & 0.55 \\
 & 61075.247461 & F & 64.45 & 0.33 \\
 & 61078.304316 & F & 58.62 & 0.53 \\
 & 61134.093745 & F & $-64.81$ & 0.42 \\
\hline
Gaia BH15 & 60812.236364 & F & $-83.01$ & 0.20 \\
 & 60815.344682 & F & $-82.98$ & 0.21 \\
 & 60817.133135 & F & $-82.97$ & 0.39 \\
 & 60845.175104 & F & $-81.02$ & 0.20 \\
 & 60898.118180 & F & $-77.83$ & 0.48 \\
 & 60919.040541 & F & $-75.24$ & 0.28 \\
 & 60953.019848 & F & $-71.61$ & 0.21 \\
 & 61222.150097 & F & $-31.59$ & 0.10 \\
\hline
8$^{a}$ & 61179.183990 & H & $-41.0$ & 5.1 \\
 & 61179.205408 & H & $-51.3$ & 4.9 \\
 & 61183.217740 & H & $-47.7$ & 4.7 \\
 & 61184.202980 & H & $-56.0$ & 4.6 \\
 & 61185.202077 & H & $-62.5$ & 6.3 \\
 & 61239.189582 & H & $8.3$ & 4.6 \\
 & 61251.027961 & H & $-9.1$ & 4.0 \\
 & 61258.095568 & H & $-14.7$ & 4.6 \\
 & 61263.120956 & H & $-19.4$ & 4.0 \\
 & 61263.159565 & H & $-14.9$ & 3.7 \\
 & 61268.176620 & H & $-32.6$ & 3.6 \\
 & 61275.210926 & H & $-40.6$ & 3.2 \\
 & 61276.163904 & H & $-43.7$ & 4.1 \\
 & 61276.180694 & H & $-44.2$ & 4.0 \\
\hline
Gaia BH26 & 60191.8662 & S & 64.224 & 0.008 \\

\end{supertabular}

\par\smallskip
\noindent{\scriptsize
$^{a}$ Gaia DR4 source IDs for the numbered sources:
1 = 5334418414698679936;
2 = 5865791558052015872;
3 = 5337129569832504704;
4 = 5609675068989104384;
5 = 5545731836408967040;
6 = 5615739597174665984;
7 = 5716910472407227008;
8 = 2232326539342829056.
}
\par
\endgroup

\begin{figure*}
    \centering
    \includegraphics[width=\textwidth]{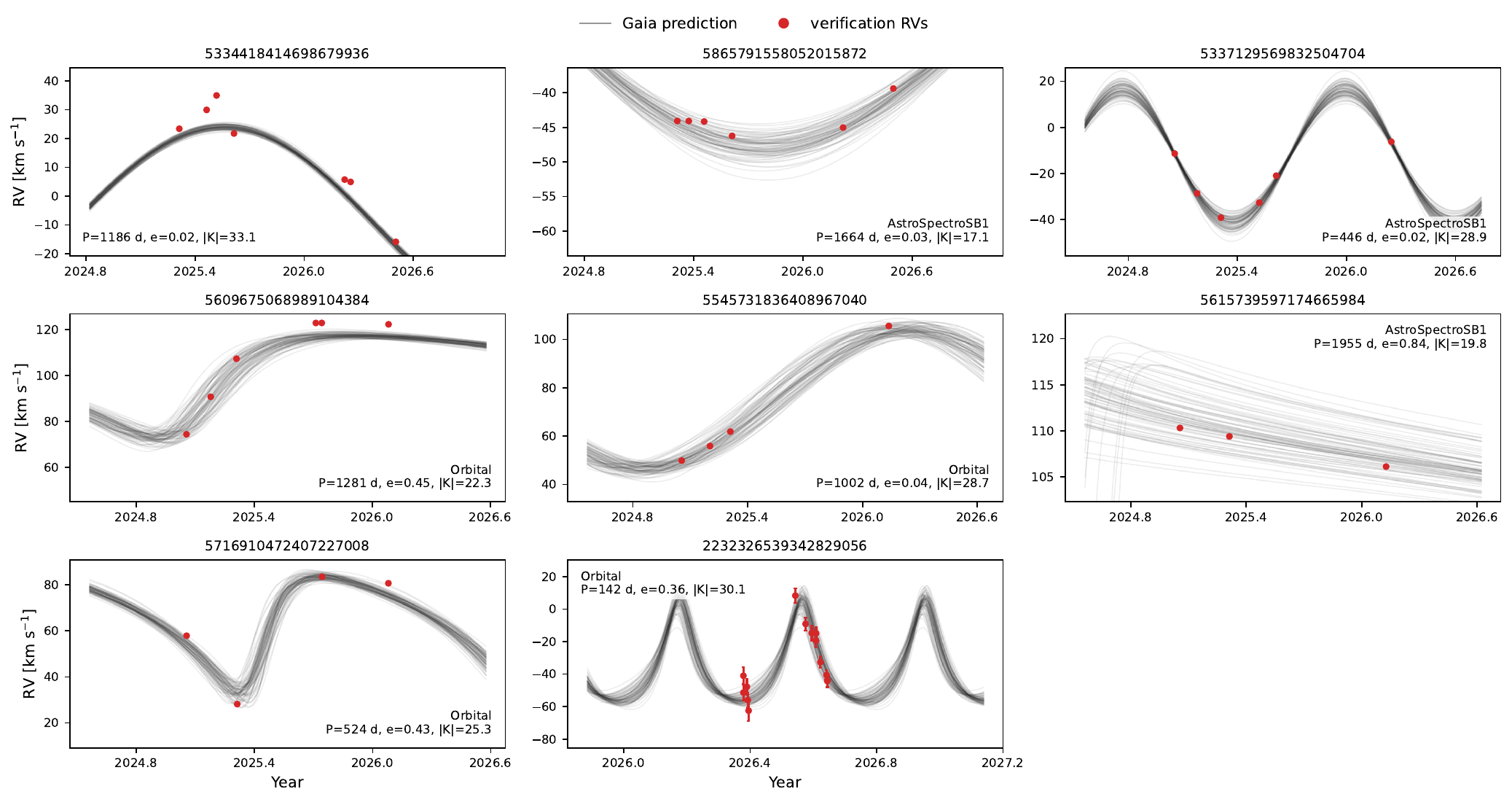}
    \caption{Comparison of ground-based verification RVs (red points) to predictions of the {\it Gaia} astrometric solution (grey lines) for candidates not in the `solid' sample.}
    \label{fig:follow-up-other}
\end{figure*}

Table~\ref{tab:followup_rvs} lists all the verification RVs that we obtained using the spectrographs FEROS \citep{Kaufer1999}, HERMES \citep{2011A&A...526A..69R} and SOPHIE \citep{2008SPIE.7014E..0JP}.
Data are available from, respectively, the ESO archive\footnote{\url{https://archive.eso.org}}, the HERMES archive\footnote{\url{https://mercatorvo.ster.kuleuven.be/hermes/q/web/form}} \citep{2026arXiv260922029V}, and SOPHIE archive\footnote{\url{http://atlas.obs-hp.fr/sophie/}}.

The FEROS instrument (Fiber-fed Extended Range Optical Spectrograph), on the MPG/ESO 2.2\,m telescope at La Silla Observatory, has a resolving power of $R\approx 50{,}000$ and covers approximately 350 to 920\,nm. Spectra were reduced with the CERES pipeline \citep{Brahm2017}. 

The HERMES instrument (High Efficiency and Resolution Mercator Echelle Spectrograph), on the 1.2m Mercator telescope at the Roque de los Muchachos Observatory (Spain), has a resolving power of 85\,000 and the spectra have a spectral coverage from 377 to 900\,nm. RVs of \gaia DR4 2232326539342829056 were obtained by measuring the position of the \ion{He}{I} 4471\AA\ absorption line.

The SOPHIE instrument, mounted on the 1.93-metre telescope of the Observatoire de Haute-Provence (France), is a cross-dispersed \'echelle spectrograph dedicated to highly accurate RV measurements. It covers the wavelength range 387 to 694\,nm with a resolving power of 75\,000 or 40\,000. The RV of \gaia 6905816175086865792 was obtained with the standard SOPHIE data reduction pipeline.

Figure~\ref{fig:follow-up-other} compares the measured ground-based RVs with predictions of the NSS solution for sources we observed that are not in the final sample of `solid' candidates. For 5334418414698679936, which is classified as evolved supergiant, there is evidence for additional RV scatter, perhaps due to pulsations.

\end{appendix}

\end{document}